\documentclass[11pt]{article}

\usepackage[letterpaper,margin=1in,headheight=14pt]{geometry}
\usepackage[T1]{fontenc}
\usepackage{lmodern}
\usepackage{amsmath,amssymb,amsthm,mathtools}
\usepackage{microtype}
\usepackage{enumitem}
\usepackage{booktabs}
\usepackage{array}
\usepackage{xcolor}
\usepackage{tikz}
\usetikzlibrary{arrows.meta,positioning,calc,fit,backgrounds,decorations.pathreplacing}
\usepackage{fancyhdr}
\usepackage[font=small,labelfont=bf,width=0.9\textwidth]{caption}
\usepackage{xurl}
\usepackage{placeins}
\usepackage[colorlinks=true,linkcolor=teal!60!black,citecolor=teal!60!black,urlcolor=teal!60!black]{hyperref}

\hypersetup{pdftitle={A Lean-Verified Proof That CPT+WSC+Rank Is a Proper Subset of PTIME},pdfauthor={Karthik Sheshadri}}
\definecolor{accent}{RGB}{0,110,110}
\definecolor{soft}{RGB}{225,240,240}
\definecolor{warm}{RGB}{190,80,40}
\tikzset{nohyph/.style={execute at begin node={\hyphenpenalty=10000\exhyphenpenalty=10000\relax}}}

\renewcommand{\subsectionmark}[1]{}
\fancypagestyle{plain}{\fancyhf{}\fancyfoot[C]{\thepage}}

\newtheoremstyle{upright}{0.7\baselineskip}{0.7\baselineskip}{\normalfont}{}{\bfseries}{.}{0.5em}%
  {\thmname{#1}\thmnumber{ #2}\thmnote{ \normalfont(#3)}}
\theoremstyle{upright}
\newtheorem{theorem}{Theorem}[section]
\newtheorem{lemma}[theorem]{Lemma}
\newtheorem{proposition}[theorem]{Proposition}
\newtheorem{corollary}[theorem]{Corollary}
\newcommand{\introthmname}{}
\newtheorem*{introthmstar}{\introthmname}
\newenvironment{introthm}[2]%
  {\renewcommand{\introthmname}{\hypertarget{thm#1}{Theorem #1}}\begin{introthmstar}[#2]}%
  {\end{introthmstar}}
\numberwithin{equation}{section}

\newcommand{\phead}[1]{\paragraph{#1}}
\newcommand{\idea}{\par\smallskip\noindent\textbf{Idea of the proof.}\ }

\newcommand{\CPT}{\mathsf{CPT}}
\newcommand{\WSC}{\mathsf{WSC}}
\newcommand{\Rank}{\mathsf{Rank}}

\newcommand{\logic}{\mathsf{CPT}{+}\mathsf{WSC}{+}\mathsf{Rank}}
\newcommand{\FPord}{\mathsf{FP}{+}\mathsf{ord}}
\newcommand{\TCz}{\mathsf{TC}^0}
\newcommand{\Z}{\mathbb{Z}}
\newcommand{\F}{\mathbb{F}}
\newcommand{\Kbig}{K_{\mathrm{big}}}
\newcommand{\Kdeep}{K_{\mathrm{deep}}}
\newcommand{\TC}{\mathrm{TC}}
\newcommand{\Stab}{\mathrm{Stab}}
\newcommand{\im}{\operatorname{im}}
\newcommand{\Lfull}{\mathcal{L}_{\mathrm{full}}}
\newcommand{\Lred}{\mathcal{L}_{\mathrm{red}}}
\newcommand{\one}{\mathbf{1}}
\newcommand{\Faces}{\mathcal{F}}

\setlist{itemsep=2pt,topsep=4pt}
\title{\textsf{\textbf{\color{teal!35!black}$\mathsf{CPT}+\mathsf{WSC}+\mathsf{Rank}\subsetneq\mathsf{PTIME}$}}}
\author{Karthik Sheshadri}
\date{December 2026}

\begin{document}
\maketitle
\thispagestyle{plain}

\begin{abstract}
\noindent
Is there a logic whose sentences define exactly the properties of finite structures that are decidable in polynomial time? On ordered structures the answer is yes. Without an order, this question of Gurevich is the central open problem of descriptive complexity, and a negative answer would separate P from NP. Choiceless polynomial time ($\CPT$) was the leading candidate for a quarter century until 2026, when it was shown to fall short. Two operators carry choiceless computation further. Witnessed symmetric choice lets a program choose an element when automorphisms of the input certify that the choice cannot matter, and rank over finite fields supplies the linear algebra that solves the classical hard instances. We show that $\CPT$ with counting still fails to capture polynomial time when both operators are added. They may be nested, the field may be chosen during evaluation, and witnesses must act on the whole input. The separation is verified in Lean~4 for an explicit bounded evaluator with full-input witnesses and field rank.

The logic misses a query that is decidable in logarithmic space and by uniform $\TCz$ circuits, and it cannot define isomorphism of connected bridgeless bipartite cubic graphs. We construct subcubic graphs on which every fixed program gives one invariant color to $2^{n/(\log n)^C}$ inequivalent partial numberings whose entries are all fixed by the automorphism group, so keeping polynomially many candidate numberings does not rescue canonization. Rank and witnessed choice turn out to be incomparable.

The proof shows that every object such a program builds depends on a part of the input of constant size, and it handles matrices by averaging local symmetries with weights modulo powers of two. Routing a charge through successive permutations makes the bounds quantitative. Even with rank and arbitrary finite iteration clocks, distinguishing our charged inputs requires states of hereditary size $2^{\Omega(n^\eta)}$ for some $\eta>0$. For solving linear systems over cyclic rings, a bounded number of extra bits of $2$-adic precision can be simulated, whereas suitable growing gaps separate logics with the same leading logarithmic budget. Lean also verifies the permutation average and its joint cancellation law. The quantitative applications are proved in the text.
\end{abstract}

\vspace{1em}
{\small\tableofcontents}
\newpage

\section{Introduction}\label{sec:intro}

A logic captures polynomial time if, for every finite vocabulary, its sentences define exactly the classes of finite structures that are decidable in polynomial time, with a decidable syntax and a uniform evaluation in polynomial time. A class of structures defined by a sentence is called a query. Every query is closed under isomorphism, because a sentence cannot tell two isomorphic structures apart. On ordered structures, fixed-point logic captures polynomial time~\cite{Immerman86,Vardi82}. Without an order the question was posed by Gurevich~\cite{Gurevich88}, who conjectured that no logic captures polynomial time. It remains open and is the central problem of descriptive complexity. It also touches P versus NP. Existential second-order logic captures NP on all finite structures~\cite{Fagin74}, so if P were equal to NP that logic would capture polynomial time, and a proof of Gurevich's conjecture would therefore separate P from NP.

The difficulty is choice. An algorithm may pick an arbitrary element of a set and proceed. Given $n$ isolated points, for example, it can number them $1,\dots,n$ at once and then work with the numbers. A sentence cannot do this, since nothing in the structure distinguishes one point from another and the answer may not depend on how the input is presented. Every operation of a logic must treat alike all elements that an automorphism of the input exchanges. The search for a logic that captures polynomial time is in large part a search for operations that recover some of the power of choice while keeping this symmetry.

Several leading candidates have failed on variants of a single construction, the graphs of Cai, F\"urer and Immerman (CFI)~\cite{CFI92}. The construction hides a system of linear equations over the field with two elements inside a graph. Each vertex of a base graph is replaced by a gadget whose automorphisms realize the local solutions of one equation, and two versions of the construction differ only in the right side of a single equation. Local automorphisms can move this difference from one equation to any other. The two graphs therefore look the same on every small piece, although they are not isomorphic, and deciding which one we hold amounts to solving the linear system. Fixed-point logic with counting fails on the original CFI graphs. Rank logic adds the rank of definable matrices over finite fields~\cite{DGHL09}; it solves the original construction but fails on CFI structures over cyclic rings $\Z/2^k\Z$ of growing exponent~\cite{Lichter21}. Lower bounds for the invertible-map equivalences, which bound what linear algebra operators of this kind can distinguish, appear in~\cite{DGL23,LPS24} for every characteristic and on planar base graphs. Choiceless polynomial time ($\CPT$)~\cite{BGS99} computes with hereditarily finite sets of polynomial size, and it does solve the classical CFI query~\cite{DRR08}. It was the leading candidate for a quarter century. In September 2026, $\CPT$ with counting was shown not to capture polynomial time~\cite{OpenAI-CPT}, using charged grids in three dimensions whose symmetries contain Heisenberg groups.

Two operators carry choiceless computation beyond that point. Witnessed symmetric choice ($\WSC$)~\cite{LS23} lets a program choose an element of a definable set, provided it also lists automorphisms of the input that map every element of the set to every other. These automorphisms are called witnesses. They show that every candidate looks the same to the program, so the choice cannot affect the output. The operator was designed so that a definable isomorphism test yields a definable canonization, which is the step on which capturing results usually rest. It is strictly stronger than $\CPT$ with counting~\cite{OpenAI-WSC}, and whether it captures polynomial time was left open. Witnessed choice combined with interpretations over fixed-point logic with counting is studied in~\cite{Lichter22}. Rank operators supply linear algebra over finite fields, which is the tool that solves problems of CFI type. A third operator, which reads off the order of a definable permutation group, gives group order logic~\cite{Dahan25}.

\phead{Our contributions.} We show that witnessed symmetric choice and rank do not capture polynomial time, even when they are combined and nested inside each other. Throughout, $\CPT$ includes counting, and $\logic$ denotes the logic with both operators. Section~\ref{sec:logic} defines it precisely.

\begin{introthm}{A}{Theorem~\ref{thm:main}}
There is a vocabulary of arity two and a polynomial-time query on its finite structures that is not definable in $\logic$. Here $\CPT$ includes counting. Witnessed symmetric choice checks its witnesses on the whole input and requires them to fix every earlier state of the choice run. Rank may be computed over any finite field chosen during evaluation, with polynomial-size sets of hereditarily finite objects as indices. Either operator may be used inside the other. On the inputs we compare, the two evaluations agree even as three-valued outcomes, so the lower bound also holds when programs may test for failure.
\end{introthm}

A program in our logic can fail, for example when it exceeds its resource bounds or when a choice is not properly witnessed. Its outcome is therefore true, false or failure. The theorem says that on our two inputs the outcomes coincide in all three cases. A program that tests whether a subcomputation failed thus gains nothing.

The separation is robust, and its proof gives considerably more. The query of Theorem~A is decidable in polynomial time. The next result shows that the logic already fails on a query of much lower complexity. That query asks whether a sum of local functions is zero, where local tests guarantee that the sum does not depend on the assignment. An algorithm with an order on its input simply evaluates the sum at the least assignment. A logic has no least assignment and must find another way.

\begin{introthm}{B}{Theorem~\ref{thm:logspace}}
Some query in a fixed vocabulary of arity two is decidable in deterministic logarithmic space and by uniform $\TCz$ circuits, and is definable in group order logic $\FPord$~\cite{Dahan25}, but is not definable in $\logic$.
\end{introthm}

The original CFI argument was phrased for graphs, and graph isomorphism is the natural test for any logic that hopes to capture polynomial time. Our construction can be carried over to graphs of degree three. A graph is cubic if every vertex has degree three, subcubic if every vertex has degree at most three, and bridgeless if no single edge disconnects it.

\begin{introthm}{C}{Theorem~\ref{thm:cubic} and Theorem~\ref{thm:uncolored}}
$\logic$ cannot define isomorphism of connected bridgeless bipartite cubic graphs. On uncolored simple graphs whose two connected components are such graphs, it cannot decide whether the components are isomorphic. Equivalently, it cannot test whether some automorphism interchanges the components.
\end{introthm}

Isomorphism of graphs of bounded degree is decidable in polynomial time~\cite{Luks82}, so Theorem~C places the separation in the graph setting of the original CFI argument. The same constructions also compare the two operators with each other.

\begin{introthm}{D}{Theorem~\ref{thm:incomparable}}
Neither $\CPT{+}\Rank$ nor $\CPT{+}\WSC$ contains the other. Each strictly extends $\CPT$, and each is strictly contained in $\logic$, which is strictly weaker than polynomial time.
\end{introthm}

Our witnesses must be automorphisms of the entire input. A natural alternative checks a witness only against the relations that the choice call mentions, that is, against the reduct of the input to those relation symbols. The next theorem shows that the two conventions differ.

\begin{introthm}{E}{Theorem~\ref{thm:reduct}}
Witnessed choice checked on the whole input is strictly weaker than witnessed choice checked on the reduct to the relation symbols occurring in each call. A single witnessed fixed point on a reduct defines a query that full-input $\logic$ cannot define. In particular full-input witnessed choice is not closed under quantifier-free one-dimensional interpretations.
\end{introthm}

The comparison of matrices in our proof works only up to a certain $2$-adic precision. To measure how much precision matters, we add an operator that decides solvability of linear systems over cyclic rings $\Z/m\Z$, and we allow it only for moduli $m$ whose $2$-adic valuation $v_2(m)$, the exponent of the largest power of two dividing $m$, stays within a budget $f(n)$ that depends on the input size $n$.

\begin{introthm}{F}{Theorem~\ref{thm:geometric}, Corollary~\ref{cor:boundedgap} and Theorem~\ref{thm:growinggap}}
Write $\mathcal{C}_f$ for full-input witnessed choice with counting, field rank and cyclic solvability restricted to moduli $m$ with $v_2(m)\le f(n)$. For polynomial-time computable budgets $1\le f\le g$, a bounded difference gives $\mathcal{C}_f=\mathcal{C}_g$. There is a constant $c_*>0$ such that if $g(n)\le c_*\log_2 n$ eventually and $g(n)-f(n)-\log_2\log_2 n\to+\infty$, then $\mathcal{C}_f\subsetneq\mathcal{C}_g$.
\end{introthm}

Theorem~A is about programs whose states have polynomial size. The next two results ask how large the states must be before a program can tell our inputs apart. The first concerns programs without rank and uses a different construction. The second keeps rank in the language.

\begin{introthm}{G}{Theorem~\ref{thm:appA}}
For every fixed $d\ge3$ there are polynomial-time constructible pairs of structures of size $n$, with bounded color classes and elementary abelian automorphism groups, that answer a binary linear consistency test differently, such that every full-input witnessed-choice program without rank that distinguishes them, however long it runs, builds a state of hereditary size $2^{\Omega(n^{1/2-1/d})}$. The same holds for isomorphism of connected bridgeless bipartite cubic graphs.
\end{introthm}

\begin{introthm}{H}{Corollary~\ref{cor:memory}}
For the original charged pair of grid side $L$, every fixed program with full-input witnessed choice and uniform field rank gives equal outcomes for all sufficiently large powers of two $L$ under arbitrary common finite clocks and hereditary state cap $2^{c\sqrt{L}\log_2 L}$, for some $c>0$ depending on the program.
\end{introthm}

The last result concerns canonization. A natural strategy for canonizing a structure builds a numbering of its elements one element at a time. When it cannot tell several extensions apart, it may keep all of them as candidates and hope that the number of candidates stays polynomial. The prefixes of such a numbering are ordered lists of distinct elements, and we ask how many of them a program can be forced to treat alike.

\begin{introthm}{I}{Theorem~\ref{thm:numberings}}
For every sufficiently large $n$, there is a connected bipartite subcubic graph on $n$ vertices with $2^{n/(\log_2 n)^C}$ or more inequivalent ordered prefixes of a common length whose entries are individually fixed by every automorphism. Every fixed $\logic$ program with pure output gives the same outcome on all these prefixes once $n$ is large enough for the program. Here $C$ is absolute. At each fixed length $j\ge1$ the same graphs have $n^{j-o(1)}$ tied prefixes.
\end{introthm}

\phead{Two kinds of resource bound.} Theorem~G has the larger exponent. It uses a different construction, with binary scalars and no matrix operators, and its proof is in Appendix~\ref{app:A}. Theorem~H keeps rank in the language. Its proof also gives the precision separation in Theorem~F and permits the many simultaneous copies of our structures that Theorem~I needs. Theorem~I explains why retaining polynomially many candidate prefixes cannot in general rescue canonization within this model. An ordinary polynomial-time algorithm does distinguish the same prefixes, by recovering their addresses in a tree (Section~\ref{sec:numberings}).

\begin{figure}[t]
\centering
\begin{tikzpicture}[nohyph,
  box/.style={draw=teal!60!black, rounded corners=2pt, fill=soft, align=center, font=\scriptsize, minimum height=2.6em, inner sep=2.5pt, text width=3.05cm},
  thm/.style={box, fill=teal!15, line width=0.9pt},
  arr/.style={-{Stealth[length=1.8mm]}, teal!45!black, semithick},
  x=1cm, y=1cm]
\node[box, text width=15.0cm, fill=white, minimum height=2.2em] (top) at (6,0) {\textbf{\S\ref{sec:logic}}\ The logic $\logic$\hspace{3em}\textbf{\S\ref{sec:inputs}}\ The inputs $A,B^\pm$, the query and the automorphism groups};
\node[box] (s5) at (0,-1.6) {\textbf{\S\ref{sec:shifts}}\ Local shifts move objects from $A$ to $B^\pm$};
\node[box] (s6) at (4,-1.6) {\textbf{\S\ref{sec:splitting}}\ Ternary splitting with modular weights};
\node[box] (s4) at (8,-1.6) {\textbf{\S\ref{sec:supports}}\ Every relevant object has constant support};
\node[box] (s9) at (12,-1.6) {\textbf{\S\ref{sec:routing}}\ Routing through layers of permutations};
\node[box] (s7) at (2,-3.3) {\textbf{\S\ref{sec:matrices}}\ Simultaneous changes of basis};
\node[box] (s10) at (12,-3.3) {\textbf{\S\ref{sec:quant}}\ Transfer with growing supports\\ \textbf{Theorem~H}};
\node[thm] (s8) at (4,-5.0) {\textbf{\S\ref{sec:transfer}}\ Transfer and main theorem\\ \textbf{Theorem~A}};
\node[box] (s11) at (8,-5.0) {\textbf{\S\ref{sec:precision}}\ Precision budgets\\ \textbf{Theorem~F}};
\node[box] (s12) at (0,-6.7) {\textbf{\S\ref{sec:logspace}}\ A query in logspace\\ \textbf{Theorem~B}};
\node[box] (s13) at (4,-6.7) {\textbf{\S\ref{sec:reducts}}\ Witnesses on reducts\\ \textbf{Theorem~E}};
\node[box] (s14) at (8,-6.7) {\textbf{\S\ref{sec:cubic}}\ Cubic graphs\\ \textbf{Theorem~C}};
\node[box] (s15) at (12,-6.7) {\textbf{\S\ref{sec:numberings}}\ Partial numberings\\ \textbf{Theorem~I}};
\node[box] (s16) at (4,-8.4) {\textbf{\S\ref{sec:incomparable}}\ Rank versus choice\\ \textbf{Theorem~D}};
\node[box] (sA) at (8,-8.4) {\textbf{App.~\ref{app:A}}\ Size bound without rank\\ \textbf{Theorem~G}};
\draw[arr] (top.south -| s5) -- (s5);
\draw[arr] (top.south -| s4) -- (s4);
\draw[arr] (top.south -| s9) -- (s9);
\draw[arr] (s5) -- (s6);
\draw[arr] (s5) -- (s7);
\draw[arr] (s6) -- (s7);
\draw[arr] (s7) -- (s8);
\draw[arr] (s4) -- (s8);
\draw[arr] (s4) -- (s10);
\draw[arr] (s9) -- (s10);
\draw[arr] (s10) -- (s11);
\draw[arr] (s10) -- (s15);
\draw[arr] (s8) -- (s12);
\draw[arr] (s8) -- (s13);
\draw[arr] (s8) -- (s14);
\draw[arr] (s14) -- (s15);
\draw[arr] (s14) -- (sA);
\draw[arr] (s13) -- (s16);
\draw[arr] (sA) -- (s16);
\end{tikzpicture}
\caption{How the sections depend on each other. An arrow means that a section uses results of the section it starts from. Sections~\ref{sec:logic} and~\ref{sec:inputs} are used throughout. A reader interested only in Theorem~A can read Sections~\ref{sec:logic}--\ref{sec:transfer} and stop there.}
\label{fig:roadmap}
\end{figure}
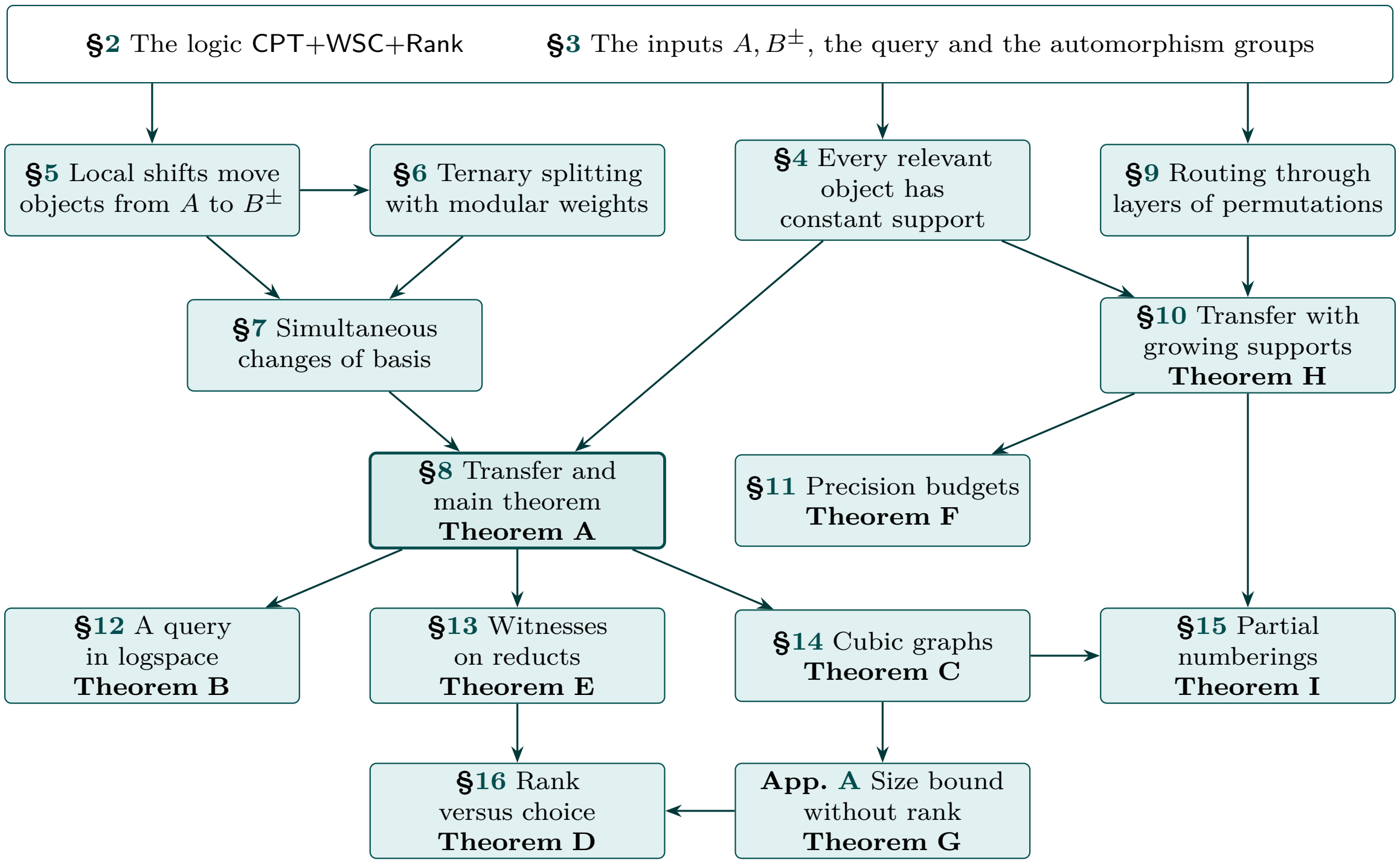

The remainder of this paper is organized as follows. Section~\ref{sec:overview} explains the proof of Theorem~A in nontechnical terms, Section~\ref{sec:scope} states precisely which operations our lower bound covers, and Section~\ref{sec:lean} describes the Lean verification. Sections~\ref{sec:logic} and~\ref{sec:inputs} define the logic, the three structures we compare and the separating query. Sections~\ref{sec:supports} to~\ref{sec:transfer} prove Theorem~A. Sections~\ref{sec:routing} to~\ref{sec:precision} develop modular routing, prove Theorem~H and establish both directions of Theorem~F. Sections~\ref{sec:logspace} and~\ref{sec:reducts} prove Theorems~B and~E. We turn to graphs in Sections~\ref{sec:cubic} and~\ref{sec:numberings}, proving Theorems~C and~I, and Section~\ref{sec:incomparable} proves Theorem~D. Appendix~\ref{app:A} proves Theorem~G and Appendix~\ref{app:B} records the verification. Figure~\ref{fig:roadmap} shows how the sections depend on each other.

\subsection{How the proof works}\label{sec:overview}

This subsection explains the proof of Theorem~A without the technical details. The formal argument in Sections~\ref{sec:logic}--\ref{sec:transfer} follows the same steps in the same order, and a reader may want to return here while reading it.

\phead{The template.} Lower bounds for symmetric logics usually follow one template, and ours does too. We build two structures that look alike on every small part but differ in a global invariant. We then show that every object the logic computes depends only on a small part of the input, called its support. An object with a small support cannot see the global invariant, so the logic answers the same way on both structures. For $\logic$ both steps need new ideas. Witnessed choice can destroy most of the symmetry of the input, and rank combines information from all over the input in a single number.

\phead{A linear system that hides its charge.} The global invariant is the solvability of a linear system. Take a connected graph, orient its edges, and fix a ring $R$. Put one unknown $z_e$ on every edge $e$ and impose at every vertex $x$ the equation $\sum_{e\ni x}\partial_{xe}z_e=b_x$, where $\partial_{xe}$ is $+1$ if $x$ is the head of $e$ and $-1$ if it is the tail. We call $b_x$ the charge at $x$. Summing all the equations gives $0=\sum_x b_x$, and conversely the system is solvable whenever the total charge $\sum_x b_x$ vanishes. A structure in the style of CFI presents such a system without revealing a solution. Every edge carries all possible values of its unknown, every vertex carries all local solutions of its equation, and relations tie the two together. Adding a constant $\beta$ to the values along a path from $x$ to $y$ moves $\beta$ units of charge between the two endpoints. Two presentations whose total charges differ therefore look alike around any small set of edges, since the difference can be pushed to a vertex outside that set.

\phead{Our three structures.} We compare an uncharged reference $A$ with two charged inputs $B^+$ and $B^-$ that answer our query differently. All three are built from many copies of the box $[L]^3$, called grids, with coordinates in the cyclic ring $R=\Z/2^{8a}\Z$, where $a=\lceil\log_2L\rceil$. Each grid carries one copy of the linear system above for every value of a sheet coordinate $t\in R$. A grid is thus a stack of $2^{8a}$ sheets, and each sheet is a box with its own system. In the reference structure every charge is zero. In the real inputs the only charge of a grid sits at a fixed corner $o$ of the box, and on sheet $t$ it equals $\rho\,(t+\delta_i)$, where $\rho=2^{4a}$ and $i$ names the grid. Here $\delta_i=0$ for every grid of $B^+$, while $B^-$ has $\delta_p=1$ at one grid $p$ and $\delta_i=0$ at all others. The element $0$ of the sheet coordinate of grid $p$ is marked. Our query asks, in a form that a logic can state and a polynomial-time algorithm can decide, whether the system on the marked sheet is solvable. The marked sheet carries total charge $0$ in $B^+$ and $\rho\neq0$ in $B^-$, so the answers differ (Proposition~\ref{prop:query}).

\phead{Charges that translations cannot see.} The sheets give the structures many automorphisms. Translating the sheets of grid $i$ by $\tau_i$ carries the system on sheet $t$ to the system on sheet $t+\tau_i$ and changes the charge by $\rho\tau_i$. Because $\rho^2=0$ in $R$, every translation by a multiple of $\rho$ leaves all charges unchanged and extends to an automorphism. The mark forces $\tau_p=0$. Hence $B^+$ and $B^-$ have the same automorphism group $N$, and $N$ still contains a very large group of translations. There is a simple way to picture the two inputs. If we forget the marks, translating the sheets of grid $p$ by $-1$ carries $B^+$ onto $B^-$. So $B^-$ is just $B^+$ with the mark moved from sheet $0$ to sheet $1$ of grid $p$, and the query asks whether the charge $\rho t$ on the marked sheet $t$ vanishes.

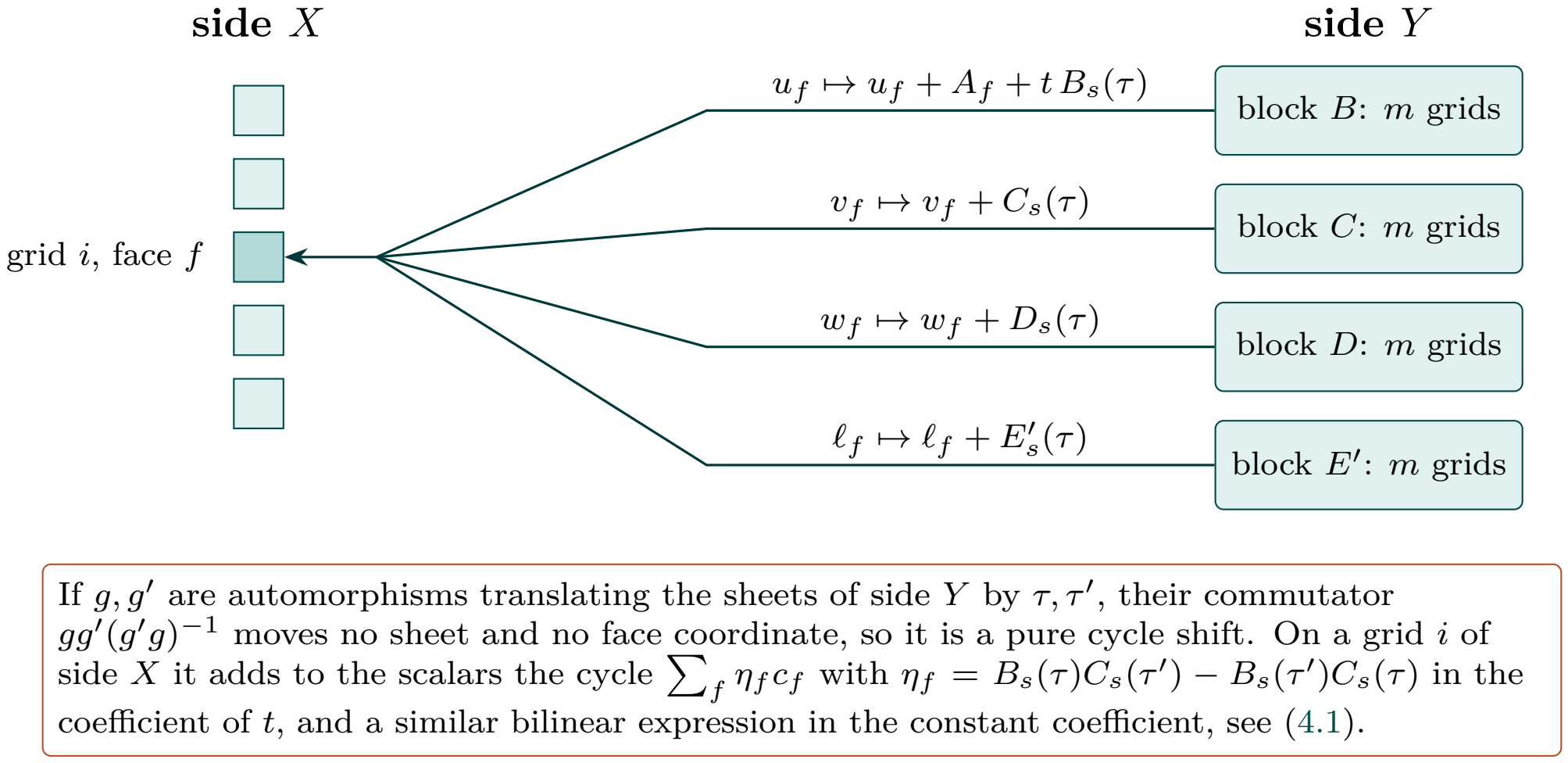
\begin{figure}[t]
\centering
\begin{tikzpicture}[nohyph,
  cube/.style={draw=teal!60!black, fill=soft, minimum size=0.42cm, inner sep=0pt},
  blk/.style={draw=teal!60!black, rounded corners=2pt, fill=soft, minimum width=2.6cm, minimum height=0.75cm, align=center, font=\scriptsize},
  arr/.style={-{Stealth[length=2mm]}, teal!45!black, semithick},
  lab/.style={font=\scriptsize, anchor=east, inner sep=1pt}]
\node[font=\small\bfseries] at (0,3.05) {side $X$};
\foreach \k in {0,1,3,4} \node[cube] at (0,2.3-\k*0.62) {};
\node[cube, fill=teal!30] (gi) at (0,2.3-2*0.62) {};
\node[font=\scriptsize, left=3pt of gi] {grid $i$, face $f$};
\node[font=\small\bfseries] at (9.4,3.05) {side $Y$};
\node[blk] (bB) at (9.4,2.3) {block $B$: $m$ grids};
\node[blk] (bC) at (9.4,1.3) {block $C$: $m$ grids};
\node[blk] (bD) at (9.4,0.3) {block $D$: $m$ grids};
\node[blk] (bE) at (9.4,-0.7) {block $E'$: $m$ grids};
\coordinate (hub) at (1.0,1.06);
\foreach \b/\t in {bB/{$u_f\mapsto u_f+A_f+t\,B_s(\tau)$}, bC/{$v_f\mapsto v_f+C_s(\tau)$}, bD/{$w_f\mapsto w_f+D_s(\tau)$}, bE/{$\ell_f\mapsto\ell_f+E'_s(\tau)$}} {
  \draw[teal!45!black, semithick] (\b.west) -- ++(-4.3,0) coordinate (k\b) -- (hub);
  \node[font=\scriptsize, above, inner sep=1.5pt] at ($(\b.west)+(-2.15,0)$) {\t};
}
\draw[arr] (hub) -- (gi.east);
\node[draw=warm, rounded corners=2pt, align=left, font=\scriptsize, text width=12.6cm, fill=white] at (4.6,-2.35)
 {If $g,g'$ are automorphisms translating the sheets of side $Y$ by $\tau,\tau'$, their commutator $gg'(g'g)^{-1}$ moves no sheet and no face coordinate, so it is a pure cycle shift. On a grid $i$ of side $X$ it adds to the scalars the cycle $\sum_f\eta_f c_f$ with $\eta_f=B_s(\tau)C_s(\tau')-B_s(\tau')C_s(\tau)$ in the coefficient of $t$, and a similar bilinear expression in the constant coefficient, see~\eqref{eq:commutator}.};
\end{tikzpicture}
\caption{How the two sides are coupled. Each grid $i$ on side $X$ has four coordinates $u_f,v_f,w_f,\ell_f$ for every face $f$, and each slot $s=(i,f)$ has four linear forms $B_s,C_s,D_s,E'_s$ that read the sheet translations $\tau$ of the four blocks of side $Y$. The same holds with the sides exchanged. The scalar of every edge state is twisted by products of face coordinates, so automorphisms do not commute, and their commutators are cycle shifts.}
\label{fig:coupling}
\end{figure}

\phead{Commutators pin down supports.} A program that computes an object $x$ from fixed parameters commutes with every automorphism that fixes the parameters, so the stabilizer of $x$ contains the stabilizer of the parameters. In the classical CFI construction the automorphism group is abelian, and a large stabilizer says little about the support. Our grids are coupled so that the group is not abelian. Every face of every grid carries four further coordinates, and every state of an edge stores the coordinates of the faces around that edge. The scalar of the state is twisted by products of face coordinates, as in a Heisenberg group. Shifting one face coordinate and then another gives a different result from doing the same in the opposite order, and the difference is a shift of the scalars along a cycle. Such cycle shifts are exactly the symmetries that CFI structures are built from. The grids are split into two sides, and linear forms tie the face coordinates of each grid to the sheet translations of the grids on the other side (Figure~\ref{fig:coupling}). A commutator of two automorphisms that translate sheets on one side is therefore a cycle shift inside the grids of the other side.

The central estimate (Proposition~\ref{prop:support}) says that if a subgroup $J$ of the automorphism group still projects onto a subgroup of index $2^{O(a)}$ in the translations, then $J$ contains every cycle shift that vanishes on a fixed set of $O(1)$ edges. An object whose stabilizer retains most of the translations therefore has a support of constant size, even if its stabilizer has lost almost everything else. Two ingredients make the estimate work. The linear forms are chosen in Lemma~\ref{lem:forms} so that the commutators cannot all be small on many faces at once. A filling argument for dual chains in small boxes (Lemma~\ref{lem:filling}) then turns a statement about few faces into a statement about few edges.

Why should stabilizers retain most of the translations? Because objects have polynomial size. If a group fixes an object, it permutes the members of that object, and by the orbit-stabilizer theorem the subgroup that fixes one member has index at most the size of the object. The input has size $n=2^{\Theta(a)}$, so fixing one more polynomially sized piece of data costs $O(a)$ bits of index. The logarithm of this index, measured on the projection to the translations, is what we call the cost of an object (Section~\ref{sec:transfer}).

\phead{Witnessed choices cannot remove that structure.} A witnessed choice can destroy a great deal of symmetry. Its witnesses, however, are automorphisms of the input, so they lie in $N$, and the elements of $N$ that fix the history of the run act transitively on every choice set that a successful run uses. Elements of $N$ translate sheets only by multiples of $\rho$, and the cost ignores such translations. A choice therefore costs nothing. We show that the projection of the stabilizer of the entire choice history to the translations, taken modulo multiples of $\rho$, never shrinks along a run (Section~\ref{sec:transfer}). Supports therefore stay constant throughout any computation, however many choices it makes.

\begin{figure}[t]
\centering
\begin{tikzpicture}[nohyph,
  struct/.style={draw=teal!60!black, rounded corners=3pt, fill=soft, align=center, font=\small, minimum width=3.6cm, minimum height=1.0cm, line width=0.8pt},
  note/.style={align=center, font=\scriptsize, text width=4.3cm},
  arr/.style={-{Stealth[length=2.2mm]}, teal!45!black, thick}]
\node[struct] (A) at (0,0) {reference $A$};
\node[struct] (Bp) at (-5.2,0) {charged input $B^+$};
\node[struct] (Bm) at (5.2,0) {charged input $B^-$};
\node[note, below=2pt of A] {no charges\\ automorphism group $H\supseteq H_0\supseteq N$\\ auxiliary evaluation: witnesses only from $N$, but equivariant under $H_0$};
\node[note, below=2pt of Bp] {marked sheet has charge $0$\\ automorphism group $N$\\ actual evaluation};
\node[note, below=2pt of Bm] {marked sheet has charge $\rho$\\ automorphism group $N$\\ actual evaluation};
\draw[arr] (A.west) -- node[above, font=\scriptsize, align=center] {local shifts\\ $\Phi_d$} (Bp.east);
\draw[arr] (A.east) -- node[above, font=\scriptsize, align=center] {local shifts\\ $\Phi_d$} (Bm.east -| Bm.west);
\draw[densely dashed, warm, thick, {Stealth[length=2mm]}-{Stealth[length=2mm]}] (Bp.north) to[bend left=18] node[above, font=\scriptsize, text=warm] {same outcome on every fixed program} (Bm.north);
\end{tikzpicture}
\caption{The comparison through a third structure. Neither real input is compared with the other directly. Each is compared with the same auxiliary evaluation on the uncharged reference $A$, whose larger symmetry group drives the support estimate. Local shifts transport the objects of that evaluation to either real input (Lemma~\ref{lem:transport}, Proposition~\ref{prop:basis} and Proposition~\ref{prop:transfer}).}
\label{fig:three}
\end{figure}
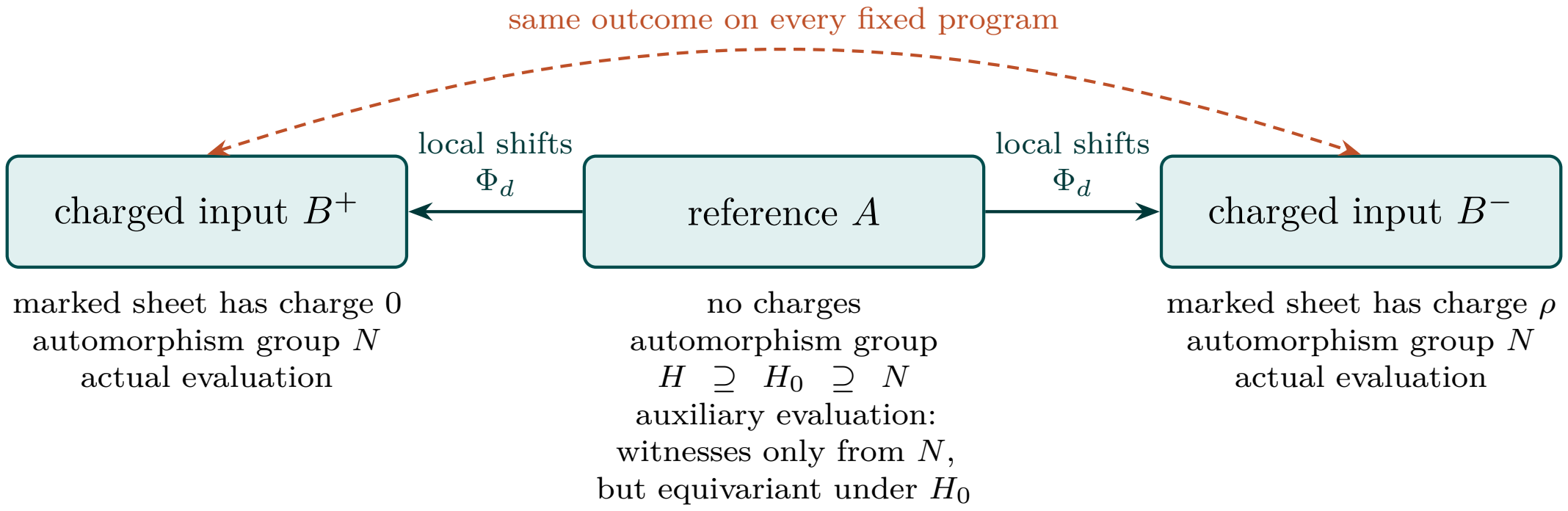

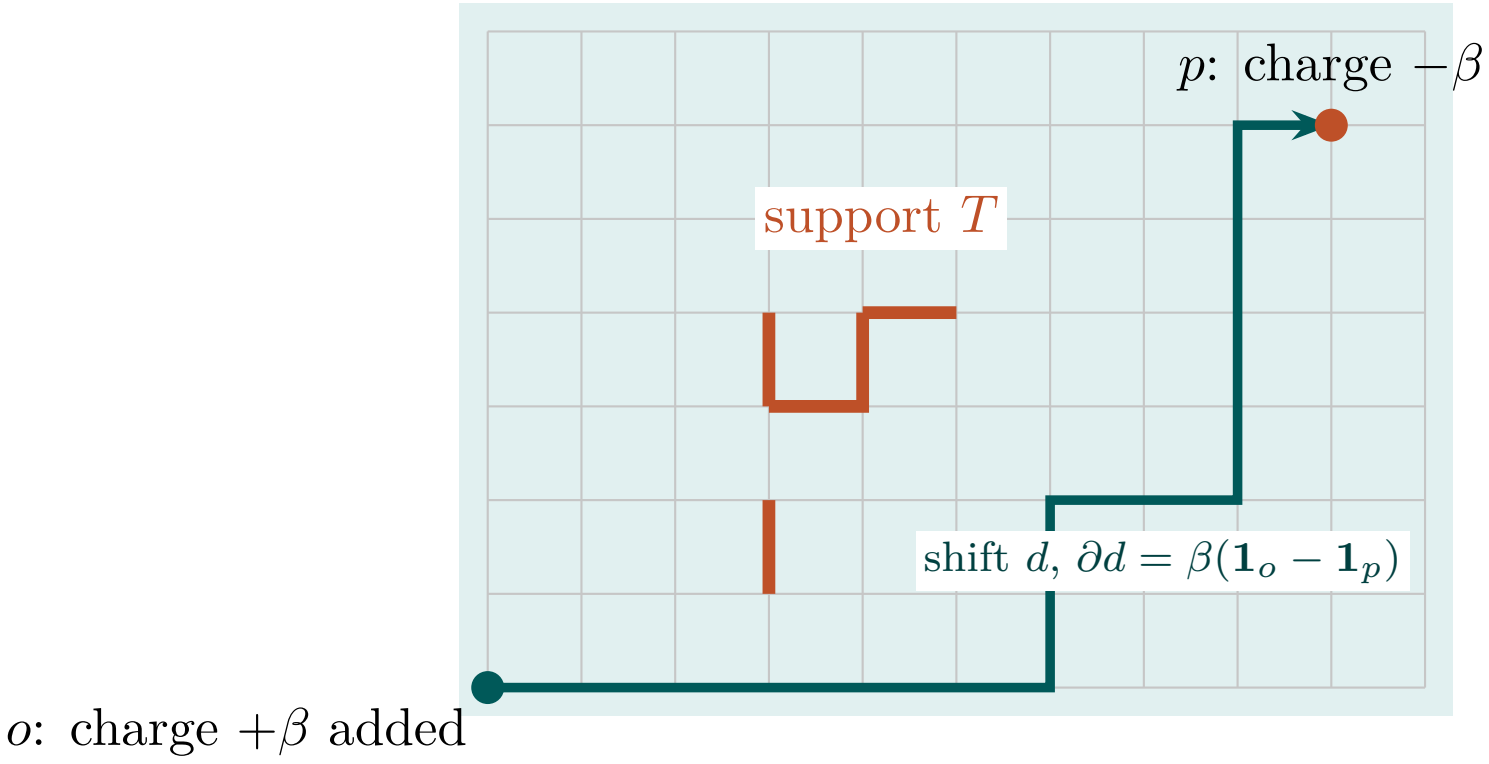
\begin{figure}[t]
\centering
\begin{tikzpicture}[scale=0.62]
\fill[soft] (-0.3,-0.3) rectangle (10.3,7.3);
\foreach \x in {0,...,10} \draw[gray!45] (\x,0) -- (\x,7);
\foreach \y in {0,...,7} \draw[gray!45] (0,\y) -- (10,\y);
\draw[warm, line width=2.4pt] (3,3) -- (4,3) -- (4,4);
\draw[warm, line width=2.4pt] (3,4) -- (3,3);
\draw[warm, line width=2.4pt] (4,4) -- (5,4);
\draw[warm, line width=2.4pt] (3,1) -- (3,2);
\node[warm, font=\small, fill=white, inner sep=1.5pt] at (4.2,5.0) {support $T$};
\draw[teal!70!black, line width=1.8pt, -{Stealth[length=2.6mm]}] (0,0) -- (2,0) -- (2,0) -- (6,0) -- (6,2) -- (8,2) -- (8,6) -- (9,6);
\fill[teal!70!black] (0,0) circle (5pt);
\fill[warm] (9,6) circle (5pt);
\node[below left, font=\small] at (0,0) {$o$: charge $+\beta$ added};
\node[above, font=\small] at (9,6.15) {$p$: charge $-\beta$};
\node[font=\scriptsize, teal!50!black, fill=white, inner sep=1.5pt] at (7.2,1.35) {shift $d$, $\partial d=\beta(\one_o-\one_p)$};
\end{tikzpicture}
\caption{A local shift, drawn in two dimensions. The reference $A$ has no charge, while a charged input has charge $\beta$ at the corner $o$. The shift $d$ adds values along a path from $o$ to a vertex $p$, so it creates the missing charge at $o$ and leaves a compensating charge $-\beta$ at $p$. An object supported on the small edge set $T$ only sees $d$ on $T$, and $p$ lies in the large component of the grid that remains after deleting $T$. Every vertex whose star lies in $T$ is different from $p$, so the transported configurations satisfy the vertex equations of the charged input.}
\label{fig:localshift}
\end{figure}

\phead{Comparison through a third structure.} The support estimate uses translations that are not multiples of $\rho$, and these are not automorphisms of the real inputs. We therefore compare each real input with an auxiliary evaluation on the uncharged reference $A$ (Figure~\ref{fig:three}). The marked automorphism group $H_0$ of $A$ contains all translations of the unmarked grids. The auxiliary evaluator accepts only witnesses from $N$, as the real evaluators do. Since $N$ is a normal subgroup of $H_0$, the rule ``witnesses come from $N$'' is preserved by conjugation with elements of $H_0$, so the auxiliary evaluation is still equivariant under all of $H_0$, and the support estimate applies to it. Local shifts then transport hereditarily finite objects from $A$ to either real input. A local shift adds the missing charge at the corner $o$ and pushes a compensating charge to a vertex far from every edge under consideration (Figure~\ref{fig:localshift}). It preserves membership, equality, cardinality, the size of transitive closures and witness graphs. Each real evaluation therefore agrees with the auxiliary one, in success, in failure and in its answer, and hence the two real evaluations agree with each other.

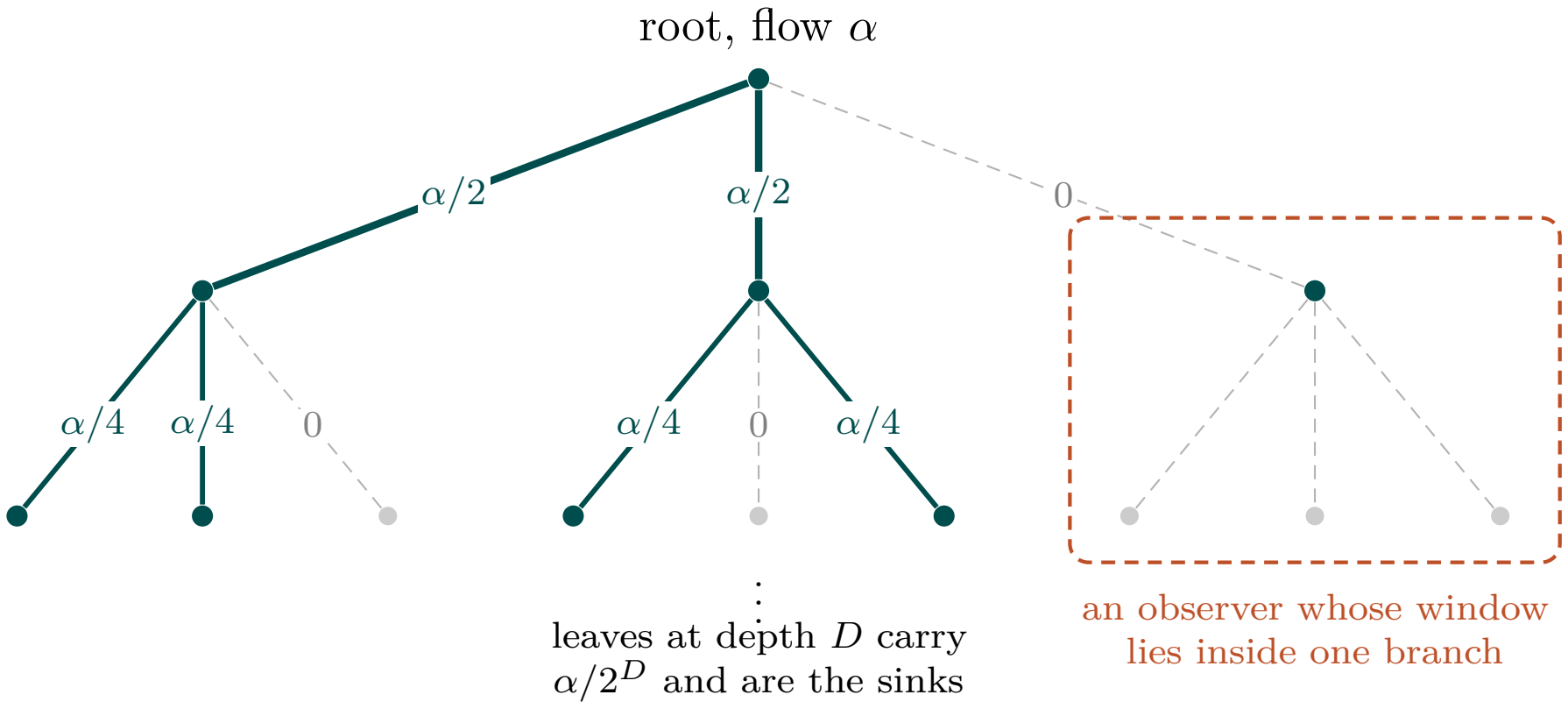
\begin{figure}[t]
\centering
\begin{tikzpicture}[nohyph,
  nd/.style={circle, fill=teal!60!black, inner sep=1.6pt},
  ghost/.style={circle, fill=gray!40, inner sep=1.4pt},
  amt/.style={font=\scriptsize, fill=white, inner sep=0.8pt},
  x=1cm, y=1cm]
\node[nd, label={[font=\small]above:root, flow $\alpha$}] (r) at (0,0) {};
\node[nd] (a) at (-4.2,-1.6) {};
\node[nd] (b) at (0,-1.6) {};
\node[nd] (c) at (4.2,-1.6) {};
\draw[teal!60!black, line width=1.6pt] (r) -- node[amt, pos=0.55] {$\alpha/2$} (a);
\draw[teal!60!black, line width=1.6pt] (r) -- node[amt, pos=0.55] {$\alpha/2$} (b);
\draw[gray!60, densely dashed] (r) -- node[amt, pos=0.55, text=gray] {$0$} (c);
\node[nd] (a1) at (-5.6,-3.3) {}; \node[nd] (a2) at (-4.2,-3.3) {}; \node[ghost] (a3) at (-2.8,-3.3) {};
\draw[teal!60!black, line width=1.1pt] (a) -- node[amt, pos=0.6] {$\alpha/4$} (a1);
\draw[teal!60!black, line width=1.1pt] (a) -- node[amt, pos=0.6] {$\alpha/4$} (a2);
\draw[gray!60, densely dashed] (a) -- node[amt, pos=0.6, text=gray] {$0$} (a3);
\node[nd] (b1) at (-1.4,-3.3) {}; \node[ghost] (b2) at (0,-3.3) {}; \node[nd] (b3) at (1.4,-3.3) {};
\draw[teal!60!black, line width=1.1pt] (b) -- node[amt, pos=0.6] {$\alpha/4$} (b1);
\draw[gray!60, densely dashed] (b) -- node[amt, pos=0.6, text=gray] {$0$} (b2);
\draw[teal!60!black, line width=1.1pt] (b) -- node[amt, pos=0.6] {$\alpha/4$} (b3);
\node[ghost] (c1) at (2.8,-3.3) {}; \node[ghost] (c2) at (4.2,-3.3) {}; \node[ghost] (c3) at (5.6,-3.3) {};
\foreach \z in {c1,c2,c3} \draw[gray!60, densely dashed] (c) -- (\z);
\node[font=\scriptsize] at (0,-3.85) {$\vdots$};
\node[font=\scriptsize, align=center, text width=6cm] at (0,-4.4) {leaves at depth $D$ carry $\alpha/2^D$ and are the sinks};
\draw[warm, thick, densely dashed, rounded corners=4pt] (2.35,-1.05) rectangle (6.05,-3.65);
\node[warm, font=\scriptsize, align=center, text width=3.6cm] at (4.2,-4.15) {an observer whose window lies inside one branch};
\end{tikzpicture}
\caption{Ternary splitting (Lemma~\ref{lem:ternary}). At each node the incoming amount is halved and sent down two of the three branches. Each of the three ways to choose the empty branch has weight $1/3$, independently at every node. Suppose that all observed vertices lie inside one branch, as in the dashed window. In two of the three choices that branch receives $\alpha/2$, and the observers cannot tell these two choices apart, so together they carry weight $2/3$, which is $0$ modulo $2$. Only the choice that sends nothing into the branch survives, and it shows no violation of conservation. An induction down the tree turns this cancellation modulo $2$ into cancellation modulo $2^b$.}
\label{fig:ternary}
\end{figure}

\phead{Rank.} A matrix is indexed by sets whose members have different supports, so a single local shift does not give a change of basis. We average many shifts instead. The average must look like a valid shift to every small group of observers at once, namely the supports of any two indices. With ordinary probabilities this fails, because the compensating charge has to end somewhere, and an observer placed there would see it with positive probability. Weights modulo a power of two can do it. We spread the charge down a ternary tree, sending half of it down two of the three branches at each node (Figure~\ref{fig:ternary}). The events in which a small set of observers would see the charge disappear come in pairs of equal weight, and these cancel modulo $2$ at each level of the tree (Section~\ref{sec:splitting}). The charge is divisible by a high power of two, so it can be halved many times, and this lets the construction work modulo every power of two up to $2^{a/2}$. The averaged maps are invertible, because each is a combination of symmetries of a finite $2$-group with total weight one. Character projectors over $\Z[1/2]$ handle odd characteristic. This gives simultaneous changes of basis for every matched diagram of matrices, over every finite field (Proposition~\ref{prop:basis}).

\phead{From constant to growing supports.} The ternary tree costs a factor of three in width for each additional level, which limits it to observers of constant size. To handle many observed edges, we replace it by layers of permutations (Section~\ref{sec:routing}). Although the order of the symmetric group is even, the operator that averages binary words over all permutations of their positions has an integral expansion once its odd denominators are cleared. One unobserved layer then makes the later observations cancel jointly with the unwanted sinks of the charge. A truncated multiplicative character gives a converse: with $2$-adic precision $b$ in a ring $\Z/2^t\Z$, no family of weights hides the charge from observers that see about $2^{t-b}$ edges (Corollary~\ref{cor:precisionwidth}). The same character also yields the simulation of extra precision in Theorem~F.

\phead{Related techniques.} The CFI construction~\cite{CFI92} underlies all lower bounds of this kind. We build on the charged grids and the local cochain method of~\cite{OpenAI-CPT,OpenAI-WSC}, on the method of~\cite{Lichter21} for distributing twists over cyclic rings, and on the formalism of witnessed symmetric choice in~\cite{LS23}. The fact that central moves which are commutators force large orbits was used for symmetric algebraic proofs in~\cite{Sheshadri26}.

Throughout the paper, $\log$ without a subscript denotes $\log_2$.

\subsection{Scope}\label{sec:scope}

Our witnessed choice follows~\cite{LS23}. Witnesses are permutation graphs of automorphisms of the whole input that fix the parameters and every earlier state, and evaluation uses the bounded evaluator of~\cite{LS23}. Theorem~A also holds in two stronger settings. In the first, explicit witnesses are replaced by a semantic test of transitivity under the stabilizer of the parameters and the history. In the second, the logic may ask whether some automorphism maps one tuple to another (Section~\ref{sec:logic}). On uncolored graphs such an orbit test does add power (Corollary~\ref{cor:orbit}), so the second part of Theorem~C is stated for explicit witnesses. The lower bound allows every finite field, and every fixed finite ring, in the matrix operations. It does not cover witnesses checked on arbitrary reducts, unrestricted interpretations, or unrestricted operators on rings and permutation groups. Theorem~E shows that witnesses on reducts are genuinely stronger. The general question whether some logic captures polynomial time remains open.

\subsection{Lean verification}\label{sec:lean}

The Lean proof of the separation in Theorem~A gives an explicit polynomial-time algorithm for a query on 33 binary relations. It also constructs two families of inputs on which the query has opposite answers. For every fixed program with full-input witnessed choice and field rank, the proof shows that, for all sufficiently large $L$, the program either fails on both inputs or returns the same Boolean on both. A separate Lean project proves the integral permutation construction and the joint cancellation law of Section~\ref{sec:routing}. Appendix~\ref{app:B} describes both projects and lists the arguments that are proved only in the text.

\section{The logic}\label{sec:logic}

This section fixes the logic $\logic$ for which we prove the lower bound. It has three parts: choiceless polynomial time with counting, which computes with hereditarily finite sets; witnessed symmetric choice in the sense of~\cite{LS23}; and matrix operations over finite fields that are invariant under changes of basis, such as rank. We also record two stronger semantic operations that the lower bound tolerates. The definitions follow~\cite{BGS99} and~\cite{LS23} closely. What matters for the rest of the paper is a symmetry that all three parts share. Whatever a program computes from given parameters, an automorphism of the input that fixes the parameters also fixes the result.

\phead{Hereditarily finite objects and ordinary operations.} Programs compute with atoms, which are the elements of the input, and with hereditarily finite sets over them. A hereditarily finite set is a finite set whose members are atoms or again hereditarily finite sets. With atoms $a$ and $b$, for example, $\{a,\{a,b\}\}$ and $\{\varnothing,\{\varnothing\}\}$ are hereditarily finite sets. A set built without atoms, like the second one, is called pure. Pure sets encode numbers and strings, and they are the outputs that can be compared across different inputs.

The basic operations are the set of atoms, the empty set, unordered pairing, union, extraction of a unique element and cardinality as a finite ordinal, with the standard empty defaults on invalid arguments. Tests include equality, membership and the input relations on atoms. Boolean operations, guarded comprehension and iteration are as in~\cite[Sections~2--3]{LS23}. Comprehension collects the values of a term over those members of a set that satisfy a guard. An iteration starts at the empty set, applies a term repeatedly, and returns its first stationary value, or the prescribed empty default once it exceeds the polynomial bound on the number of stages or on transitive size. We write $\TC(x)$ for the proper transitive closure of $x$, which is the set of all objects that occur inside $x$ at any depth, and we call $|\TC(x)|$ the hereditary size of $x$. The size of each tested candidate itself is also compared against the bound. For fixed syntax and polynomially bounded arguments, induction on syntax shows that every returned value, and every candidate tested against a bound, has polynomial hereditary size. Different parts of a program may use different polynomial exponents.

None of these operations ever selects an atom. An automorphism $g$ of the input acts on hereditarily finite sets by acting on their atoms, and every term $T$ satisfies $T(g\bar a)=g\,T(\bar a)$. In particular an object computed from parameters $\bar a$ is fixed by every automorphism that fixes $\bar a$.

\phead{Witnessed symmetric choice.} This operator gives programs a controlled way to choose. Consider a directed cycle. Its automorphisms are the rotations, all vertices look alike, and a choiceless program cannot single out one of them. A choice call may nevertheless pick a vertex $v$ from the set of all vertices, because for any two vertices the rotation that takes one to the other is an automorphism. Once $v$ is fixed, following the edges from $v$ orders the cycle, and an ordinary computation on the ordered structure can do the rest. The final answer cannot depend on $v$, since a rotation maps the computation for one choice onto the computation for another. Witnessed symmetric choice turns this argument into part of the program, which must list the rotations as witnesses. The general definition is as follows.

A choice call has fixed parameters $\bar a$. It starts with the state $s_0=\varnothing$. At stage $i$ it forms the choice set $D_i=D(\bar a,s_i)$, chooses an element $c_i\in D_i$, and sets $s_{i+1}=S(\bar a,s_i,c_i)$, using a stipulated singleton code for the choice if required. An empty choice set may use a fixed empty dummy, or trigger failure if that convention is adopted. The first repetition $s_{t+1}=s_t$ ends the run, with terminal state $s_t$.

For every stage $0\le i\le t$ the call evaluates a witness term $M_i=M(\bar a,s_t,s_i)$. This includes the choice that produces $s_{t+1}=s_t$, since stopping must itself be independent of the choice. The members of $M_i$ must be permutation graphs of automorphisms of the whole input, each fixing $\bar a,s_0,\dots,s_i$ individually. The permutation graph of an automorphism $g$ is the set of ordered pairs $(x,gx)$, coded as a hereditarily finite set. For every ordered pair of elements of $D_i$, some member must map the first to the second. Earlier raw choices need not be fixed. The output is a predicate on $\bar a$ and $s_t$. Because the witness term may refer to the terminal state, it can use everything the run has built, as the rotations above are defined from the order that the choice produced. We use the bounded evaluation algorithm of~\cite[Lemma~8]{LS23}. It returns failure $\dagger$ on timeout, on oversized states and on invalid witnessing. All subexpressions may themselves use choice. Witness checks always refer to the whole input, including relations that the call does not mention. Section~\ref{sec:reducts} shows that this convention matters.

\phead{One witnessed path suffices.} The witness conditions make the outcome of a call independent of the choices. If one sequence of choices is witnessed, then every sequence of choices gives a successful run with the same output. To see this, take the first stage at which a different choice is made, and apply to the rest of the original run the witness that maps the original choice to the new one. That witness fixes the prefix of states, so by equivariance the modified run has the same witness checks, the same length, the same sizes and the same output. Iterating this argument proves the claim, as in~\cite[Lemma~4 and Corollary~5]{LS23}. The argument works for any allowed group of automorphisms, provided the subexpressions are equivariant for that group. We use it in Section~\ref{sec:transfer} for a group smaller than the full automorphism group. We also allow deterministic tests for $\dagger$, or a fixed default in its place. Such tests use the complete outcome of a subcall and have no access to partially computed states of failed runs.

\phead{Matrix operations.} Rank logic adds an operator that computes the rank of a matrix over a finite field whose rows and columns are indexed by definable sets. These index sets carry no order, so a matrix in a choiceless program is a function from the product of two unordered sets to the field. Only quantities that do not depend on a listing of the rows and columns make sense for it. Rank is such a quantity, and so is every quantity that is invariant under arbitrary changes of basis. We allow all such operations at once.

A matrix expression specifies a coefficient field by an ordered pure code, finite sets of indices by terms, and matrix entries by expressions in the parameters and the relevant indices. Products of index sets are allowed through tuple coding. A single expression may involve a fixed finite diagram of rectangular matrices, with common index sets identified as the syntax specifies. The result is a Boolean or a pure value of polynomial size that is invariant under simultaneous changes of bases
\[
M_{ji}\longmapsto S_jM_{ji}S_i^{-1}.
\]
One may include a distinguished scalar space whose basis is fixed. This covers rank and linear solvability, with the right side represented as a map from the scalar space. The field may vary between calls, and every finite field is allowed, given for example by ordered arithmetic tables. For a logic with evaluation in polynomial time, the operations and the checks on codes must have evaluators that run in polynomial time. The lower bound uses only invariance, the size bounds and equality of the pure coefficient codes. A failed entry evaluation propagates unless it is handled inside that evaluation. In the ring version we use finite unital rings and invertible matrices on free modules, and the intertwiners constructed below even have central coefficients. Indices are freely chosen hereditarily finite objects. Supplying a preferred order on them as a basis is outside this definition.

\phead{Two stronger operations.} The argument also tolerates two semantic operations. They need not be computable in polynomial time, and we treat them as upper bounds on what a program can do and not as algorithms. Firstly, a choice call may check transitivity under the entire stabilizer of the parameters and the history, instead of listing explicit witnesses. Secondly, a program may ask whether some automorphism maps one hereditarily finite tuple of fixed length to another while fixing further parameters. Where explicit witnesses matter, we say so.

\section{Two charged inputs and an uncharged reference}\label{sec:inputs}

We now build the three structures. All of them are assembled from many grids, each a copy of the box $[L]^3$ carrying states over the cyclic ring $R$. The grids are split into two sides, and linear forms couple the face coordinates of each grid to the sheet translations of the grids on the other side. The uncharged reference $A$ and the two charged inputs $B^+$ and $B^-$ differ only in the charges in their vertex equations. At the end of the section we give the separating query and compute the automorphism groups.

The construction has three layers, and each has a job in the proof. The first layer is a linear system on one grid, as described in Section~\ref{sec:overview}. Every edge carries a scalar, every vertex an equation, and the structure lists all states of every edge and all local solutions at every vertex, so that the solvability of the system is a global property that no single atom reveals. The second layer is the sheet coordinate. A grid holds one copy of the system for each sheet $t\in R$, and translations of the sheet coordinate are the large group of symmetries on which the support estimate of Section~\ref{sec:supports} runs. The third layer is the face coordinates and the linear forms that couple the two sides. They make the symmetries fail to commute, and the commutators are what forces supports to be small. A reader who wants to see where each relation below is used can look ahead to the action formula~\eqref{eq:action}, which lists every symmetry of the construction.

\phead{The box and the parameters.} Consider the grid graph on $[L]^3$, in which two points are adjacent when they differ by one in a single coordinate. Orient each edge in the increasing coordinate direction. Write $V$, $E$ and $\Faces$ for its vertices, edges and unit square faces. Let $\partial$ be incidence, with $-1$ at the tail of an edge and $+1$ at its head. Choose an orientation of each face and write $c_f$ for its signed edge boundary, a vector in $\Z^E$ with four nonzero entries $\pm1$. We use the parameters
\[
a=\lceil\log_2L\rceil,\qquad R=\Z/2^{8a}\Z,\qquad \rho=2^{4a},\qquad F=|\Faces|,\qquad m=(F+1)^4.
\]
In particular $\rho^2=0$ in $R$. The ring has $8a$ bits of precision, and the charge scale $\rho$ sits exactly in the middle, so that products of two multiples of $\rho$ vanish while a multiple of $\rho$ can still be halved $4a$ times. Take two sides of $4m$ indices each, with disjoint union $I$. Each side consists of four blocks of $m$ indices, named $B$, $C$, $D$ and $E'$. Every index $i\in I$ names one grid. Put $U=R^I$, the group of all sheet translations. A slot $s=(i,f)$ consists of an index $i\in I$ and a face $f\in\Faces$. Each slot has four row forms $B_s,C_s,D_s,E'_s$, defined on the four respective blocks of the opposite side. Thus $B_s$ is a linear form in the $m$ sheet translations of the block $B$ on the other side, and similarly for the others. The forms are chosen in Lemma~\ref{lem:forms}.

\phead{Blocks and vocabulary.} The atoms of each structure are grouped into blocks. A total preorder lists the blocks in a common order in all three structures, so every automorphism maps each block to itself, and the blocks play the role of colors. The coordinates below describe the structures externally. The structures themselves only see the relations. A copy of the ring used for labels is ordered, with singleton blocks, so its elements are individually named. Each variable copy of $R$ carries its directed cyclic successor $t\mapsto t+1$, so before further constraints it admits exactly the translations. For every index $i$ we use one such sheet block $T_i$. In both real structures we mark the element $0$ in one fixed sheet block $T_p$, and the reference $A$ carries the same mark. We also use the unmarked version of $A$, for its larger automorphism group.

The outputs of the forms on the sheet blocks are recorded in fresh ring blocks. Each sum is enforced by a succession of ternary addition constraints starting from a marked zero, using distinct partial blocks. The deterministic construction of the forms in Lemma~\ref{lem:forms} uses only coefficients zero and one, and a zero output receives a marked zero of its own. Every translation $\tau\in U$ of the sheet blocks then extends uniquely through these constraints, and translates each output block by the corresponding form value. In this way the structure computes the forms without ever naming a sheet: if the sheets of the opposite side move by $\tau$, the output block of $B_s$ moves by $B_s(\tau)$.

\phead{Slot blocks.} For each slot $s=(i,f)$ add a block of pairs $(t,u)$, projecting to $t\in T_i$. The second entry $u$ is the first face coordinate of face $f$ in grid $i$ on sheet $t$. For consecutive sheets, relate $(t,u)$ and $(t+1,u')$ to the element $u'-u$ of the output block of $B_s$. Translating the sheets by $\tau$ then forces
\[
u\longmapsto u+A_s+tB_s(\tau)
\]
with an arbitrary offset $A_s\in R$. Indeed, varying both arguments first shows that each fibre map is a translation, and the difference of the translations on consecutive fibres must be $B_s(\tau)$. So the face coordinate $u$ moves by an amount that grows linearly with the sheet, with slope given by a form evaluated on the other side.

\phead{Edge states.} For each index $i$ and edge $e$ we have one block containing all states
\[
y=\bigl(t,(u_f,v_f,w_f,\ell_f)_{f\ni e},z\bigr),
\]
one quadruple of face coordinates for each face $f$ containing $e$, and one scalar $z$. There are projections to $t$, to the pairs $(t,u_f)$, and to the output blocks of $C_s$, $D_s$ and $E'_s$ for $v_f$, $w_f$ and $\ell_f$. For two states $y,y'$ of the same block and the same sheet there is a relation to the ordered label
\begin{equation}\label{eq:Delta}
\Delta(y,y')=z'-z-\sum_{f\ni e}c_f(e)\bigl[u_f(v'_f-v_f)+w_f(\ell'_f-\ell_f)\bigr].
\end{equation}
Inside an edge block and on a single sheet, the structure compares scalars only through the label $\Delta(y,y')$, which says how far $y'$ lies from $y$ after a correction by products of face coordinates. Absolute values of scalars are invisible. Finally, a ternary relation inside the block relates states over the sheets $t,t+1,t+2$ with identical lists of $v$ and $\ell$ coordinates and scalars satisfying $z_2-2z_1+z_0=0$. This progression relation forces the scalar offset of any automorphism to depend affinely on $t$.

\phead{Vertex configurations and charges.} For each index $i$ and vertex $x\in V$ there is one block of configurations. A configuration chooses a common sheet $t$ and one state on every edge incident to $x$. For each face through $x$, the four coordinates of that face agree on its two edges at $x$. The scalars satisfy the vertex equation
\begin{equation}\label{eq:vertex}
\sum_{e\ni x}\partial_{xe}z_e=b_{i,x}(t).
\end{equation}
So a configuration is a local solution of the system at $x$. The selected states are recorded by an incidence relation, together with the projection to $t$, and the sign of incidence by a separate pair of predicates. Fix a corner $o$ of the box. In the reference structure $A$ all charges vanish. In $B^+$ and $B^-$ the charges are
\[
b_{i,x}(t)=\rho\,(t+\delta_i)\,[x=o],\qquad\text{with }\delta_i=0\text{ for all $i$ in }B^+,\qquad\delta_i=[i=p]\text{ in }B^-.
\]
Here $[x=o]$ is $1$ if $x=o$ and $0$ otherwise. On sheet $t$ of grid $i$ the only charge sits at the corner $o$ and equals $\rho(t+\delta_i)$.

\phead{Encoding.} We use fixed unary role tags and binary projections. A ternary constraint is encoded by one block of true tuple atoms per scope, with three position projections. This keeps the arity at two. The argument blocks of every scope are fixed by the preorder, and every permutation preserving the constraint extends uniquely to the tuple atoms. Projection relations of the same role may share a symbol, since their targets lie in separate blocks. Every edge meets at most four faces and every vertex at most twelve, and every atom has a bounded number of unconstrained coordinates. All sizes are polynomial in $L$, so $\log_2n=\Theta(a)$ for the number $n$ of atoms. The three structures have the same cardinality, because the vertex equation determines one scalar with unit coefficient and all other scopes have the same size. In this ring version the preorder classes grow with $L$.

\subsection{The separating query}\label{sec:query}

A global solution of the system on the marked sheet would be a choice of one configuration at every vertex, such that the configurations at the two ends of each edge select the same state there. A logic cannot pick configurations, so the query allows weighted combinations instead. The weights $\lambda_c$ below form a formal average over the configurations at each vertex, and the unknown $\mu_y$ records the averaged label of the selected states, measured from a reference state $y$. Equation~\eqref{eq:query} asks that the two ends of every edge agree on this average. A global solution gives point masses that satisfy the system. The proof of Proposition~\ref{prop:query} shows that a nonzero total charge makes even the weighted system inconsistent.

The query is a consistency test for a linear system over a cyclic ring, defined uniformly on the base vocabulary. It requires a nonempty ordered label sort of size $m_0\ge2$ and a unique marked sheet element, and it reads the labels in order as $\Z/m_0\Z$. For each configuration block above the mark, introduce weights $\lambda_c$ on its configurations at the mark, with sum one. For each edge state $y$ above the mark introduce one unknown $\mu_y$. For each incident vertex block $X$, impose
\begin{equation}\label{eq:query}
\mu_y=\sum_{c\in X\text{ at the mark}}\lambda_c\,\Delta\bigl(y,y_e(c)\bigr),
\end{equation}
where $y_e(c)$ is the state selected by $c$ in the block of $y$. On an arbitrary input the test uses the preorder classes and roles, and takes two blocks to be incident if any selected pair occurs between the restricted classes. It rejects if the order or role checks fail, or if required selections or labels are missing or not unique. Otherwise it asks whether the system is consistent. All these checks are invariant and run in polynomial time. A modular linear system of this size can be solved in polynomial time, for example by the column translation test of Section~\ref{sec:precision}.

\begin{proposition}\label{prop:query}
The system~\eqref{eq:query} is consistent on $B^+$ and inconsistent on $B^-$. In particular $B^+$ and $B^-$ are not isomorphic.
\end{proposition}

\begin{proof}
In $B^+$ the charge on the marked sheet $t=0$ vanishes at every vertex. Give weight one to the configuration with all coordinates zero at every marked vertex. The right side of~\eqref{eq:query} then depends only on $y$, so the system is consistent.

In $B^-$ the marked sheet carries the charge $\rho$ at the corner $o$. For each marked edge $e$, take the state $y$ with all coordinates zero. Then $\Delta(y,y_e(c))$ is the scalar of $y_e(c)$, and~\eqref{eq:query} equates $\mu_y$ with the weighted scalar of the selected states at either endpoint of $e$. Multiply the vertex equation~\eqref{eq:vertex} by the weights and sum over the configurations of each vertex. Using $\sum_c\lambda_c=1$, the weighted scalars at each vertex $x$ satisfy $\sum_{e\ni x}\partial_{xe}\mu_{y_e}=b_{p,x}(0)$. Summing over all vertices, each edge contributes once with each sign, so the left side vanishes. The right side is $\rho\neq0$, a contradiction.
\end{proof}

The argument in $B^-$ is the familiar one for the system of Section~\ref{sec:overview}: summing all vertex equations gives zero on the left and the total charge on the right. The weights do not help, because they enter linearly and sum to one at every vertex.

\subsection{Automorphisms}\label{sec:automorphisms}

We now compute the automorphism groups. They are the main tool of the paper, and the formula~\eqref{eq:action} below is used in almost every later section. Let $H$ be the automorphism group of the unmarked reference structure, and let $\pi:H\to U$ record the translation of every sheet block. Fix $g\in H$, put $\tau=\pi g$, and abbreviate the values of the four forms of a slot $(i,f)$ at $\tau$ by $B_f,C_f,D_f,E'_f$, suppressing $i$. On the edge states of grid $i$, the automorphism $g$ acts by
\begin{equation}\label{eq:action}
\begin{gathered}
t\mapsto t+\tau_i,\qquad (u_f,v_f,w_f,\ell_f)\mapsto\bigl(u_f+A_f+tB_f,\;v_f+C_f,\;w_f+D_f,\;\ell_f+E'_f\bigr),\\
z\mapsto z+k_i^0(e)+t\,k_i^1(e)+\sum_{f\ni e}c_f(e)\bigl[(A_f+tB_f)v_f+D_f\ell_f\bigr].
\end{gathered}
\end{equation}
The first line is forced by the projections. For the second, subtracting the changes on any two states and using~\eqref{eq:Delta} shows that the change of the scalar is determined up to a constant at fixed $i$, $e$ and $t$. The progression relation forces this constant to have zero second difference in $t$, which over the cyclic ring gives exactly the affine expression $k_i^0(e)+t\,k_i^1(e)$.

At a vertex the face terms cancel. Indeed, the two edges of a face at the vertex carry the same face coordinates, and $\partial c_f=0$. The remaining condition for a charge function $b$ is therefore
\[
\partial\bigl(k_i^0+t\,k_i^1\bigr)=b_i(t+\tau_i)-b_i(t)\qquad\text{for every sheet }t.
\]
Necessity follows by considering a configuration at every vertex and sheet. Conversely, maps of this form are bijective, preserve every constraint, and extend uniquely to configurations and tuple atoms.

Write $Z=\ker\partial$ for the cycle module over $R$. In $H$ the translation $\tau$ and the face offsets $A_f$ are arbitrary, and all the $k_i^0,k_i^1$ are independent cycles. The marked reference group is
\[
H_0=\{g\in H:\tau_p=0\}.
\]
In either real input, summing the charge condition over all vertices forces $\rho\tau_i=0$ for every $i$, and this condition is also sufficient. Hence both real inputs have the same automorphism group, with the same coordinate description
\begin{equation}\label{eq:N}
N=H_0\cap\pi^{-1}(\rho U)\ \trianglelefteq\ H_0.
\end{equation}
The actions on the three universes use the same parameters and the same composition laws.

\phead{An equivalent description of $B^-$.} The same computation describes isomorphisms between different inputs. For a map from $B^+$ to $B^-$ of the form~\eqref{eq:action}, the charge condition at grid $p$ reads $\partial(k_p^0+t\,k_p^1)=\rho(\tau_p+1)\one_o$, and summing over the vertices gives $\rho(\tau_p+1)=0$. With the marks forgotten, the translation $\tau_p=-1$ therefore gives an isomorphism, which carries sheet $1$ of grid $p$ in $B^+$ to sheet $0$ of grid $p$ in $B^-$. So $B^-$ is isomorphic to $B^+$ with its mark moved from sheet $0$ to sheet $1$ of grid $p$. The mark forces $\tau_p=0$, and this is the only obstruction to an isomorphism.

\phead{Cycle shifts.} Let $K$ be the group of pure cycle shifts, those elements with zero sheet translation and zero face offsets. An element of $K$ adds $k_i^0(e)+t\,k_i^1(e)$ to every scalar on edge $e$ of grid $i$, for a pair of cycles $(k_i^0,k_i^1)$ in each grid, and changes nothing else. These are the symmetries that CFI structures are built from, since adding a cycle never changes the left side of a vertex equation. Conjugation by $g$ sends a pair of cycles $(k_i^0,k_i^1)$ to $(k_i^0-\tau_ik_i^1,\,k_i^1)$. Consequently the two subgroups
\[
\Kdeep=\rho K\ \le\ \Kbig=2^{2a}K
\]
are normal, and $\Kdeep$ commutes with $N$, because $\tau_i\in\rho R$ and $\rho^2=0$. Conjugation also preserves vanishing on any specified set of edges in both coordinates. We never need $\Kbig$ to commute with $N$. The deep shifts are the ones used to transport objects between structures in Section~\ref{sec:shifts}, and the larger group $\Kbig$ is the one whose fixed points are described by the support estimate of Section~\ref{sec:supports}.

\phead{Where the commutators come from.} Formula~\eqref{eq:action} shows the Heisenberg relation in its simplest form. Fix a face $f$ of a grid and elements $\alpha,\beta\in R$, and consider two maps of the form~\eqref{eq:action} on that grid. The map $g$ adds $\alpha$ to the coordinate $u_f$ and the map $g'$ adds $\beta$ to the coordinate $v_f$, with no other changes except the scalar corrections that~\eqref{eq:action} prescribes. On an edge $e$ of $f$, the map $g$ changes the scalar of a state by $c_f(e)\,\alpha v_f$, while $g'$ needs no scalar correction. Applying $g'$ first and then $g$ adds $c_f(e)\,\alpha(v_f+\beta)$ to the scalar, while the opposite order adds $c_f(e)\,\alpha v_f$. The two compositions therefore differ by the shift that adds $\alpha\beta\,c_f(e)$ to the scalar on each edge $e$ of $f$, which is the cycle shift by $\alpha\beta\,c_f$. In the actual structures such moves are tied to sheet translations of the opposite side by the forms, and the general commutator is computed in~\eqref{eq:commutator}.

\begin{table}[t]
\centering
\small
\renewcommand{\arraystretch}{1.12}
\begin{tabular}{@{}l p{9.6cm} l@{}}
\toprule
Symbol & Meaning & Defined in\\
\midrule
$L$, $a$ & side of the box $[L]^3$, and $a=\lceil\log_2L\rceil$ & \S\ref{sec:inputs}\\
$R$, $R_b$ & the rings $\Z/2^{8a}\Z$ and $\Z/2^b\Z$ & \S\ref{sec:inputs}, \S\ref{sec:supports}\\
$\rho$ & the charge scale $2^{4a}$, with $\rho^2=0$ in $R$ & \S\ref{sec:inputs}\\
$V,E,\Faces$, $F$ & vertices, edges, unit square faces of $[L]^3$, and $F=|\Faces|$ & \S\ref{sec:inputs}\\
$\partial$, $c_f$ & incidence, and the signed boundary of the face $f$ & \S\ref{sec:inputs}\\
$I$, $p$, $m$ & index set of all grids (two sides of $4m$), the marked grid, and $m=(F+1)^4$ & \S\ref{sec:inputs}\\
$s=(i,f)$ & a slot: a grid together with a face & \S\ref{sec:inputs}\\
$B_s,C_s,D_s,E'_s$ & the four linear forms of a slot, read on the blocks $B,C,D,E'$ of the opposite side & Lemma~\ref{lem:forms}\\
$T_i$, $t$ & the sheet block of grid $i$, and a sheet & \S\ref{sec:inputs}\\
$U$, $\tau$ & the group $R^I$ of sheet translations, and an element of it & \S\ref{sec:inputs}\\
$u_f,v_f,w_f,\ell_f$, $z$ & the four face coordinates of a state, and its scalar & \S\ref{sec:inputs}\\
$\Delta(y,y')$ & the label relating two states of an edge on one sheet & \eqref{eq:Delta}\\
$b_{i,x}(t)$, $\delta_i$, $o$ & charges, the twist indicator, and the charged corner & \S\ref{sec:inputs}\\
$H$, $H_0$, $N$ & groups of the unmarked and marked reference, and of both real inputs & \S\ref{sec:automorphisms}\\
$\pi$, $\bar\pi$ & projection to sheet translations, and the same modulo $\rho U$ & \S\ref{sec:automorphisms}, \S\ref{sec:transfer}\\
$Z$, $K$ & the cycle module $\ker\partial$, and the group of pure cycle shifts & \S\ref{sec:automorphisms}\\
$\Kdeep$, $\Kbig$ & the subgroups $\rho K$ and $2^{2a}K$ & \S\ref{sec:automorphisms}\\
$h$, $h_0$ & logarithms of the projected index of a subgroup, without and with $2^{4a}U$ & \S\ref{sec:projected}\\
$(\Kbig)_T$ & the shifts in $\Kbig$ whose two coefficients vanish on the edge set $T$ & \S\ref{sec:supports}\\
$\mathcal{D}_T$, $\mathcal{E}_T$ & cosets of local shifts on $T$, deep and larger & \S\ref{sec:shifts}\\
$\Phi_d$ & transport of objects along a local shift $d$ & \eqref{eq:transport}\\
cost $h_0(\bar x)$ & $h_0$ of the stabilizer of a tuple in $H_0$ & \S\ref{sec:transfer}\\
\bottomrule
\end{tabular}
\caption{Notation used throughout the paper.}
\label{tab:notation}
\end{table}

Table~\ref{tab:notation} collects the notation introduced so far, together with the notation of later sections that is used across the paper.

\FloatBarrier
\section{Constant supports}\label{sec:supports}

This section proves the central estimate. Let $J\le H$ be a subgroup whose projection to the sheet translations has index $2^{O(a)}$. Later $J$ will be the stabilizer of an object or of a choice history, and Section~\ref{sec:overview} explained why such stabilizers have projected index $2^{O(a)}$. We show that $J$ contains every cycle shift in $\Kbig$ that vanishes on some set of $O(1)$ edges (Proposition~\ref{prop:support}). An object fixed by $J$ is then unchanged by every cycle shift in $\Kbig$ that avoids those edges, so it depends only on what happens near them. This is the precise sense in which the object has a support of constant size.

The proof works on the dual side. Instead of describing $J\cap K$ directly, we describe the homomorphisms $\lambda:K\to R$ that vanish on it, which determine $J\cap K$. Such a homomorphism is determined by its values on the face boundaries $c_f$ in each grid, and the proof shows that these values are $2$-adically small on all but $O(1)$ faces. There are three steps. Commutators of lifts of translations produce cycle shifts in $J\cap K$ whose face values are controlled by the forms (Lemma~\ref{lem:commutator}), so $\lambda$ must satisfy many bilinear identities. The forms are chosen so that these identities force the values of $\lambda$ to be concentrated on few faces (Lemma~\ref{lem:forms}). Finally a functional on the cycle module with few nonzero face values has a representative on few edges (Lemma~\ref{lem:filling}).

Throughout, $a=\lceil\log_2L\rceil$, $R=\Z/2^{8a}\Z$, and $R_b=\Z/2^b\Z$ for $1\le b\le 8a$. We write $v(c)$ for the truncated $2$-adic valuation of a ring element $c$, that is, the exponent of the largest power of two dividing $c$, with $v(0)$ equal to the exponent of the ambient ring. For a matrix $M$ over $R_b$ we put
\[
w_b(M)=\log_2|\im M|.
\]
This is a $2$-adic version of rank. Over $R_1=\F_2$ it is the rank, and in general it counts the bits of the image, so that multiplication by an element $c$ of $R_b$ has weight $b-v(c)$. We bound supports for the groups
\[
\Kbig=2^{2a}K,\qquad K=\prod_{i\in I}(Z\oplus Z),\qquad Z=\ker\bigl(\partial:R^E\to R^V\bigr).
\]
The two copies of $Z$ in a grid are the constant and the linear coefficients of its scalar shift, viewed as a function of the sheet. For a set $T$ of edges in the disjoint union of all grids, a subscript $T$ on a group of shifts selects the elements whose two coefficients both vanish on every edge of $T$.

\subsection{The forms}\label{sec:forms}

Write $F=3L(L-1)^2$ for the number of square faces, $m=(F+1)^4$, $r=\sqrt m$, and $M_0=4mF$. Each side has $M_0$ slots $s=(i,f)$. Each pair of lists $(B,C)$ or $(D,E')$ consists of two families of row vectors of length $m$ over $R$.

The lemma below asks the forms for a robust kind of independence. For a slot $s$, the outer product $(A_1)_s^{\mathsf T}(A_2)_s$ is a matrix of rank one. In the proof of Lemma~\ref{lem:commutator} a homomorphism $\lambda$ produces a weighted sum of such matrices, with the values of $\lambda$ as weights, and a large subgroup of vectors on which this sum vanishes. The lemma guarantees that the weighted sum has a large image unless only a few weights are $2$-adically large, so the rank one pieces cannot cancel each other.

\begin{lemma}[Simultaneous estimates for the forms]\label{lem:forms}
For all sufficiently large $L$, the four pairs of lists can be chosen so that for each pair $(A_1,A_2)$, every $1\le b\le 8a$, and all coefficients $\gamma_s\in R_b$,
\[
w_b\Bigl(\sum_s\gamma_s\,(A_1)_s^{\mathsf T}(A_2)_s\Bigr)\ \ge\ \min\Bigl\{\frac r2,\ \sum_s\bigl(b-v(\gamma_s)\bigr)\Bigr\}.
\]
The choice is deterministic and computable in time polynomial in $L$.
\end{lemma}

\idea The vectors are built from the columns of a Vandermonde matrix over a small field of characteristic two. Any $r$ of these columns are linearly independent modulo two, and independence modulo two survives lifting to $R_b$. The slots are split into groups, each with a private block of coordinates in the first list. If some group contains many active slots, the private block of that group already shows a large image. Otherwise the active columns of the first list are independent, and the second list maps onto the coefficients of the active slots.

\begin{proof}
Let $g=\lfloor m/2\rfloor$, $k=\lceil M_0/g\rceil$ and $w=\lceil\log_2(M_0+1)\rceil$. Split the slots into $k$ groups of size at most $g$, and number the positions in each group from one. Choose distinct elements $\alpha_s\in\F_{2^w}$, and expand the column $(1,\alpha_s,\dots,\alpha_s^{r-1})$ in a binary basis to obtain $d_s\in\F_2^{rw}$. By the Vandermonde determinant, any $r$ or fewer of these columns are independent over $\F_2$. In the first list, place $d_s$ in the private coordinate block of the group of $s$. In the second list, concatenate $d_s$ with the unit vector of the position of $s$ within its group. Pad by zeros and lift the bits literally to $R$. The lengths fit, since $krw\le m$ and $rw+g\le m$ for large $L$. Use this construction on separate input blocks for each pair of lists. It is deterministic, for instance by enumerating irreducible polynomials of degree $w$ to represent the auxiliary field; even trial division is polynomial in $L$.

Call a slot active when $\gamma_s\neq0$. For a collection of binary vectors that are independent modulo two, a minor with odd determinant shows that the corresponding columns are split injective over $R_b$, that is, the map they define has a left inverse. If some group contains at least $r$ active slots, restrict the output to the private block of that group and the input to the position coordinates of $r$ such slots. The image contains the direct sum of the $r$ corresponding nonzero cyclic images, so its weight is at least $r$. Otherwise, the active columns of the first list are jointly split independent, group by group. The size of the image then equals the size after applying the active rows of the second list and multiplying by their coefficients. By its Vandermonde part, the second list surjects onto any collection of at most $r$ active coordinates. Projecting onto all active coordinates if there are at most $r$ of them, and onto $r$ of them otherwise, proves the estimate.
\end{proof}

We also use the following elementary observation. A subgroup $V\le R^m$ has binary log index $d$ if $[R^m:V]=2^d$.

\begin{lemma}\label{lem:pairing}
Let $M$ be a matrix over $R$. If $u^{\mathsf T}Mv$ vanishes modulo $2^b$ for all $u$ and $v$ in subgroups of $R^m$ of binary log indices $d$ and $e$, respectively, then $w_b(M)\le d+e$.
\end{lemma}

\begin{proof}
Reduction modulo $2^b$ cannot increase the two indices. The image of the second subgroup lies in the annihilator of the first, which has size at most $2^d$ by the perfect dot pairing on $R_b^m$. Passing to the whole source costs a factor of at most $2^e$.
\end{proof}

\subsection{Projected subgroups}\label{sec:projected}

Write $U=R^I$ and $\pi:H\to U$ for the projection to the sheet translations on the uncharged structure. For $J\le H$ put $P=\pi J$ and
\[
h=\log_2[U:P],\qquad h_0=\log_2\bigl[U:P+2^{4a}U\bigr].
\]
The quantity $h_0$ measures the index of $P$ while ignoring translations by multiples of $2^{4a}=\rho$, which are exactly the translations that the real inputs admit. Then $h\le 2h_0$. Indeed, decompose $U/P$ into cyclic groups of orders $2^d$ with $d\le 8a$. Their contributions to $h$ and $h_0$ are $d$ and $\min(d,4a)$. We only need the case $h_0=O(a)$.

The next lemma says that a homomorphism $\lambda$ that kills $J\cap K$ has $2$-adically large values on only $O(h/a)$ face boundaries. The reason is that $J$ contains lifts of many translations, the commutators of these lifts are cycle shifts in $J\cap K$, and $\lambda$ must vanish on all of them.

\begin{lemma}[Weighted commutator estimate]\label{lem:commutator}
Suppose $h=O(a)$. Let $\lambda:K\to R$ be any homomorphism vanishing on $J\cap K$, and let $x_{if}$ and $y_{if}$ be its values on the oriented face boundary $c_f$ placed at grid $i$, in the constant and the linear coordinate, respectively. Then
\[
\bigl|\{(i,f):v(x_{if})<6a\}\bigr|+\bigl|\{(i,f):v(y_{if})<6a\}\bigr|=O(h/a),
\]
with constants independent of $\lambda$.
\end{lemma}

\idea Take two lifts $g,g'\in J$ of translations that act on one side $Y$. By~\eqref{eq:action} their commutator is a pure cycle shift, and on each grid of the other side $X$ its face values are bilinear in the form values, as in Figure~\ref{fig:coupling}. Applying $\lambda$ to such commutators gives bilinear identities in $\tau$ and $\tau'$ whose coefficients are values of $\lambda$, such as $\sum_{i,f}\sigma_ix_{if}\,B_{if}(\tau)\,C_{if}(\tau')=0$ in Step~1 below, for all $\tau,\tau'$ in large subgroups. Lemma~\ref{lem:pairing} says that the weighted sum of outer products then has a small image, and Lemma~\ref{lem:forms} turns this into the statement that few $x_{if}$ have small valuation. Two complications shape the proof. The commutator also has terms on the grids of $Y$, which involve unknown cycles, and the face offsets $A_f$ of the lifts are arbitrary. Step~1 avoids both by using a double commutator, at the price of a factor $\sigma_i$ that may be divisible by a high power of two at a few exceptional indices. Step~2 removes the exceptions with a single commutator, after excluding from $Y$ the few grids found in Step~1. Step~3 treats the linear coordinate in the same way.

\begin{proof}
Work on either side $X$ of the grids, and write $Y$ for the opposite side. Let $g,g'\in J$ be lifts of translations $\tau,\tau'\in P$ supported on $Y$. Write $A,A'$ for their face offsets, which are arbitrary, and $E_4=E'$ for the fourth list. Primes on evaluated forms denote evaluation at $\tau'$. Writing $\mathcal{R}(\eta)=\sum_f\eta_fc_f$ in each grid, the action~\eqref{eq:action} shows that the commutator $gg'(g'g)^{-1}$ lies in $J\cap K$, with coordinates
\begin{equation}\label{eq:commutator}
\begin{aligned}
Q_i^0&=\mathcal{R}\bigl(AC'-A'C+DE_4'-D'E_4\bigr),& Q_i^1&=\mathcal{R}\bigl(BC'-B'C\bigr)&&(i\in X),\\
Q_j^0&=\tau_j'k_j^1-\tau_j(k_j^1)',& Q_j^1&=0&&(j\in Y).
\end{aligned}
\end{equation}
In the first line, composition shifts $v$ and $\ell$ before the scalar correction, with $t$ fixed. In the second line only the sheet changes before the affine scalar offset is applied. Conjugating this pair of cycles by a lift of $\sigma\in P$ changes it to $(Q_i^0-\sigma_iQ_i^1,\,Q_i^1)_{i\in I}$. Hence a second commutator gives the element $(-\sigma_iQ_i^1,0)_{i\in I}$ of $J\cap K$.

Put $d=\lfloor a/2\rfloor$, $b_1=6a+2d$ and $b_2=6a+d$. Restricting to vectors of $P$ supported on one named block costs binary log index at most $h$ in that block.

\textbf{Step 1: the constant coordinate at movable indices.} For the first and the second lift use vectors in the $B$ and $C$ blocks of $Y$, respectively. Then $C(\tau)=0$ and $B(\tau')=0$, so the face values $BC'-B'C$ reduce to $B(\tau)C(\tau')$. The second commutator has no terms on $Y$, since $Q_j^1=0$ there. Applying $\lambda$ to it and using Lemma~\ref{lem:pairing} gives
\[
w_{8a}\Bigl(\sum_{i\in X,f}\sigma_ix_{if}\,B_{if}^{\mathsf T}C_{if}\Bigr)\le 2h.
\]
Call an index exceptional if $\sigma_i\in2^dR$ for every $\sigma\in P$. Each exceptional index contributes at least $d$ to the log index of $P$, so there are at most $h/d$ exceptional indices. At every other index, a uniform $\sigma\in P$ satisfies $v(\sigma_i)<d$ with probability at least $1/2$. On this event, every $x_{if}$ of valuation below $b_1$ contributes at least $d$ to the weight sum in Lemma~\ref{lem:forms}, since $b_1+2d\le 8a$. The cutoff $r/2$ exceeds $2h$. Averaging over $\sigma$ therefore bounds the number of such slots at nonexceptional indices by $4h/d$ on $X$. The same estimate holds on $Y$.

\textbf{Step 2: the constant coordinate everywhere.} On $Y$, exclude every exceptional index and every other index with some $v(x_{jf})<b_1$, and force both lifted vectors to vanish at the excluded indices. This adds at most $8a\cdot5h/d=O(h)$ to each log index. At every grid on $Y$ that is not excluded, $\lambda$ vanishes modulo $2^{b_1}$ on the constant cycle coordinate, because the oriented faces span the cycle module of the grid. This spanning property follows by filling cycles in the contractible cubical box, or by commuting successive coordinate steps in a path. Thus all the terms from $Y$ disappear modulo $2^{b_1}$. Now use the $D$ and $E_4$ blocks on $Y$ for the two vectors. Applying $\lambda$ to the first commutator gives
\[
w_{b_1}\Bigl(\sum_{i\in X,f}x_{if}\,D_{if}^{\mathsf T}(E_4)_{if}\Bigr)=O(h).
\]
By Lemma~\ref{lem:forms}, the number of slots on $X$ with $v(x_{if})<b_2$ is $O(h/d)$, now including the exceptional indices.

\textbf{Step 3: the linear coordinate.} Use the $B$ and $C$ blocks with the same exclusions on $Y$, and also impose $C'_{if}=0$ at each of the $O(h/d)$ slots of $X$ just found. The additional log index is $O(ah/d)=O(h)$. Since $C=0$ for the first vector, all the terms involving the unknown face offsets disappear modulo $2^{b_2}$ after evaluation by $\lambda$. We get
\[
w_{b_2}\Bigl(\sum_{i\in X,f}y_{if}\,B_{if}^{\mathsf T}C_{if}\Bigr)=O(h).
\]
Each slot with $v(y_{if})<6a$ contributes at least $d$. All the bounds $O(h)$ are below $r/2$ for large $L$. Interchanging the two sides gives the assertion.
\end{proof}

\subsection{From few curls to few edges}\label{sec:filling}

Lemma~\ref{lem:commutator} speaks about face values, which we call curls. To speak about edges, we need to know that a functional on cycles whose curls vanish outside a small set $S$ of faces can be written as a sum over a small set of edges. An edge representative of a linear functional $\varphi$ on the cycle module is a vector $c\in R^E$ with $\varphi(z)=\sum_ec_ez_e$ for every cycle $z$. Edge representatives are far from unique, since adding the coboundary of a function on the vertices does not change the values on cycles, and a careless choice may be spread over the whole box. The next lemma finds one near $S$. The idea is to view the curls as a closed curve in the dual box, made of the dual edges of the faces in $S$, and to fill this curve by a surface that stays inside small boxes around $S$. The dual squares of that surface are primal edges, and they give the representative.

\begin{lemma}[Local filling]\label{lem:filling}
In the oriented box $[L]^3$, let $S$ be a set of $D<L$ faces. Over any cyclic coefficient ring, all linear functionals on the cycle module that vanish on the face boundaries outside $S$ have edge representatives supported on a common set of at most $3D(D+1)^3$ edges.
\end{lemma}

\begin{proof}
Use the dual box with vertex set $\{0,\dots,L\}^3$, relative to its boundary. Its interior vertices correspond to the primal unit cubes. Its edges outside the boundary correspond to primal faces, and its squares outside the boundary correspond to primal edges. For example, a face between two adjacent cubes gives the dual edge joining their centres, and a face on the outer surface gives an edge from the centre of the adjacent cube to the boundary. Orient the dual cells by the ambient orientation and the orientations of their primal cells. In these coordinates, the face values of a functional form a relative dual $1$-cycle: at each interior dual vertex the signed sum vanishes, because the oriented boundary of a cube has zero edge boundary. The relative boundary of a dual square gives exactly the face values of an elementary edge cochain, up to an overall sign of the square. This follows by listing the faces around its primal edge and omitting the segments of the dual square that lie in the outer boundary.

Take the connected components of the dual edges of $S$, including their endpoints, and enclose each in its smallest integral rectangular box. Every side has length at most $D<L$, so such a box never meets two opposite boundary faces. Its intersection with the outer boundary, if nonempty, is therefore connected by grid paths, since all the sides it touches share a corner of the smaller box. Within each component, the boundary of the dual chain is supported on this intersection and its coefficients sum to zero. Add paths in the intersection with suitable coefficients to obtain an absolute $1$-cycle. By contractibility this cycle bounds a $2$-chain inside the smaller box, also when the box is degenerate. Discard all squares contained in the outer boundary. The remaining squares give an edge cochain with the prescribed face values. Since the face boundaries span the primal cycle module, these values determine the functional. Taking all eligible squares in all the boxes gives the common bound, which does not depend on the coefficients.
\end{proof}

\subsection{The support estimate}\label{sec:supportestimate}

We now combine the two lemmas. A finite abelian group is determined by its characters, so $J\cap K$ is determined by the homomorphisms that vanish on it. Lemma~\ref{lem:commutator} shows that each of them has only $O(1)$ large curls. A short averaging argument shows that the union of these curls over all homomorphisms is still of bounded size, and Lemma~\ref{lem:filling} converts it into a bounded set $T$ of edges. Every shift that vanishes on $T$ is then killed by every such homomorphism, so it lies in $J$.

A subscript on $O$, as in $O_{C_0}(1)$ below, means that the implied constant may depend on that parameter.

\begin{proposition}[Constant supports]\label{prop:support}
For each fixed $C_0$ and all sufficiently large $L$ the following holds. If $J\le H$ satisfies $h_0\le C_0a$, then some set $T$ of at most $O_{C_0}(1)$ grid edges satisfies $(\Kbig)_T\le J$.
\end{proposition}

\begin{proof}
The homomorphisms from $K$ to $R$ that vanish on $J\cap K$ form a finite group and separate the points of $K/(J\cap K)$, by the cyclic decomposition of this quotient. Restrict them to $\Kbig$, which multiplication by $2^{2a}$ identifies with the two cycle coordinates over $R_{6a}$. This identification holds because cycles modulo $2^{6a}$ lift to cycles over $R$, by the face spanning property. Divide the restricted values by $2^{2a}$ through the isomorphism $2^{2a}R\simeq R_{6a}$. The resulting face lists are exactly the lists $x$ and $y$ of Lemma~\ref{lem:commutator}, reduced modulo $2^{6a}$. Since $h\le 2h_0=O(a)$, each such pair of lists has $O_{C_0}(1)$ nonzero positions by Lemma~\ref{lem:commutator}. At each position used by some list, a uniform homomorphism takes a nonzero value with probability at least $1/2$, since the kernel of evaluation at that position is proper. Hence the union of the used positions still has size $O_{C_0}(1)$. Apply Lemma~\ref{lem:filling} in every grid involved, to both coordinates together. The resulting union $T$ of edges has bounded size, and every element of $(\Kbig)_T$ is killed by every such homomorphism. Hence $(\Kbig)_T\le J\cap K\le J$.
\end{proof}

The reduction modulo $2^{6a}$ explains why the proposition speaks about $\Kbig=2^{2a}K$ and not about $K$ itself. Lemma~\ref{lem:commutator} controls the values of $\lambda$ only up to valuation $6a$, and multiplying shifts by $2^{2a}$ discards exactly the part of $\lambda$ that it does not control.

\section{Local shifts and hereditarily finite sets}\label{sec:shifts}

We now compare objects over the reference structure $A$ with objects over a charged input. Section~\ref{sec:supports} showed that the objects we care about have small supports, and this section shows what a small support buys. The comparison uses local shifts. These are edge vectors, similar to cycles, that add the missing charge at the corner $o$ and push the compensating charge to a vertex far from everything under consideration (Figure~\ref{fig:localshift}). A single local shift maps the atoms on a bounded set of edges of $A$ to atoms of the charged input, and extends recursively to hereditarily finite sets. The main result of the section, Lemma~\ref{lem:transport}, shows that this transport preserves everything a program can observe.

Fix either charged target $B\in\{B^+,B^-\}$. In each grid write its charge as $(\beta_i^0+t\beta_i^1)\one_o$, where $\beta_i^0=\rho\delta_i$ and $\beta_i^1=\rho$. All comparisons below use a bounded number of edges, with bounds that may depend on the expression and its polynomial exponents. For the purely set-theoretic recursion one may allow supports of size up to $\lfloor\sqrt L\rfloor$, and any fixed multiple of this in a simultaneous comparison. The matrix argument will use constant bounds.

A local shift needs a place to put the compensating charge, far from the edges it acts on. The next lemma provides it: deleting a few edges from a large box leaves one connected component that contains almost everything.

\begin{lemma}\label{lem:component}
Deleting $d=o(L^2)$ edges of the box leaves a unique connected component containing more than half the vertices. If $d$ is bounded and $L>2d+2$, at most $d^2$ vertices lie outside this component.
\end{lemma}

\begin{proof}
Join two independent uniform vertices by changing their coordinates in a fixed order. Each specified edge is used with probability at most $L^{-2}$. Hence the sum of the squared proportions of the components is at least $1-d/L^2$, and the largest proportion is at least as large. The set $W$ of vertices outside the largest component therefore has size at most $dL$. Any line parallel to a coordinate axis that meets both $W$ and its complement contains a deleted edge. If a whole line lay in $W$, then at least $L-d$ of the lines through its points parallel to a second axis would lie wholly in $W$, contradicting the bound on $|W|$. Hence in each direction at most $d$ lines meet $W$. Since every vertex is determined by its lines in two distinct directions, $|W|\le d^2$.
\end{proof}

\phead{Cosets of local shifts.} For an edge set $T\subseteq I\times E$, choose in each grid a vertex $p_i$ in the large component that remains after deleting the edges of $T$ in that grid. Let $\mathcal{D}_T$ be the set of restrictions to $T$ of shifts with coefficients in $\rho R$ satisfying, in each grid and for $j=0,1$,
\begin{equation}\label{eq:localshift}
\partial d_i^j=\beta_i^j\bigl(\one_o-\one_{p_i}\bigr).
\end{equation}
Paths from $o$ to $p_i$ give solutions. Moving $p_i$ inside its component does not change the restriction to $T$, because adding a multiple of a path inside the component, from the old vertex to the new one, turns solutions for one choice into solutions for the other without changing them on $T$. Thus $\mathcal{D}_T$ is one coset of $\Kdeep|_T$; here we use that cycles with coefficients in the ideal $\rho R$ are exactly the multiples of cycles, by the face spanning property. The corresponding coset $\mathcal{E}_T$ uses coefficients in $2^{2a}R$ and the same right sides. We call the elements of $\mathcal{D}_T$ deep shifts on $T$ and the elements of $\mathcal{E}_T$ larger shifts, and we call $p_i$ the exceptional vertex of a shift. For $S\subseteq T$ both restriction maps $\mathcal{D}_T\to\mathcal{D}_S$ and $\mathcal{E}_T\to\mathcal{E}_S$ are onto: the large component after the larger deletion lies in the large component after the smaller one, and restriction of the respective acting group is onto its image. Two lifts of the same restriction to $S$ differ by a global cycle pair vanishing on $S$, restricted to the larger support.

The coset $\mathcal{D}_T$ is everything that an observer who sees only $T$ can know about a local shift. Its elements differ from each other by deep cycle shifts, which are automorphisms of all three structures, and this is why the choice among them never matters in what follows.

\phead{Atoms.} Every atom gets an indicated support. Atoms of the sheet, form and pair blocks get the empty support. An edge state gets its own edge, a configuration gets the entire star of its vertex, and an encoded tuple gets the union of the supports of its arguments. A shift $d$ acts on an atom whose support it covers by adding $d_i^0(e)+t\,d_i^1(e)$ to the scalar at each edge $e$. A covered star isolates its vertex after deletion, so the exceptional vertex $p_i$ lies elsewhere, and the transported configuration satisfies the vertex equation of the target. The differences~\eqref{eq:Delta} are unchanged and the progression constraint still holds. The construction respects and reflects all predicates and equality on covered arguments, and subtracting the shifts gives its inverse. A deep shift commutes locally with every $\nu\in N$, since $\tau_i\,d_i^1(e)=0$ in $R$. The indicated support of an atom is unchanged by $N$, and it supports the atom under $\Kbig$.

\phead{Objects.} Call $x$ admissible if $x$ and every member of $\TC(x)$ have supports of size at most $\lfloor\sqrt L\rfloor$. Here a set $S$ of edges supports an object if $(\Kbig)_S$ fixes it. For atoms we use the supports just given. For a set $x$ we fix a support $T_x$ of minimum size, using an external tie break that depends only on the family of supporting edge sets. Since $N$ normalizes each $(\Kbig)_S$, we have $T_{\nu x}=T_x$ for $\nu\in N$. For $d\in\mathcal{D}_{T_x}$ we define the image $\Phi_dx$ by the atom rule above and, recursively, by the set rule
\begin{equation}\label{eq:transport}
\Phi_dx=\bigl\{\Phi_eu:\ u\in x,\ e\in\mathcal{D}_{T_x\cup T_u},\ e|_{T_x}=d\bigr\}.
\end{equation}
Shifts are implicitly restricted to the supports in use. A tuple is matched if one deep shift on the union of its supports gives all its images.

In words, to transport a set we transport each of its members along every possible extension of the shift to the support of that member, and we collect all the results. Taking all extensions at once makes the image independent of any choice. The extensions differ by deep cycle shifts that fix $x$, and the next lemma shows that they move the transported members only within the image.

\begin{lemma}[Transport]\label{lem:transport}
On matched tuples, equality, membership and the input predicates agree. For $\nu\in N$ and $k\in\Kdeep$,
\[
\Phi_d(\nu x)=\nu\,\Phi_dx,\qquad \Phi_{d+k}x=k\,\Phi_dx.
\]
Corresponding objects have the same stabilizer in $N$. Cardinalities and transitive-closure sizes are preserved, and pure objects are unchanged. Any admissible object on the reference side, and any object already in the image on the target side, can be added to a match. In particular a member of any matched set can be added from either side.
\end{lemma}

\begin{proof}
The two identities follow by induction along~\eqref{eq:transport}; for the second, use the bijection $e\mapsto e+k$ on the family of extensions. Recall also that $\Kdeep\le N$, since deep cycle shifts move no sheet.

\textbf{Injectivity.} Compare two sets $x,y$ at a common shift $d$ with $\Phi_dx=\Phi_dy$. If $u\in x$, extend $d$ to $T_u$ by $e$. Then $\Phi_eu=\Phi_{e'}v$ for some $v\in y$ and some shift $e'$ agreeing with $d$ on $T_y$. Extend $e'$ also to $T_u$. On $T_y\cup T_u$ we then have $e=e'+k$ for some $k\in(\Kdeep)_{T_y}$. By induction on the maximum rank, $ku=v$. Since $k$ fixes $y$, this puts $u$ in $y$. The reverse inclusion is identical. Atoms and sets have different sorts, and the atom case holds directly. The same comparison proves reflection of membership, now using injectivity for an arbitrary matched pair of objects. Preservation of membership is immediate from the set rule. Applying injectivity to $x$ and $\nu x$ proves the claim about stabilizers.

\textbf{Extension.} For a target object $\Phi_eu$, extend the existing shift to $T_u$. On $T_u$ the difference from $e$ can be corrected by acting on $u$ with some $k\in\Kdeep$. This proves backward extension. Forward extension uses surjectivity of restriction. Membership then gives extension inside a matched set.

\textbf{Counting.} Partition $x$ into $(\Kdeep)_{T_x}$-orbits. By the two identities and the equality of stabilizers, the images of each orbit under all extensions form one orbit of the same size. Distinct orbits stay distinct by the comparison used for injectivity. The same counting applies to $\TC(x)$, because the existence of a membership path of any fixed length is preserved and reflected: keep the endpoints, match one new intermediate vertex and forget the previous one at each step. Every descendant on the target side lies in the image by recursion. Pure sets are unchanged, by induction.
\end{proof}

The next two paragraphs adapt the transport to the two situations that witnessed choice creates. A choice run builds a long history of states, and the union of the supports of all states need not be small. A choice call also checks witnesses, which are sets that must be graphs of automorphisms, and we need to know that transport respects this property.

\phead{Common supports along a history.} If a set $S$ also supports $x$, the image of $x$ can be computed from a shift on $S$ by extending it to $S\cup T_x$. Any two extensions differ by a deep cycle vanishing on $S$, so they give the same image. Consequently, a single support for the pointwise stabilizer of a long list of objects carries every entry of the list. Any bounded selection of entries has an ordinary joint match, by extension. When we move to a new common support, we keep both supports during this one transition. Overlap consistency for each old entry follows by extending to its own support separately. This argument does not require the union of all the individual supports to be small.

\phead{Recognizing explicit witnesses.} For $\nu\in N$ and matched objects $x$ and $\tilde x$, one is the permutation graph of $\nu$ exactly when the other is. Indeed, ordered pair codes $\{\{u\},\{u,v\}\}$ of atoms correspond to each other by extension and membership. If one side is the graph of $\nu$, match each member of the other side back to a pair code and extend the match to its two atoms. The identities of Lemma~\ref{lem:transport} and injectivity give exactly the pair $(u,\nu u)$. Conversely, every required pair occurs, by extending to its first atom and its translate. Tuple codes with boundedly many atom arguments are admissible directly. We do not assume that arbitrary permutation graphs have small $\Kbig$-support; only graphs that actually occur in matched objects need this test.

\section{Splitting a charge with modular weights}\label{sec:splitting}

A single local shift transports one object at a time. Matrices, however, are indexed by whole sets of objects, and their entries are compared at many pairs of indices whose supports differ. To build one change of basis that works for all of them at once, we average over many local shifts. This section constructs the weights for that average: a family of formal linear combinations of shifts, compatible under restriction to smaller supports.

The weights cannot be probabilities. A local shift must leave its compensating charge somewhere, so an average with nonnegative weights puts this sink at some vertex with positive weight, and an observer at that vertex sees a violated vertex equation. The weights below live in $\Z/2^b\Z$ instead, and their sum over every outcome in which an observer would see the sink is zero in that ring. The shifts themselves take values in an ideal of the much larger ring $R$; the two moduli play different roles. A formal distribution on a finite set is a function from the set to the ring of weights, and its total mass is the sum of its values. Pushing it forward along a map, for instance restricting shifts to a smaller set of edges, sums the weights over each fibre, and the result is called a marginal. A weighted marginal is supported on a set if every individual outcome outside the set has coefficient zero after equal outcomes are collected.

\begin{lemma}[Ternary splitting]\label{lem:ternary}
On a subdivided rooted ternary tree of depth $D$, feed a flow of value $\alpha$ into the root, where $\alpha$ is divisible by $2^D$ in the cyclic group of allowed values. There is a distribution with weights in $\Z[1/3]$ and total mass one with the following property. For any $k$ observed vertices, if $D\ge k+b-1$ and $b\ge1$, the marginal modulo $2^b$ on all edges incident to the observed vertices is supported on assignments that conserve flow at every observed vertex, counting the feed at the root.
\end{lemma}

Here a subdivided tree is a tree in which every edge has been replaced by a path, and the weights $1/3$ make sense modulo $2^b$ because $3$ is a unit there. Figure~\ref{fig:ternary} illustrates the construction. The flow is halved at every node and sent down two of three branches, so after $D$ levels it ends at leaves, and these leaves are the only vertices where flow is not conserved. The lemma says that observers who see at most $D-b+1$ vertices see a conserved flow with total weight one, and every outcome in which they see a leaf absorb flow has weight zero modulo $2^b$.

\begin{proof}
Fix a compatible chain of halves of $\alpha$ down to depth $D$, using zero descendants for zero. At each internal vertex, send half of the incoming amount down two of the three branches and zero down the third. Give the three choices weight $1/3$ each and recurse independently. Send zero throughout a subtree that receives zero. The paths that replace edges in the subdivision carry a constant flow.

We induct on the depth, allowing at most $k$ observations; with no observations there is nothing to prove. Assign the interior vertices of each of the three outgoing paths to the corresponding child region. If no region contains all $k$ observations, each subtree contains at most $k-1$ of them. Conditional on the top split, the inductive statement applies to each subtree, and the root and the paths conserve flow deterministically. Products and sums of the resulting weights therefore have zero coefficient on every bad observed vector.

If all $k$ observations lie in one region, their distribution depends only on the amount entering that region. The case where the region receives zero has weight $1/3$ and is valid. The other two cases have identical observed marginals and combined weight $2/3$. For $b=1$ this term vanishes modulo two. For $b>1$ the inductive statement for the child, with $k$ observations and precision $b-1$, supplies the remaining factor $2^{b-1}$ on each invalid outcome. Observations on paths have fixed values conditional on the amount entering. This proves the assertion, also when a leaf is observed.
\end{proof}

We now place such trees inside the grids. The weights below are attached to the cosets $\mathcal{E}_S$ of Section~\ref{sec:shifts} for all small edge sets $S$ at once, and they must be compatible, so that restricting the weights on $\mathcal{E}_S$ to a subset of $S$ gives the weights on the smaller coset. Compatibility comes for free if all of them are marginals of one formal distribution on global shifts, which is how the proof proceeds.

\begin{lemma}[Compatible local weights]\label{lem:localweights}
Fix a bounded set $T$ of edges, a deep shift $d\in\mathcal{D}_T$, and a constant $s\ge|T|$. For all sufficiently large $L$ and every $1\le b\le a/2$, there are weights modulo $2^b$, of total mass one, on each of the sets
\[
\{E\in\mathcal{E}_S:E|_T=d\},\qquad T\subseteq S,\quad |S|\le s,
\]
that are compatible under all restrictions between these sets.
\end{lemma}

\idea In every grid, the deep shift $d$ is extended so that its compensating charge sits at the root of a ternary tree embedded in the grid, and the tree flow then spreads this charge over the leaves. Seen from a small set $S$ of edges, only the net flow out of each small component of the grid minus $S$ matters, and the observers of Lemma~\ref{lem:ternary} are placed at the vertices of these components and at the endpoints of $S$. The depth of the tree must exceed the number of observers by about $b$, and a ternary tree of depth $D$ needs width $3^D$. The restriction $b\le a/2$ makes the tree fit: $3^{a/2}=L^{(\log_23)/2}$ is still $o(L)$, so the tree fits in a layer of the box.

\begin{proof}
In each grid, embed a subdivided ternary tree of depth $D=s^2+2s+b$ inside the large component that remains after deleting $T$, avoiding the deleted edges. A planar rectangle of width $3^D$ and height $D+1$ suffices: use the centre of the top row as the root, route horizontally to the centres of the left and right thirds, descend one row there and at the centre, and recurse in the three disjoint strips below. Since $3^D=o(L)$, there is a layer of the box disjoint from the bounded set of endpoints and from the bounded set outside the large component. For each coordinate $j\in\{0,1\}$, choose a deep extension of $d$ whose exceptional vertex in~\eqref{eq:localshift} is the root of the tree; such extensions exist by the coset argument of Section~\ref{sec:shifts}. Add a tree flow with divergence $+\beta_i^j$ at the root, which moves the compensating defect from the root to the leaves. With our sign convention for incidence, this means negating the outward flow of Lemma~\ref{lem:ternary}. In $2^{2a}R$ every nonzero $\beta_i^j$ admits $2a$ halvings, so this works for large $L$. Use independent weights in both coordinates and in every grid.

Restrict this single formal distribution to a set $S$. In any grid, at most $s^2$ vertices lie outside the large component after deleting $S$, by Lemma~\ref{lem:component}. Observe all their stars, and also the stars at both endpoints of every deleted edge. This takes at most $s^2+2s$ observed vertices per grid. By Lemma~\ref{lem:ternary}, the marginal satisfies the required divergences at these vertices, up to cancellation of weights. In particular each small component has the prescribed net boundary flow. This event depends only on the restriction to $S$, since internal edges cancel. The observed stars contain every edge of $S$ in the grid. Consequently each individual restriction that violates a component sum has coefficient zero, even after the values on unrelated edges of $S$ are specified.

The component sums suffice. Fill the missing edges along spanning trees of the components, placing the single balancing exception anywhere in the large component; this is possible over the ideal as an additive group. The marginal is therefore supported on the stated coset and agrees with $d$ on $T$. Compatibility holds by construction, including across grids.
\end{proof}

\section{Simultaneous comparison of matrices}\label{sec:matrices}

We now show that matched diagrams of matrices are simultaneously equivalent under changes of basis, over every finite field and every fixed finite ring of bounded $2$-adic characteristic. A matrix operation in our logic returns a value that is invariant under changes of basis, so it suffices to find invertible maps $S_i$ on the two sides with $M'_{ji}S_i=S_jM_{ji}$ for every matrix in the diagram, where $M$ is computed on the reference side and $M'$ on the target side. Together with Lemma~\ref{lem:transport}, this lets the transfer argument of Section~\ref{sec:transfer} pass through rank and every other matrix operation that is invariant under changes of basis.

\phead{Setting.} Consider a matched tuple of parameters and matched finite index sets, and assume that the supports of these objects and of all indices are bounded by a fixed constant. Fix a common deep shift $d$ on the union $T$ of the supports of the parameters and the index sets. Write $G=(\Kbig)_T$. This is an abelian $2$-group that fixes these objects on both sides. Suppose the matrices have identical entries at every pair of indices that are jointly deep-matched over $d$, and that each matrix is equivariant under $G$ acting on its two index sets. We establish simultaneous equivalence of the diagrams.

The hypotheses are what the induction of Section~\ref{sec:transfer} provides. Entries are computed by the same expression on both sides, so Lemma~\ref{lem:transport} gives equal entries whenever the two indices are transported by one common deep shift. Equivariance holds because $G$ fixes the parameters and every expression commutes with the automorphisms that fix its parameters.

\phead{Why larger shifts are permitted here.} The weights of Lemma~\ref{lem:localweights} live on the cosets $\mathcal{E}_S$ of larger shifts, with coefficients in $2^{2a}R$, while transport was defined only for deep shifts. We extend it as follows. For a set $S\supseteq T$ of bounded size, let $E\in\mathcal{E}_S$ extend $d$. Take any deep lift $e\in\mathcal{D}_S$ of $d$. Then $E=e+\kappa|_S$ for some $\kappa\in G$, and for $T_x\subseteq S$ we define
\[
\Psi_Ex=\kappa\,\Phi_ex.
\]
This does not depend on the lift. Replacing $e$ by $e+k|_S$ with $k\in(\Kdeep)_T$ changes $\Phi_ex$ by $k$, and the compensating change in $\kappa$ cancels this up to an element vanishing on $T_x$, which fixes the target object by equality of stabilizers. The map depends only on $E|_{T\cup T_x}$. By equivariance of the whole matrix, the comparison of entries holds for $\Psi_E$ whenever both supports are covered. No new claim about witnesses is needed for these larger shifts.

\phead{Pairing the index orbits.} By the counting argument of Lemma~\ref{lem:transport}, with $G$ in place of $(\Kdeep)_T$, the index orbits on the two sides are paired. Explicitly, take an index $x$ and one deep image $x'$. All other deep images of $x$ over $d$ lie in $Gx'$. All $G$-translates of $x$ map to the corresponding translates of $x'$ under this same lift, because $G\le N$ preserves supports. Stabilizers agree, and two different orbits cannot meet by joint extension, after correcting the two images by elements of $G$ if necessary. Thus each covered orbit $O_i$ has a $G$-equivariant bijection
\[
P_{E,i}:O_i\longrightarrow O_i',
\]
depending on the shift on the support of one representative; supports are constant on an orbit. Indeed $\Psi_E$ is $G$-equivariant, since $\Phi_e$ is and $\kappa$ commutes with $G$. For any block of a matrix from $O_i$ to $O_j$, a common shift therefore compares all pairs in that block at once. This gives the identity of maps
\begin{equation}\label{eq:block}
M'_{ji}\,P_{E,i}=P_{E,j}\,M_{ji},
\end{equation}
where the bijections are read as permutation matrices. One shift need not serve all blocks at once.

If a single shift $E$ satisfied~\eqref{eq:block} for all pairs of orbits, the permutation matrices $P_{E,i}$ would already be the required change of basis. In general no single shift does. A shift that works for the block between $O_1$ and $O_2$ may fail for the block between $O_2$ and $O_3$, because it is only controlled on the supports it was built for. The next proposition averages the bijections over the weights of Section~\ref{sec:splitting}, which are consistent for every pair of supports at once.

\begin{proposition}[Simultaneous changes of basis]\label{prop:basis}
Under these assumptions, simultaneous changes of basis carrying each matrix to its counterpart exist over every field, and over every finite unital ring of characteristic $m'$ with $v_2(m')\le a/2$. They fix a prescribed scalar singleton.
\end{proposition}

\idea In characteristic $2^b$ we put $S_i=\sum_E\mu(E)P_{E,i}$, an average of the bijections with the compatible weights $\mu$ of Lemma~\ref{lem:localweights}. Each block identity~\eqref{eq:block} then holds after averaging, because the weights on the joint support of two orbits are a common refinement of the weights on each of them. The averaged map $S_i$ is a combination of translations by elements of the $2$-group $G$ with total weight one, and such an element of the group algebra is invertible modulo $2^b$. In odd characteristic the weights modulo $2^b$ are of no use, but now $|G|$ is invertible. We split each permutation module into pieces on which a subgroup $D\le G$ acts trivially, and on each piece the choice of bijection no longer matters.

\begin{proof}
\textbf{Characteristic $2^b$ with $1\le b\le a/2$.} Apply Lemma~\ref{lem:localweights} with a bound covering $T$ and any two orbit representatives. On each orbit put
\[
S_i=\sum_E\mu_{T\cup T_x}(E)\,P_{E,i}\qquad(x\in O_i),
\]
where $\mu$ denotes the compatible weights. Average~\eqref{eq:block} over the joint support. Its two marginals give $M'_{ji}S_i=S_jM_{ji}$ for every block. After a fixed identification of the two orbits, $S_i$ acts by a linear combination of translations of the abelian $2$-group $G/G_x$, with coefficients summing to one. Modulo two, raising this element of the group algebra to a sufficiently large power of two gives the identity, by the Frobenius map $c\mapsto c^2$. Hence it is a unit modulo $2^b$, since the ideal generated by two is nilpotent. These identities use only central integer coefficients, so they hold over the stated rings.

\textbf{Characteristic in which two is a unit.} Work first with projectors over $\Z[1/2]$. For $D\le G$ write $A_D=|D|^{-1}\sum_{g\in D}g$. Put $e_G=A_G$, and for every $D$ with $G/D$ nontrivial cyclic put
\[
e_D=A_D-A_{D^+},
\]
where $D^+/D$ is the unique subgroup of order two in $G/D$. These are orthogonal idempotents summing to one; over $\mathbb{C}$ they pick out the characters with kernel exactly $D$, which proves the identities in the group algebra over $\Z[1/2]$. The $e_D$ part of an orbit $O_i$ vanishes unless $G_x\le D$, by the same identity on the permutation module, and elements of $D$ act trivially on this part. The projectors commute with equivariant matrix blocks. These conclusions specialize to any ring in which two is a unit.

For each $D$ with a contributing orbit, select one reference orbit across the index spaces. Choose a deep extension on its support, and then, for each contributing orbit, a deep extension that includes the reference. Use the resulting bijections on the $e_D$ parts. For any two contributing orbits, a joint extension retaining the reference shift exists. Compared with either earlier choice, its difference is a deep cycle in $G$ fixing the reference representative, hence an element of $D$. Thus on the $e_D$ parts the bijections already chosen satisfy~\eqref{eq:block}. Assembling over all $D$ gives invertible maps on the whole modules. This includes fields of characteristic zero.

\textbf{Mixed characteristic.} If the characteristic has both a two-primary and an odd part, combine the two constructions with the central idempotents of the Chinese remainder theorem. All constructions act identically on a fixed singleton.
\end{proof}

The bound $v_2(m')\le a/2$ is inherited from Lemma~\ref{lem:localweights}. Every finite field has characteristic $2$ or an odd prime, so all finite fields are covered, and the bound matters only for rings such as $\Z/2^b\Z$ with large $b$. Some bound of this kind is necessary, since the separating query is itself a linear system over $\Z/2^{8a}\Z$. Section~\ref{sec:precision} measures how much $2$-adic precision a logic needs before it can define such a query.

\section{Two-way transfer and the main theorem}\label{sec:transfer}

We now prove that every fixed sentence of $\logic$ evaluates in the same way on $B^+$ and $B^-$. Instead of comparing the two real inputs directly, we compare each of them with one auxiliary evaluation on the uncharged reference $A$ (Figure~\ref{fig:three}). The comparison is an induction on the syntax of the sentence. For each constructor we show that matched arguments give matched results, using Lemma~\ref{lem:transport} for the set operations and Proposition~\ref{prop:basis} for the matrix operations. Witnessed choice is the one constructor that needs a new idea. A choice can fix an element that has a large orbit, and in general this would destroy the bounds on costs and supports. The invariant~\eqref{eq:H} below shows that it does not happen here.

\phead{The auxiliary evaluator.} Run an auxiliary evaluator on the marked reference $A$ that admits exactly the elements of $N$ in every witness test and every automorphism test, at every depth. The actual evaluators on $B^+$ and $B^-$ use their full automorphism groups, which equal $N$. The auxiliary evaluator is a device for the proof only, and it need not be implementable in the logic. Since $N$ is normal in $H_0$, conjugation by any element of $H_0$ preserves its rules. By induction and the witnessed-path property, the auxiliary evaluation is therefore $H_0$-equivariant, including its failures, while the actual evaluations are $N$-equivariant. All comparisons below start at $A$ and go to either charged input, and success may be assumed on either side.

The two groups play different roles. Equivariance under the large group $H_0$ gives every object of the auxiliary evaluation a small support, through Proposition~\ref{prop:support}. The restriction of witnesses to $N$ makes the auxiliary evaluation choose in the same way as the actual evaluations, which only have $N$ available.

\phead{Costs.} Let $\bar\pi$ be the projection modulo $\rho U$. For $J\le H_0$ and a tuple $\bar x$ over $A$ put
\[
h_0(J)=\log_2\bigl[U/\rho U:\bar\pi J\bigr],\qquad h_0(\bar x)=h_0\bigl(\Stab_{H_0}(\bar x)\bigr),
\]
where stabilizers of tuples are pointwise. We call $h_0(\bar x)$ the cost of $\bar x$. It counts how many bits of translation symmetry, taken modulo multiples of $\rho$, are lost by fixing $\bar x$. The cost of the empty tuple is $4a$, because of the mark. If $J$ preserves a set of size $m'$, then fixing one member costs at most $\log_2m'$ more, by the orbit--stabilizer relation and projection. In particular, if $J$ fixes an object of polynomial hereditary size, fixing any one of its descendants costs only $O(a)$, by applying this observation once to its entire transitive closure. By Proposition~\ref{prop:support}, when $h_0(J)=O(a)$ all such objects and descendants have supports of constant size. The constants may depend on the polynomial exponent. We never infer a joint bound for a tuple from separate bounds on its entries.

In the next proposition, arguments are matched when they are related by one common local shift as in Section~\ref{sec:shifts}, and a term value on the reference side is admissible when it and its descendants have small supports. The proposition says that matched inputs to any expression give matched outputs, with the same failures.

\begin{proposition}[Two-way transfer]\label{prop:transfer}
Fix an expression, and matched arguments of polynomial size whose joint cost on the reference side is $O(a)$. Then the auxiliary evaluation on $A$ and the actual evaluation on the charged input either both fail, or both succeed. In case of success they give the same truth value, or matched term values whose reference value is admissible, and every extension of the argument shift to the support of the term gives the same target value. This holds uniformly for fixed constants in the size and cost bounds.
\end{proposition}

\begin{proof}
We induct on syntax. Whenever a term is defined on the reference side, its value is fixed by the stabilizer of the arguments. Its admissibility follows from the accounting above, and independence of the particular extension follows because two extensions differ on the union by a deep cycle fixing the arguments. Thus in the case of a term it suffices to establish the asserted match.

\textbf{Ordinary operations.} Lemma~\ref{lem:transport} handles the tests and the primitive operations. For example, a member of a union can be matched together with the intermediate set, in either direction. Pairing uses the two entries, and the set of all atoms uses local reversibility. Unique extraction, cardinality and the default tests use exact sizes. Boolean operations and the handling of a failed subcall use the complete outcomes.

\textbf{Comprehension.} First match the range. Each member of the range can be added from either side, and costs $O(a)$ over the parameters, since their stabilizer preserves the whole range. Induction on the guard and on the required body expressions transfers all failures in both directions and identifies the contributing values. To compare the resulting set with~\eqref{eq:transport}, start with a shift on the arguments, the range and the result. For any member obtained on the reference side, extend to that member, one contributing element of the range and the value of the body. Conversely, match a contributing target element back over the fixed tuple. Starting instead from an arbitrary member of the image set, first match it back to the reference result and then extend to a contributing element of the range. The assertion for the body on every extension handles repetitions.

\textbf{Iteration.} In ordinary iteration all reference states are fixed by the stabilizer of the arguments. Keep the arguments and the current state, add the next state, compare equality and transitive size, and then discard the old state. This detects the same stabilization, failure or default on both sides. Neither the size allowance nor the cost constant is multiplied by the number of iterations.

\textbf{Matrix operations.} Compute the coefficient code and the index sets by induction. Members of the index sets have supports of constant size, as above. For an entry, successively fixing the required indices costs $O(a)$, since each index set is already fixed by the stabilizer of the parameters. Hence failures of entries transfer in both directions, and the pure entries agree on every joint deep match. The group $G$ of Section~\ref{sec:matrices} fixes all parameters and index sets on both sides, and equivariance under $G$ follows by syntax for the entry expressions. Proposition~\ref{prop:basis} now applies. This step requires no simultaneous choice of representatives of all indices inside the logic. The auxiliary automorphism tests, if present, agree by the equality of transporters $\{\nu\in N:\nu\bar u=\bar v\}$ for jointly matched tuples, from Lemma~\ref{lem:transport}.

\textbf{Witnessed choice.} We first describe the idea. Fixing a chosen element $c_i$ shrinks the stabilizer of the history, and if it shrank the projection to the translations by a few bits at every step, a long run would eventually lose all the symmetry that Proposition~\ref{prop:support} needs. The witnesses prevent this. They are elements of $N$, they act transitively on the choice set, and modulo $\rho U$ they project to zero. So for every symmetry $g$ of the history there is a witness $\nu$ with $\nu c_i=gc_i$, and $\nu^{-1}g$ fixes the choice while having the same projection as $g$. The projection of the stabilizer therefore never shrinks, which is the invariant~\eqref{eq:H}. The details follow.

Suppose first that the call succeeds on one side, and fix a successful path there. We build a path on the other side, maintaining matches on the parameters and on all states so far, in the common-support sense of Section~\ref{sec:shifts}. For the reference states put $J_i=\Stab_{H_0}(\bar a,s_0,\dots,s_i)$. We maintain
\begin{equation}\label{eq:H}
\bar\pi J_i=\bar\pi\,\Stab_{H_0}(\bar a).\tag{H}
\end{equation}
The empty initial state has this property. The joint cost bound gives a common support $T_i$ for all entries of the history, since $(\Kbig)_{T_i}\le J_i$. Initially, extend the match of the arguments to $T_0$. At stage $i$, use the common support to match the current arguments and the choice set. In particular the reference choice set $D_i$ is $J_i$-invariant.

The subgroup $N\cap J_i$ acts transitively on $D_i$ whenever $D_i$ is nonempty. If the successful side is the reference side, this is exactly the witness requirement of the auxiliary evaluator. If it is the target side, match any two elements of $D_i$ together over the current data. A target witness maps the first image to the second. It is some $\nu\in N$, so by Lemma~\ref{lem:transport} it maps the two original elements to each other. By equality of stabilizers it fixes every earlier state and parameter individually, so it lies in $N\cap J_i$.

Match the choice made on the successful side on the other side, by extension. For every $g\in J_i$ there is $\nu\in N\cap J_i$ with $\nu c_i=gc_i$, and $\bar\pi\nu=0$. Hence
\[
\bar\pi\bigl((J_i)_{c_i}\bigr)=\bar\pi J_i.
\]
This also holds for the fixed dummy choice. The arguments of the step now have bounded joint cost, so the induction matches the successor state, and $(J_i)_{c_i}\le J_{i+1}\le J_i$ proves~\eqref{eq:H} at stage $i+1$. Extend the current shift to the new common support $T_{i+1}$, still retaining $T_i$ and the new state, before discarding old supports. Each earlier state keeps its image, by the common-support argument. In particular all consecutive comparisons and bounds agree on both sides. The procedure uses a bounded number of edge sets at any time, and needs no assumption that the history has a small orbit under $H_0$.

\textbf{Checking the actual witnesses.} At termination, retain the final common support. It permits a joint match on $\bar a,s_t,s_i$ for each $0\le i\le t$. The choice set $D_i$ can be added with its previously obtained image, since its value is determined by the matched arguments; explicitly, its reference value is fixed by $J_t$, and the induction for the choice term applies to the same matched $s_i$. The witness term is a proper subexpression, and its arguments have bounded joint cost by~\eqref{eq:H}. Match its value over these objects. Each member of the witness set on either side has a match on the other side. The graph test of Section~\ref{sec:shifts} identifies the very same $\nu\in N$ whenever one member is its graph. Therefore all witnesses are valid permutations fixing the required prefix. For any two choices on the receiving side, extend the match to both, apply the transitivity certificate of the successful side, and transfer the action of the same graph. This checks every actual witness term, even though the term may inspect the terminal state. For semantic transitivity the same argument applies without the graph test.

The output transfers on the matched terminal arguments, and the witnessed-path property makes the constructed run a successful call. We have shown that success on either side implies success on the other, so failure also agrees. Nested calls start the same argument afresh, with fixed constants provided by the induction on syntax.
\end{proof}

\begin{theorem}[\hyperlink{thmA}{Theorem~A}]\label{thm:main}
No sentence of $\logic$ defines the polynomial-time query of Section~\ref{sec:query}. More precisely, for every fixed sentence and all sufficiently large $L$, its evaluations on $B^+$ and $B^-$ either both fail, or both succeed with the same truth value. This holds simultaneously for all finite fields and all fixed finite rings occurring in the sentence, and with the two stronger operations of Section~\ref{sec:logic}.
\end{theorem}

\begin{proof}
For a sentence, the empty tuple has cost $4a=O(a)$. By Proposition~\ref{prop:transfer}, both real evaluations agree with the one auxiliary evaluation on $A$, including failures, and hence with each other. By Proposition~\ref{prop:query}, the query of Section~\ref{sec:query} distinguishes $B^+$ from $B^-$. For a fixed finite ring, $v_2$ of its characteristic is at most $a/2$ once $L$ is large, so Proposition~\ref{prop:basis} applies.
\end{proof}

The argument handles three things a program can do. Large objects are controlled by cost accounting: polynomial size keeps the cost at $O(a)$, and Proposition~\ref{prop:support} then gives every object a support of constant size. Witnessed choices do not raise the cost, by~\eqref{eq:H}. For matrix operations, Proposition~\ref{prop:basis} shows that matched matrices are equivalent under changes of basis. Lemma~\ref{lem:transport} then carries every object of the auxiliary evaluation over to either real input.

\section{Modular routing with many observations}\label{sec:routing}

The proof of Theorem~A used constant supports. To see the cost of that restriction, recall that the tree in Lemma~\ref{lem:localweights} occupies width $3^{s^2+2s+b}$ for $s$ observed edges and precision $b$. A program whose states may be larger than polynomial has objects with larger supports, and the tree then no longer fits in the grid. We now give a second construction that uses side length $O(2^bs)$ when the charge admits enough halvings. It also works when the observed edges lie in a few boxes, even if there are many edges in each box. This will let us revisit the support calculation in Section~\ref{sec:quant}.

The new construction replaces the tree by a network that routes $q$ units of charge through several layers, each of which permutes its wires. Two things must be hidden. We must hide the undischarged flow at the terminals, and we must hide it jointly with the observations made along the way. The first task is a binomial identity. The second requires us to realize the same average on every input to a layer of the routing network. We use $m$ locally for the number of positions in one layer.

\subsection{A permutation average with odd denominators}\label{sec:permavg}

Let $R_b=\Z/2^b\Z$, $b\ge1$. A weight is a formal coefficient. Pushforward sums coefficients over each fiber. All support assertions concern coefficients after this summation. A permutation $\sigma\in S_m$ sends a binary word with one-set $x$ to the word with one-set $\sigma x$. Write $P_\sigma(x,y)=[\sigma x=y]$.

Averaging over all of $S_m$ sends a binary word of weight $k$ to the uniform distribution on the words of weight $k$, whose entries are $\binom mk^{-1}$. When $m=2^{d+1}-1$ every binomial coefficient $\binom mk$ is odd, so these entries make sense modulo $2^b$. The average itself is $\frac1{m!}\sum_\sigma P_\sigma$, and $m!$ is even, so it does not make sense modulo $2^b$. The next lemma shows that the same operator on binary words is nevertheless an integral combination of permutations, after the odd part of the denominators is cleared.

\begin{lemma}[Integral averaging]\label{lem:intavg}
For $m=2^{d+1}-1$ there are weights $\lambda_\sigma\in R_b$ such that
\[
\sum_\sigma\lambda_\sigma P_\sigma(x,y)=\begin{cases}\binom m{|x|}^{-1}&|x|=|y|,\\[2pt] 0&|x|\neq|y|.\end{cases}
\]
The same weights work on every layer of the Boolean cube and sum to one.
\end{lemma}

\idea The matrices $P_\sigma$ are far from independent: on binary words, an alternating sum over the six ways to rearrange three images vanishes, because a binary word repeats a value at two of any three positions. These relations rewrite $\sum_\sigma P_\sigma$ as an integral combination of the permutations without a decreasing triple, and these remaining matrices have unit pivots. The combination equals $m!$ times the averaging operator, and the pivots show that its coefficients inherit the divisibility of the entries, so we may divide by $m!$.

\begin{proof}
Order the permutations lexicographically by their lists of images. If three positions have strictly decreasing images, alternate over the six ways of reassigning those images. The resulting sum of matrices is zero, since every binary word agrees at two of the three positions and transposing them pairs terms of opposite signs. The original permutation is lexicographically last among the six. Integral elimination therefore leaves only permutations with no decreasing triple.

For each surviving $\sigma$, color a position by whether a larger image precedes it. Images increase within each color. Otherwise a descent within the first color contradicts its definition, and a descent within the second completes a decreasing triple. Let $x$ be one color class and $y=\sigma x$. Then $\sigma$ is the first permutation carrying $x$ to $y$, since it matches both classes in increasing order. This entry is a unit pivot. Working backwards, if every entry of an integral combination is divisible by an integer $r>0$, every surviving coefficient is divisible by $r$. This is the binary case of the decreasing-subsequence basis phenomenon in~\cite{RSS12}. The pivot argument includes the integral divisibility needed here.

Put $m!=2^ku$ with $u$ odd. The sum of all permutation matrices has entries $m!/\binom mi$ on each weight-$i$ square and zero elsewhere. All $\binom mi$ are odd, as follows by expanding $(1+X)^m=\prod_{\ell=0}^d\bigl(1+X^{2^\ell}\bigr)$ over $\F_2$. Divide the surviving coefficients by $2^k$ in $\Z$, then by $u$ in $R_b$. The empty word gives total mass one.
\end{proof}

\phead{The cancellation scale.} Set $q=2^d$, so $m=2q-1$. Think of the $q$ occupied positions as the wires that carry charge. A uniform $q$-subset contains a specified $j$-set with weight $\binom qj/\binom mj$. For $1\le j\le q$,
\[
v_2\binom qj=d-v_2(j),\qquad j\binom qj=q\binom{q-1}{j-1}.
\]
Thus if $2^{b-1}s<q$, every restriction to at most $s$ positions is the point mass at the all-zero word over $R_b$, by inclusion-exclusion. So an observer who looks at $s$ positions sees them all empty, with weight one, although $q$ of the $2q-1$ positions are occupied. At $2^{b-1}j=q$ no mass-one weighting of $q$-sets can make every $j$-fold moment vanish. Their sum is $\binom qj\neq0$ in $R_b$.

\subsection{Why a sequence of layers hides the sinks}\label{sec:layers}

A uniform choice of terminal subset alone would leave an important gap. An observer might also see the routing decisions that produced the subset. We need cancellation even after specifying the observed flow values. The remedy is to use more layers than there are observations. Some layer is then unobserved, and averaging over its permutation first makes its output uniform, whatever the observers saw before.

\begin{theorem}[Joint cancellation]\label{thm:joint}
Start with any $q=2^d$ occupied positions among $2q-1$. Apply $r>s$ successive permutations with product weights from Lemma~\ref{lem:intavg}. An observation specifies a layer and reads any function of its permutation and one incoming bit, whose position may depend on that permutation. Let $E$ be the observations and $T'$ a set of final positions. If
\[
|E|+|T'|\le s,\qquad 2^{b-1}s<q,
\]
then every given observation vector has joint weight zero with the event that at least one position of $T'$ is occupied. The total weight is one.
\end{theorem}

\begin{proof}
Pick an unobserved layer. Fix the permutations in every other layer and sum over this one first. Its input is now a fixed $q$-set and its output is uniform by Lemma~\ref{lem:intavg}. All earlier observations are fixed. Each later observation and each monitored final bit depends on at most one position of the uniform set, by tracing back through fixed permutations. On their union the marginal is the point mass at zero. The event in question vanishes at that point, for any test of the observations. Summing the remaining weights proves the assertion without dividing by any event weight.
\end{proof}

\begin{figure}[t]
\centering
\begin{tikzpicture}[nohyph, scale=0.8,
  w1/.style={line width=1.8pt, teal!75!black},
  w2/.style={line width=1.8pt, warm},
  w3/.style={line width=1.8pt, blue!60!black},
  w4/.style={line width=1.8pt, violet!70!black}]
\foreach \panel/\ttl in {0/{height $1$: wire $i$ climbs from $(i,0)$ to $(i,i)$}, 1/{height $2$: wire $i$ moves along row $i$ to column $\sigma(i)$}, 2/{height $3$: wire $i$ descends from $(\sigma(i),i)$ to $(\sigma(i),0)$}} {
  \begin{scope}[xshift=\panel*6.4cm]
    \foreach \x in {1,...,4} \draw[gray!40] (\x,0) -- (\x,4);
    \foreach \y in {0,...,4} \draw[gray!40] (1,\y) -- (4,\y);
    \foreach \x in {1,...,4} \node[font=\tiny, below] at (\x,-0.05) {$\x$};
    \node[font=\scriptsize, align=center, text width=4.3cm] at (2.5,-1.25) {\ttl};
  \end{scope}
}
\draw[w1] (1,0) -- (1,1); \draw[w2] (2,0) -- (2,2); \draw[w3] (3,0) -- (3,3); \draw[w4] (4,0) -- (4,4);
\begin{scope}[xshift=6.4cm]
\draw[w1] (1,1) -- (3,1); \draw[w2] (2,2) -- (1,2); \draw[w3] (3,3) -- (4,3); \draw[w4] (4,4) -- (2,4);
\end{scope}
\begin{scope}[xshift=12.8cm]
\draw[w1] (3,1) -- (3,0); \draw[w2] (1,2) -- (1,0); \draw[w3] (4,3) -- (4,0); \draw[w4] (2,4) -- (2,0);
\end{scope}
\end{tikzpicture}
\caption{Routing one permutation through a layer, here with $m=4$ and $\sigma(1)=3$, $\sigma(2)=1$, $\sigma(3)=4$, $\sigma(4)=2$. Each wire moves in three consecutive horizontal planes, one step in $z$ apart. In the first plane wire $i$ climbs its own column, in the second it moves along its own row, and in the third it descends the column $\sigma(i)$, which is again distinct for distinct wires. The paths are therefore edge-disjoint, and the vertical connectors between the planes are distinct as well.}
\label{fig:routing}
\end{figure}
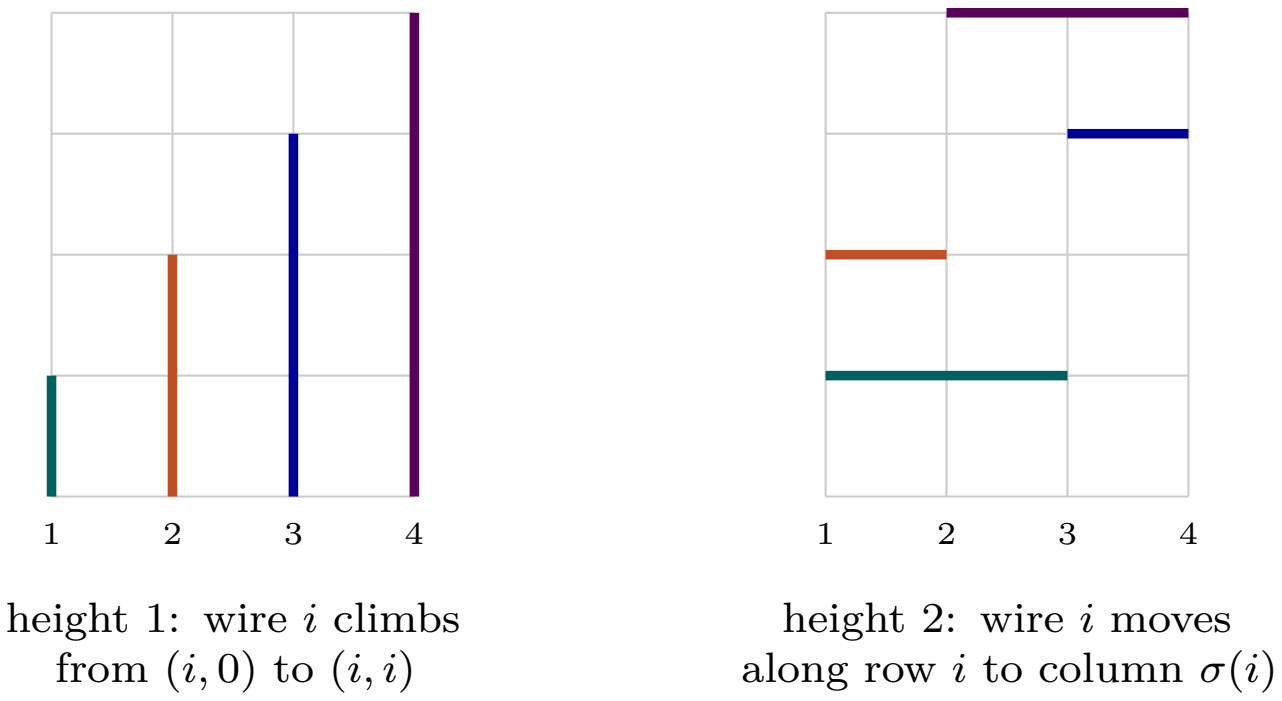

\phead{Routing one permutation.} Use integer coordinates $(x,y,z)$, initially $y=0$, with the $m=2q-1$ inputs at $x=i$, $1\le i\le m$. From interface $z=z_0$ to the next at $z_0+4$, move one step in $z$ before each row of the following table. For $j=\sigma(i)$ use the indicated segment (Figure~\ref{fig:routing}).
\begin{center}
\small
\begin{tabular}{@{}c l l@{}}
\toprule
Height above $z_0$ & Motion in the plane & Disjointness within the plane\\
\midrule
$1$ & $(i,0)\longrightarrow(i,i)$ & distinct input columns\\
$2$ & $(i,i)\longrightarrow(j,i)$ & distinct rows\\
$3$ & $(j,i)\longrightarrow(j,0)$ & distinct output columns\\
$4$ & stay at $(j,0)$ & next interface\\
\bottomrule
\end{tabular}
\end{center}
The vertical connectors at each step are distinct as well. Paths in a layer are edge-disjoint, and different layers use disjoint edge sets. Replacing coordinate levels by increasing lists of levels merely subdivides the segments. Send one unit along each occupied path. For a fixed edge the signed load is zero or a function of the permutation and one incoming bit. Theorem~\ref{thm:joint} therefore applies even to observations made inside a layer.

\subsection{Compatible weights on grid restrictions}\label{sec:gridweights}

We now place the routing network inside a grid. As in Section~\ref{sec:splitting}, the goal is a family of weights on the restrictions of local shifts to edge sets $S$, compatible under restriction, such that each restriction is supported on shifts that look valid from $S$.

Orient the grid graph $[L]^3$ by increasing coordinates, with incidence $\partial$ positive at the head. For a deleted edge set $S$ write $C_S$ for the component containing more than half the vertices. For an additive group $A$, a corner $o$ and $\alpha\in A$, define
\[
\mathcal{W}_S=\bigl\{z|_S:\ z\in A^E,\ \partial z=\alpha(\one_o-\one_p),\ p\in C_S\bigr\}.
\]
The choice of $p$ within $C_S$ does not matter, by a path correction. For one grid and one scalar coordinate, these restrictions give precisely the cosets used in Section~\ref{sec:shifts} when $A$ is the appropriate ideal and $\alpha$ the corresponding charge. Given $T$ and $d_T\in\mathcal{W}_T$, compatible weights are mass-one $R_b$-tables on $\mathcal{W}_S$ extending $d_T$, for all allowed $S\supseteq T$, pushing forward under every restriction to a smaller allowed set containing $T$.

The theorem below gives two regimes. In the first, the observer sees at most $s$ edges anywhere in the grid. In the second, the observer sees all edges inside a few boxes, with no limit on the number of edges, and only the total width of the boxes matters. The second regime is the one that suits supports produced by the filling argument of Lemma~\ref{lem:filling}, which come in boxes.

\begin{theorem}[Grid routing]\label{thm:gridrouting}
Suppose $q$ is a power of two and $\alpha=q\gamma$ in $A$. For every base restriction $d_T$ with $T$ satisfying the indicated bound, compatible weights exist in either regime.
\begin{enumerate}[label=(\roman*)]
\item At most $s\ge1$ edges, if $2^{b-1}s<q$ and $L\ge 32(q+s+1)$.
\item Sets covered by integer boxes of total width at most $w\ge1$, if $2^{b-1}16w<q$ and $L\ge256(q+w^2+1)$. A box has width equal to the maximum number of coordinate levels on any of its axes. It covers an edge if it contains both endpoints.
\end{enumerate}
\end{theorem}

\idea The shift is extended from $T$ to a baseline that puts all compensating charge at a root. From the root, $q$ units of size $\gamma$ travel along fixed paths to $q$ of the $2q-1$ inputs of the routing network, pass through the permuting layers, and end at terminals. The terminals that an observer could see as sinks are those outside the large component $C_S$, and Theorem~\ref{thm:joint} makes every outcome in which one of them is occupied cancel. All other sinks lie in $C_S$ and can be merged into one vertex there without touching $S$.

\begin{proof}
A coordinate level is clean for a deletion if its plane contains no endpoint of a deleted edge. For (i) at most $2s$ levels per axis are lost and for (ii) at most $w$. The clean planes are intact, intersect across directions and together contain more than half the grid. In particular $C_S$ exists.

Use levels clean for $T$ to draw the routing described above. Every segment follows an intersection of two clean planes, so the drawing avoids $T$ and lies in $C_T$. Choose a root in the first interface plane. Extend $d_T$ to a fixed baseline with the compensating defect at the root. Distribute $q$ units from the root along fixed paths in that plane to $q$ fixed inputs. Follow the permutation layers to the terminals. Subtract $\gamma$ times this outward flow from the baseline. The result has divergence
\[
\alpha\one_o-\gamma\sum_{i\text{ occupied}}\one_{v_i},
\]
where $v_i$ are the final terminals. Only the permutation layers are random in the formal sum. We always push forward this same sum, built for $T$, regardless of the later observation set $S$.

In (i) use $s+1$ layers, leaving at least $2s+1$ unused horizontal planes above the last interface. The coordinate bounds suffice even after discarding the levels forbidden by $T$. For each terminal outside $C_S$ follow its vertical line upward to a horizontal plane clean for $S$. This path must use a deleted edge strictly beyond the routing, and these paths are disjoint. Thus the number of such terminals plus the number of observed edges in the permutation layers is at most $s$.

In (ii) use $16w+1$ layers. Space consecutive selected $z$-levels by at least $w+1$, skipping forbidden levels. This needs at most $1+4(16w+1)(w+1)+w$ levels. No extra spacing is needed in the other directions. Each covering box of width $\ell\le w$ can meet the interior of at most one layer or the two layers sharing one interface. For each layer, its vertical segments and its segments parallel to the $y$-axis use either an input or an output column of the box. The segments parallel to the $x$-axis use a row of the box. Thus at most $3\ell$ wire bits per layer suffice for fixed permutations. This bound also holds for the whole vector of readings in the box. One can list the relevant incoming wires in increasing order, pad to $3\ell$ slots, and include the permutation in each reading, as allowed in Theorem~\ref{thm:joint}. There are at most $6w$ such readings altogether. A terminal outside $C_S$ has an $x$-level that is not clean for $S$. These levels are distinct, so at most $w$ final bits are needed.

Apply Theorem~\ref{thm:joint} with monitored terminals precisely those outside $C_S$. For each prescribed restriction, all contributions with an occupied monitored terminal sum to zero. In every remaining contribution, the unwanted sinks lie in $C_S$. Paths inside $C_S$ consolidate them at one vertex without changing any edge of $S$. Hence the projected weight is supported on the required restrictions. Projection preserves total mass and composes, including when several grids and coordinates are handled by independent products.
\end{proof}

How many observed edges can such weights survive, for a given precision? The next corollary answers this up to an additive constant. With charge $\alpha=2^{t-1}$ in $\Z/2^t\Z$ and weights modulo $2^b$, the answer is about $D=2^{t-b}$ edges. Each bit of precision in the weights halves the number of edges that can be fooled.

\begin{corollary}[Precision versus width]\label{cor:precisionwidth}
Take $A=\Z/2^t\Z$, $\alpha=2^{t-1}$, $1\le b\le t$ and $D=2^{t-b}$. For $L\ge 64(2^t+1)$ compatible weights exist through $D-1$ observed edges. Even with $T=\varnothing$, no such family exists through $D+5$ edges.
\end{corollary}

The existence claim uses $q=2^{t-1}$, with the family at width zero interpreted as unit mass on the empty restriction. We prove the obstruction in Section~\ref{sec:character}. The difference of six edges comes from the size of a vertex star. The obstruction applies to arbitrary compatible weights, even if no routing scheme underlies them.

\phead{Example.} For $t=5$, $b=2$, take $16$ occupied positions among $31$. The weights modulo four hide every set of seven positions. At eight positions the all-ones weight is $\binom{16}8/\binom{31}8$, which is twice a unit. The obstruction for general grid weights applies at thirteen edges. The table keeps the charge fixed and varies the coefficient ring. The middle two columns bound the transition without assuming the routing construction is optimal.
\begin{center}
\small
\begin{tabular}{@{}c r r r@{}}
\toprule
$b$ & Last width guaranteed & First width excluded by the proof & $D$\\
\midrule
1 & 15 & 21 & 16\\
2 & 7 & 13 & 8\\
3 & 3 & 9 & 4\\
4 & 1 & 7 & 2\\
5 & 0 & 6 & 1\\
\bottomrule
\end{tabular}
\end{center}

\subsection{A truncated character gives the converse}\label{sec:character}

We now prove the obstruction in Corollary~\ref{cor:precisionwidth}. The idea is to turn the additive fact that the divergences sum to the total charge into a multiplicative identity. For a suitable character $\chi$, the product over all vertices $v$ of $\chi$ applied to the divergence at $v$ minus the charge at $v$ is the constant $\chi(-\alpha)$, which differs from one. Each factor equals one on any table that contains the star of its vertex, because compatible weights look valid there. A telescoping sum writes $\chi(-\alpha)-1$ as a sum of terms, each of which is one factor minus one, times a product of earlier factors. Each term vanishes in expectation as long as it involves few enough edges, and truncating the character at degree $D$ is what bounds the number of edges in each term.

In this section $1\le b\le t$, $D=2^{t-b}$ and $R_t=\Z/2^t\Z$. The multiplicative character
\[
\chi:R_t\longrightarrow\bigl(R_b[X]/(X^{D+1})\bigr)^\times,\qquad\chi(u)=(1+X)^u
\]
is well defined and faithful. Indeed, for $1\le j\le D$ the valuation of $\binom{2^t}j$ is $t-v_2(j)\ge b$. The unique order-two element has nontrivial image, since the coefficient at $D$ in $\chi(2^{t-1})$ has valuation $b-1$. Every nontrivial subgroup of $R_t$ contains this element.

\phead{Taking expectations of local identities.} Compatible weight tables through width $s$ define a linear functional $\mathcal{L}$ on sums of functions of at most $s$ edge variables. To see that pointwise identities are respected, extend each table by zero to all assignments of its variables. On one variable use the basis consisting of $1$ and the point indicators at all nonzero values. Products of these basis elements on distinct variables are a basis on the whole product, by successive expansion about zero. Each local function uses only products on its own variables. The expectation of a basis product is independent of which containing table is used, by compatibility. This argument works over the coefficient ring, without a positivity or field assumption.

\begin{proof}[Proof of the obstruction in Corollary~\ref{cor:precisionwidth}]
Suppose $s=D+5$. For formal edge variables $z$, put $U_v=\chi\bigl((\partial z)_v-\alpha[v=o]\bigr)$. Every table on the star at $v$ imposes $U_v=1$, because deleting the star isolates $v$ outside the large component. For an arbitrary external order of the vertices, telescope
\[
\chi(-\alpha)-1=\prod_vU_v-1=\sum_v(U_v-1)\prod_{u<v}U_u.
\]
The first equality uses cancellation of the two ends of every edge. In any coefficient of degree at most $D$ on the right, the first factor contributes positive degree. Expand the earlier product as a scalar times a product of one-variable characters, collecting each edge's exponent. Each term then uses at most $D-1$ extra edges. Together with the star this needs at most $D+5$ edges. On the corresponding table the term has zero expectation. The constant left side is unchanged by $\mathcal{L}$ and is nonzero, a contradiction.
\end{proof}

\phead{Relation to previous methods.} Increasing the width to remove prime powers is also used in affine and cohomological consistency. In particular, Peng and Wu~\cite[Theorem~3.2]{PengWu26} use a truncated unit character and local expectations. We use this argument for the converse and give an explicit reduction for arbitrary dense systems in Section~\ref{sec:simulate}. The permutation construction supplies the weights in the opposite direction.

\section{Quantitative transfer with rank}\label{sec:quant}

Theorem~A concerns programs whose states have polynomial size. This section allows much larger states, up to a bound $B$ that may grow faster than any polynomial, and asks when the comparison of Section~\ref{sec:transfer} still goes through. Three things change. Costs grow from $O(a)$ to about $\log B$, so supports are no longer of constant size and must be measured more carefully. Matrices need the routing weights of Section~\ref{sec:routing} instead of ternary trees. And for Theorem~I we need many copies of our structures side by side, with costs that do not add up over the copies.

The joint observations needed for a matrix live on the supports of a few orbit representatives and the parameters. A useful measure of such a support is the total width of the boxes covering it, maximized over the individual grids. The dual filling proof already produces these boxes. We track their widths first, then the projected cost along a history.

\subsection{Supports measured by boxes}\label{sec:boxes}

We use the original construction and a variant with a charge of order two. In the variant $t$ denotes the precision of the ring, and we write $u$ for a sheet value. Take $L=2^a$, $F=3L(L-1)^2$, $m_0=(F+1)^4$ and $r_0=\sqrt{m_0}$. Keep the same forms, with $4m_0$ grids on each side. Two settings will be useful.
\begin{center}
\small
\begin{tabular}{@{}l c c c c@{}}
\toprule
Setting & Ring & Charge scale & Deep shifts & Larger shifts\\
\midrule
Original & $R_{8a}$ & $2^{4a}$ & $2^{4a}K$ & $2^{2a}K$\\
Variable precision & $R_t$, $2\le t\le a$ & $2^{t-1}$ & $2^{t-1}K$ & $K$\\
\bottomrule
\end{tabular}
\end{center}
The variable setting is the one used for the precision hierarchy in Section~\ref{sec:precision}. Its charge $2^{t-1}$ has order two in $R_t$, and its ring is small, so that the precision of the ring can be tuned against the precision allowed to the logic.

Here $K$ is the product of two cycle modules per grid. The sheet translation map on the uncharged automorphism group is $\pi:H\to U$; the mark restricts this to $H_0$ by $\tau_p=0$. The charge at the corner of grid $i$ on sheet $u$ is the scale times $u+\delta_i$. All $\delta_i$ vanish except $\delta_p=1$ in the minus input. The two actual groups are $N=H_0\cap\pi^{-1}(2^eU)$, where $e=4a$ or $1$, respectively. Indeed summing the vertex equations forces the translated sheet times the charge scale to vanish. This also suffices by the action formula of Section~\ref{sec:inputs}. Deep shifts commute with $N$ in both settings.

For $J\le H_0$, set $P=\pi J$ and $h_0=\log[U:P+2^eU]$. Measure a support by the maximum over grids of the least total box width covering its edges in that grid. This measure is subadditive. A single star costs at most three.

The next lemma is the quantitative form of Proposition~\ref{prop:support}. A subgroup that loses $h_0$ bits of projected translations contains all larger shifts that vanish on a support of width $O(1+h_0)$. In the variable setting the proof counts generators of finite abelian $2$-groups instead of bits. This avoids any loss that depends on the precision $t$, which matters because Theorem~F separates budgets whose difference is just above $\log\log n$.

\begin{lemma}[Projected supports]\label{lem:projsupports}
For $h_0=o(L)$, the pointwise vanishing subgroup of the larger shifts on some support of width $O(1+h_0)$ lies in $J$. In the original setting the width can be taken to be $O(1+h_0/a)$.
\end{lemma}

\begin{proof}
We first handle the variable setting. For a finite abelian $2$-group $M$ write $\mu(M)$ for its minimum generator number. This equals both $\dim_{\F_2}M[2]$ and $\dim_{\F_2}M/2M$. It is monotone on subquotients and subadditive in short exact sequences. We have $\mu(U/P)=h_0$. Restricting to translations supported on one block costs at most $h_0$ generators by injection of the corresponding quotient into $U/P$. Imposing $k$ additional linear zeros costs at most $k$, since the additional quotient embeds in $R_t^k$.

If $V^{\mathsf T}MW=0$ on two submodules of free modules, then
\[
\mu(\im M)\le\mu\bigl(R_t^{\mathrm{rows}}/V\bigr)+\mu\bigl(R_t^{\mathrm{cols}}/W\bigr).
\]
Indeed $M(W)$ lies in the annihilator of $V$, dual to the first quotient, and the remaining quotient is an image of the second.

For either pair of row lists $A,B$ in the form construction we have
\[
\mu\Bigl(\im\sum_s\gamma_sA_s^{\mathsf T}B_s\Bigr)\ \ge\ \min\bigl\{r_0,\ |\{s:\gamma_s\neq0\}|\bigr\}.
\]
Indeed, in a group with at least $r_0$ active slots, projection to its private block and restriction to $r_0$ active position coordinates exhibit a direct sum of $r_0$ nonzero ideals, by the split independence of the Vandermonde columns modulo two. Otherwise the active first columns are jointly split independent, group by group. The second rows map onto any at most $r_0$ selected active coordinates. After multiplication by the coefficients, projection exhibits the required direct sum. Every nonzero ideal is cyclic and needs one generator, regardless of valuation.

Take a homomorphism $\lambda:K\to R_t$ killing $J\cap K$, with face values $x_{if},y_{if}$ on the constant and linear coordinates. We spell out the three uses of the commutator formula of Section~\ref{sec:supports}, since a loss depending on $t$ here would change the precision gap.
\begin{enumerate}[label=\arabic*.]
\item For lifts on the opposite $B,C$ blocks and an additional translation $\sigma\in P$, the second commutator gives coefficients $\sigma_ix_{if}$ against $B_{if}^{\mathsf T}C_{if}$. At most $2h_0$ are nonzero by the preceding bounds. At most $h_0$ indices are always even, by projection modulo two. Elsewhere a uniform $\sigma$ is odd at the index with probability $1/2$, so at most $4h_0$ nonzero $x$-slots occur outside those indices on either side.
\item On the source side force both lifts to vanish at the exceptional indices and all further indices carrying a nonzero $x$, at most $5h_0$ indices. This kills the source contribution $\tau_j'k_j^1-\tau_j(k_j^1)'$ under $\lambda$, since faces generate cycles. Use the $D,E'$ blocks. The target coefficients are $x_{if}$, so at most $12h_0$ are nonzero, now including exceptional indices.
\item Use $B,C$ with the same source exclusions. Force the second lift's $C_{if}$ to vanish at the at most $12h_0$ target slots just found. The other lift has zero $C$ by its block. All unknown face offsets in the constant part therefore disappear under $\lambda$. The coefficients left are $y_{if}$, at most $24h_0$ nonzero.
\end{enumerate}
Every cutoff used here is below $r_0$ for large $L$. For the original setting use the weighted estimate of Section~\ref{sec:supports} on the larger shifts. There $h=\log[U:P]\le2h_0$. Its use of $h=O(a)$ is only to make the resulting support constant and the intermediate $O(h)$ bounds smaller than $r_0/2$. Indeed the exclusions cost $O(ah/\lfloor a/2\rfloor)=O(h)$. It thus gives $O(h_0/a)$ active face coordinates on restriction to $2^{2a}K$ throughout our range.

In either setting average over all annihilating homomorphisms. Every used face coordinate is nonzero with probability at least $1/2$, so the same order of bound holds for their union. For $D_0$ such faces in a grid the dual filling argument of Section~\ref{sec:supports} encloses each connected component of dual edges in its bounding box. A component with $d'\ge1$ edges has side lengths at most $d'<L$. Its relative cycle closes on the connected part of the outer boundary it meets, then bounds inside the box. The dual squares used there correspond to primal edges in a box of width at most $d'+3$, allowing for the dual offset and clipping at the grid boundary. The sum of these widths is at most $4D_0$. The boxes work simultaneously for all coefficients. The annihilators separate $K/(J\cap K)$, proving the lemma.
\end{proof}

\subsection{Products of arbitrarily many copies}\label{sec:products}

Theorem~I places many copies of our structures inside one graph, and the comparison must then handle all copies at once. A naive count would charge the cost of the mark once for each copy, which is too much. The argument below charges the cost of each copy against the joint cost of the whole tuple, plus a single mark.

Take any finite number $p_0$ of copies indexed externally, with a common external structure fixed pointwise by the product action. Use the subgroup $H_0^{p_0}$ on the reference side and suppose the actual group is precisely $N^{p_0}$. Write $U_*=\{\tau\in U:\tau_p=0\}$. Charge the log index in $(U_*/2^eU_*)^{p_0}$ of the projected subgroup. The initial cost is zero. For $P=\pi^{p_0}J$ and any factor $i$, define $P_i$ by intersecting $P$ with that coordinate alone. The finite quotient $U_*/P_i$ embeds in $U_*^{p_0}/P$. For finite abelian $2$-groups $M$,
\[
|M/2^eM|=|M[2^e]|.
\]
Consequently the local cost measured in $U$ is at most the joint cost plus $e$ for the single mark. This avoids paying for every mark.

For clarity, use a homomorphism on $K^{p_0}$ killing $J\cap K^{p_0}$ and restrict to factor $i$. Lift the translations from $P_i$ to $J$. In all other factors the lifts are in the abelian kernel of $\pi$, where the offsets compose additively. Every commutator used in the proof is therefore supported on $i$. The estimates apply to this restriction, even when $J$ correlates the factors. Taking the supports in all factors gives the same maximum width, and the shift tables multiply across all grids. This argument uses the torsion identity above, since reduction modulo $2^e$ need not preserve an injection.

\phead{Choosing supports.} Use minimum width with a fixed external tie break depending only on the family of supports. This is constant on $N^{p_0}$-orbits, since conjugation preserves all the vanishing subgroups. For atoms keep their indicated supports. All fixed unions have width bounded by the sum, and restriction of local shifts is surjective because the large components are nested. These are the properties needed for the recursive transport of sets.

\subsection{Transfer with growing resource bounds}\label{sec:growing}

We now redo the transfer of Section~\ref{sec:transfer} with explicit dependence on the resource bounds. Fix the syntax $E$. Allow arbitrary finite clocks common to equal sizes, that is, any bound on the number of iteration stages, as long as inputs of the same size get the same bound. Let $B$ bound the permitted hereditary sizes of accepted iteration states, including witnessed-choice states. Use the ordinary bounded primitives of Section~\ref{sec:logic}, with pure literals, codes and primitive outputs of hereditary size polynomial in $n+B+2$, where $n$ counts the entire input. Work with identical bounds and defaults on the compared inputs. Put $h_*=\log(n+B+2)$. For the original and variable-precision settings, respectively, put
\[
W=1+h_*/a,\qquad W=1+h_*.
\]
Up to a constant factor, $h_*$ is the cost of fixing one more object, and $W$ is the resulting width of supports given by Lemma~\ref{lem:projsupports}.

\begin{proposition}[Transfer criterion]\label{prop:criterion}
For a sufficiently large constant $C_E$ depending on the fixed syntax and primitive size exponents, set $w=\lceil C_EW\rceil$. Assume $h_*=o(L)$, $L\ge256(q+w^2+1)$, $16w2^{b-1}<q$, and that the charge scale is divisible by the power of two $q$ in the larger shift ideal. Then all such products with a common fixed part compare to the same uncharged auxiliary evaluation. They agree on pure outputs and failures for matrix operations over all finite fields and finite rings with $v_2(\mathrm{char})\le b$. Here $b\ge1$. Attachments must be preserved by the local maps and groups, and the actual group must be the product specified above.
\end{proposition}

The conditions are exactly those of Theorem~\ref{thm:gridrouting}(ii) with box width $w$, so the proposition says that the routing weights of Section~\ref{sec:routing} carry the whole comparison as long as supports have width $O(W)$.

\begin{proof}
We detail the size dependencies in the two-way induction of Sections~\ref{sec:shifts}, \ref{sec:matrices} and~\ref{sec:transfer}. The auxiliary evaluator checks witnesses in $N^{p_0}$, normal in $H_0^{p_0}$, hence is equivariant under the latter. By induction on the fixed syntax every value, tested candidate, index range and witness set has hereditary size $(n+B+2)^{O_E(1)}$. A comprehension multiplies the number of arguments by a bound for a body value, and a new iteration step begins with an accepted state. Fixing a single range member or any descendant therefore costs $O_E(h_*)$ by orbit--stabilizer. The syntax depth bounds the number of such increases on a branch.

Ordinary iteration preserves the argument stabilizer. In a successful choice history with stabilizer $J_i$ of the parameters and states so far, $N^{p_0}\cap J_i$ acts transitively on the choices. When success is on the target, match the two choices jointly and pull the action back using equality of stabilizers and injectivity of transport. For $g\in J_i$ correct $gc_i$ back to $c_i$ using this kernel. The projection of the choice stabilizer is therefore unchanged. Equivariance of the step puts the next history stabilizer between that subgroup and $J_i$. The entire history thus has a single support of width $O_E(W)$ by Lemma~\ref{lem:projsupports} and the product argument. Keep the old and new supports together for one transition. Earlier entries can be checked individually against that common support. This also covers the terminal witness terms, including the final stationary step.

Only a fixed number of supports occur together in the set recursion, counting, witness checks and matrix comparison. Enlarge $C_E$ to include these unions. More explicitly, allow objects and their descendants up to the individual width bound just obtained, and reserve a fixed multiple of that bound for comparisons. The transport proof uses the common shift on the two objects and adds members for the rank induction. The proof of counting along membership paths retains endpoints and two successive entries. It never keeps a whole path. The clean-plane argument guarantees the required large components throughout.

For a matrix diagram fix the joint deep shift on parameters and index sets. Pair index orbits under the larger shift group vanishing on this base. Multiply the conditioned mass-one tables across factors, grids and both cycle coordinates. Since restriction acts coordinatewise, each marginal is preserved without loss of precision. A larger shift extending the base differs from a deep extension by a group element. Thus it supplies the orbit bijection $P_i$ of Section~\ref{sec:matrices}, with $M'_{ji}P_i=P_jM_{ji}$ whenever both orbit representatives are covered. In characteristic $2^b$ average using Theorem~\ref{thm:gridrouting}(ii) on the base and any two representatives. Compatibility gives a single map per orbit. After identification it is a mass-one sum of translations of an abelian $2$-group, invertible modulo two by taking a sufficiently large Frobenius power, hence invertible modulo $2^b$. All coefficients are central. In odd characteristic the cyclic-quotient projectors of Section~\ref{sec:matrices} use the base and at most three representatives, including a reference orbit. Mixed characteristic follows by the Chinese remainder theorem. This step does not charge for the number of orbits. All field characteristics are covered.

This verifies the hypotheses of the transfer induction at every constructor. The same proof handles tests for failure, semantic transitivity and the fixed-tuple automorphism tests of Section~\ref{sec:logic}.
\end{proof}

The quantitative form of Theorem~A follows by choosing the parameters. The state cap is allowed to grow like $2^{c\sqrt L\log L}$. Then supports have width about $c\sqrt L$, the routing network needs side length about $c^2L$, and the precision $b=\lfloor a/2\rfloor$ still leaves room for $16w2^{b-1}$ to stay below $q=L/2^{10}$ when $c$ is small.

\begin{corollary}[\hyperlink{thmH}{Theorem~H}, memory with rank]\label{cor:memory}
On the original $B^+,B^-$, for each fixed $E$ there is $c_E>0$ such that the two answers agree for all large $L=2^a$ with state cap
\[
B=\bigl\lfloor2^{c_E\sqrt L\log L}\bigr\rfloor\qquad\text{and}\qquad b=\lfloor a/2\rfloor.
\]
This includes every finite field and arbitrary common finite clocks.
\end{corollary}

\begin{proof}
Take $q=2^{a-10}$. The charge $2^{4a}$ admits this division in $2^{2a}R_{8a}$. Here $w=O_E(1+c_E\sqrt L)$. Both inequalities of Proposition~\ref{prop:criterion} follow by taking $c_E$ sufficiently small, and $h_*=o(L)$. The linear consistency test of Section~\ref{sec:inputs} separates the inputs in polynomial time. Since $n=L^{O(1)}$, the bound is at least $2^{n^\eta}$ for some absolute $\eta>0$ eventually.
\end{proof}

\section{How much cyclic precision is necessary?}\label{sec:precision}

The matrix comparison of Section~\ref{sec:matrices} works over rings whose characteristic has $2$-adic valuation at most $a/2$, a constant fraction of $\log_2n$. Every finite field passes this test, but the separating query is itself a linear system over $\Z/2^{8a}\Z$, so a logic that may solve linear systems over cyclic rings of large $2$-adic valuation defines it. This section asks how much $2$-adic precision a logic needs. If rings are supplied at run time, the allowed valuation can be measured against the input size, and the comparison then separates different budgets. The answer has three parts. A bounded number of extra bits can be simulated (Corollary~\ref{cor:boundedgap}). Extra bits that grow faster than $\log\log n$ give strictly more power (Theorem~\ref{thm:growinggap}). Between these two regimes the question is open.

\subsection{Cyclic solvability and the first separation}\label{sec:cyclic}

For a polynomial-time computable nonnegative integer budget $f(n)$, let $\mathcal{C}_f$ extend the bounded full-input logic by field rank and by solvability of linear systems over cyclic rings $\Z/m'\Z$ whose ordered codes have polynomial size and satisfy
\[
v_2(m')\le f(n).
\]
Here $n$ is the size of the original input throughout a computation. Ineligible moduli give a fixed false answer. These operators run in polynomial time. Indeed, for a system $Ax=b'$, each column gives the permutation $(w,r)\mapsto(w,r+A_{w,x})$ of row indices times ring labels. The group generated by all columns consists of the translations by their module span, which it represents faithfully. The system is solvable exactly when the group order does not change after adjoining the translation by $b'$. We call this the column translation test. Permutation-group orders are computable in polynomial time, and the numerical guard can be computed on ordered numbers. A larger budget simulates a smaller one by checking the smaller guard. For rational $c>0$, write $\mathcal{C}^{\log}_c$ for the budget $\lfloor c\log_2n\rfloor$. If $c=r/s$, the comparison $2^{sk}\le n^r$ implements its guard. We first record what the constant-support proof gives before using modular routing to separate closer budgets.

The first separation uses padding. Adding many inert atoms to the input increases $n$ without changing the structures, so a budget proportional to $\log n$ can be made to allow exactly the precision $8a$ that the separating query needs, while a budget with a smaller slope allows at most $a/4$, which Proposition~\ref{prop:basis} covers.

\begin{theorem}[Geometrically spaced budgets]\label{thm:geometric}
For some $c_0>0$ with integral reciprocal, the constants $c_j=c_0/32^j$ satisfy $\mathcal{C}^{\log}_{c_{j+1}}\subsetneq\mathcal{C}^{\log}_{c_j}$ for every fixed $j\ge0$.
\end{theorem}

\begin{proof}
Choose an integer $d_0=1/c_0$ so large that the base construction fits within $2^{8ad_0}$ atoms for all large $L$. For each fixed $j$, pad with distinguished ordered singleton blocks to total size $n=2^{8ad_0 32^j}$, using an explicit padding sort disjoint from the original data. All groups and comparisons extend by the identity, and $\log n=O_j(a)$, so all supports still have constant size. The test~\eqref{eq:query} on the nonpadding sort, together with the eligibility guard for $c_j$, is a query in $\mathcal{C}^{\log}_{c_j}$. Its rows and columns can be formed by ordinary comprehension, using the class sets as indices and the ordered labels as residues. On these pairs the modulus is $2^{8a}$, which passes the guard. Every ring allowed by the smaller budget has $v_2(m')\le a/4$. The proof of Proposition~\ref{prop:transfer} therefore gives agreement for $\mathcal{C}^{\log}_{c_{j+1}}$ on all sufficiently large pairs, which contradicts any definition of the query in $\mathcal{C}^{\log}_{c_{j+1}}$.
\end{proof}

This is a hierarchy for budgets measured in the size of the original input. Allowing a call to replace the ambient structure by an arbitrarily padded interpretation would change the definition.

\subsection{Simulating extra bits of precision}\label{sec:simulate}

How far can one lower a budget without changing the logic? The character of Section~\ref{sec:character}, which obstructed compatible grid weights, also turns a high-precision system into a larger low-precision system. In what follows $1\le b\le t$ and $D=2^{t-b}$.

The idea is to replace a solution of the system over $R_t$ by its moments. Suppose $x$ were a solution. For every multi-index $\alpha$ of weight at most $D$ we could record the value of the polynomial function $B_\alpha(x)=\prod_l\binom{x_l}{\alpha_l}$, reduced modulo $2^b$. The new system has one unknown $\mathcal{L}(B_\alpha)$ for each such value, and it asks only for linear consequences of the original equations, read through the truncated character. A genuine solution gives a solution of the new system. Conversely, a solution of the new system behaves like an expectation over solutions of the original one, for every polynomial of degree at most $D$, and this is enough to rule out the certificate $yA=0$, $yc\neq0$ of inconsistency, just as in the proof of Corollary~\ref{cor:precisionwidth}.

\begin{theorem}[Changing precision]\label{thm:changeprecision}
For $Ax=c$ over $R_t$ with $v$ variables and $r$ rows, solvability is equivalent to solvability of one system over $R_b$ with $\binom{v+D}D$ unknowns and at most $1+rD\binom{v+D}D$ equations. The construction commutes with permutations of rows and variables. For fixed $t-b$ and polynomial-size residue sorts it is a choiceless polynomial-time construction.
\end{theorem}

\begin{proof}
For a multi-index $\alpha$ of nonnegative integers of total weight $|\alpha|\le D$, let $B_\alpha(x)=\prod_l\binom{x_l}{\alpha_l}$ on canonical representatives $0,\dots,2^t-1$, reduced into $R_b$. These functions are independent over $R_b$. Evaluate on vectors of weight at most $D<2^t$ in order of increasing weight to obtain a unit triangular matrix. Products of degrees $e,f$ lie in their span through degree $e+f$ when $e+f\le D$. This follows by grouping, in each coordinate, the pairs of chosen subsets by the size of their union.

Use one unknown $\mathcal{L}(B_\alpha)$ per multi-index and impose $\mathcal{L}(1)=1$. Put $Z_i=\chi(A_ix-c_i)$ for row $i$. Require
\[
\mathcal{L}\bigl(B_\beta\,[X^j](Z_i-1)\bigr)=0\qquad\bigl(1\le j\le D,\ |\beta|\le D-j\bigr).
\]
Explicitly, the coefficient on unknown $\alpha\ge\beta$ is
\[
\binom\alpha\beta\,[X^j]\,\chi(A_i\beta-c_i)\prod_l\bigl(\chi(A_{il})-1\bigr)^{\alpha_l-\beta_l},
\]
and it is zero otherwise. This follows by choosing $\beta_l$ objects first and expanding the remaining powers of $\chi(A_{il})$ around $1$. In particular, a coefficient of degree $j$ in $Z_i$ uses basis functions of degree at most $j$. All binomials are evaluated integrally before reduction.

Evaluation at a solution satisfies the equations. Conversely, inconsistency gives $yA=0$ with $yc\neq0$ in $R_t$. Indeed the nonzero class of $c$ in the cokernel is detected by a map to $R_t$, by cyclic decomposition. Use nonnegative representatives of $y_i$ and telescope the product $\prod_iZ_i^{y_i}$ one factor at a time. Each positive degree at most $D$ has zero expectation. A singled-out factor $Z_i-1$ of degree $j$ is multiplied by a combination of the allowed $B_\beta$, by the degree bound and product rule. But the product is the constant function $\chi(-yc)\neq1$. This contradicts normalization.

Multi-indices are multisets of at most $D$ variable names. For fixed $D$ they can be built by bounded products and duplicate elimination. Each displayed coefficient needs only the named positions and arithmetic on ordered numbers. No basis order enters the resulting system.
\end{proof}

\subsection{The size of a common system of linear readouts}\label{sec:readouts}

The preceding construction linearizes many functions using the same coordinates. Its number of unknowns grows like $v^D$, which is polynomial only when $D=2^{t-b}$ is bounded. There is a lower bound on this particular design, even if the coordinates can be arbitrary nonlinear functions.

\begin{proposition}[Shared linear readouts]\label{prop:readouts}
Let $g:R_t\to R_b$ distinguish $0$ from $2^{t-1}$. Suppose $\Phi:\{0,1\}^v\to M$, where $M$ is an $R_b$-module generated by $h$ elements. Suppose every function
\[
x\longmapsto g\Bigl(y+\sum_{i\in S}x_i\Bigr),\qquad y\in R_t,\quad S\subseteq[v],
\]
is a linear readout of $\Phi$. Then $h\ge\sum_{j=0}^{\min(v,D)}\binom vj$.
\end{proposition}

\begin{proof}
Let $\Delta g(y)=g(y+1)-g(y)$. The expansion of $(1+\Delta)^{2^{t-1}}g(0)-g(0)$ is nonzero and its terms of orders $1,\dots,D-1$ vanish modulo $2^b$. Therefore $\Delta^Dg$ is not identically zero. For each $j\le D$ choose $y_j$ with $c_j=\Delta^jg(y_j)\neq0$. For each $j$-set $S$, alternate over $U\subseteq S$ the readouts $g(y_j+\sum_{i\in U}x_i)$, with signs $(-1)^{j-|U|}$. On Boolean inputs the result is $c_j\prod_{i\in S}x_i$. Collect these new readouts as one map $M\to R_b^N$, with $N$ the claimed lower bound. In its image, alternating the vectors at inputs $\one_U$ for $U\subseteq T$ isolates $c_{|T|}$ on coordinate $T$. Multiplying each isolated vector by a suitable power of two gives an element of order two on that coordinate. Thus the image contains $N$ independent elements of order two. A finite abelian $2$-group generated by $h$ elements has at most $2^h$ elements killed by two, by cyclic decomposition.
\end{proof}

For fixed $D$ this matches the leading term of the upper bound. For example $g(y)=[X^D]\chi(y)$ satisfies the separation condition. The proposition assumes a common feature map for all affine probes. A general reduction may depend on the entire instance.

\begin{corollary}[\hyperlink{thmF}{Theorem~F}, bounded gaps]\label{cor:boundedgap}
For budgets $1\le f\le g\le f+O(1)$ we have $\mathcal{C}_f=\mathcal{C}_g$.
\end{corollary}

\begin{proof}
To simulate an invocation at budget $g$, first check its guard. If the modulus has valuation $t>f(n)$, put $b=f(n)$. Here $D$ is bounded by a constant independent of the input. Separate the odd part by the Chinese remainder theorem, and use Theorem~\ref{thm:changeprecision} on the power of two whenever necessary. The smaller guard admits the odd part. A factor of modulus one is vacuous. The simulation applies recursively inside expressions with the original witnesses and bounds on the simulated states.
\end{proof}

\subsection{Separating two budgets with the same leading slope}\label{sec:sameslope}

The proof of Theorem~\ref{thm:geometric} used widely separated slopes. For closer budgets we use the variable-precision variant in Section~\ref{sec:quant}. Its charge has order two. This gives room for the permutation average almost up to the precision of the input ring. The routing weights of Section~\ref{sec:routing} hide the charge from observers of width $w$ as long as $2^{t-b}$ exceeds a constant times $w$, and for programs with polynomial resources the width is $O(\log n)$. A logic whose precision $b=f(n)$ falls short of the input precision $t=g(n)$ by more than $\log\log n$ plus a growing amount therefore cannot see the charge.

\begin{theorem}[\hyperlink{thmF}{Theorem~F}, growing gaps]\label{thm:growinggap}
There is an absolute $c_*>0$ such that the following holds for the budgets of~\S\ref{sec:cyclic}. Suppose eventually
\[
1\le f(n)\le g(n)\le c_*\log n,\qquad g(n)-f(n)-\log\log n\longrightarrow+\infty.
\]
Then $\mathcal{C}_f\subsetneq\mathcal{C}_g$. In particular all distinct positive rational slopes up to $c_*$ give distinct log-scale classes.
\end{theorem}

\begin{proof}
In the variable construction with $t\le a$, the population is bounded by $L^K$ for some absolute integer $K$ and all large $L$. Indeed the number of grids, faces and summation constraints is polynomial in $L$, and every block atom uses boundedly many coordinates over a ring of size at most $L$. Choose $c_*=1/(4K)$. Set $n=2^{2Ka}$ and $t=g(n)$. For all sufficiently large $a$ we have $2\le t\le a/2$. Use the variable pair with distinguished ordered singleton padding to exactly $n$ atoms. Group actions and local shifts fix the padding.

For the upper query take the marked consistency test of Section~\ref{sec:inputs} on the nonpadding data, rejecting malformed codes and ineligible moduli. In detail, put weights of sum one on each block of configurations above the marked sheet. For an edge state $y$ at the mark require its weighted difference label against the selected state to have the same value at either endpoint. The test is a cyclic linear system with a variable for that common value and one per weight. Its modulus $2^t$ is eligible for $g$. In the plus input the all-zero configurations give a solution. In the minus input use the all-zero state for each edge, so the weighted labels are the weighted selected scalars. Summing the vertex equations would give $0=2^{t-1}$ in $R_t$, an impossibility.

For an arbitrary fixed smaller-budget program use $B=n^{O_E(1)}$, so $w=O_E(\log n)$. Put $q=2^{t-1}$ and $b=f(n)$. Then
\[
\frac q{2^{b-1}}=2^{g(n)-f(n)}\gg\log n,\qquad q+w^2=o(L),
\]
where the first ratio to $\log n$ tends to infinity. The charge is $q$ times a unit in $R_t$. Proposition~\ref{prop:criterion} gives agreement, contradicting a definition of the query. Inclusion follows by checking the smaller guard. Finite initial sizes where the bounds cross can be handled by a finite table of isomorphism types, or by direct enumeration of all orders at those sizes.
\end{proof}

\phead{Example.} For $0<c<c_*$ rational, take $f(n)=\lfloor c\log n\rfloor$ and $g(n)=f(n)+2\lceil\log\lceil\log n\rceil\rceil$, adjusting the finitely many small values as needed. The two budgets have the same leading slope, yet the theorem separates them. If the second term is replaced by ten, Theorem~\ref{thm:changeprecision} simulates the extra precision with $D=1024$.

\phead{The gap that remains.} A bounded additive difference is covered by Theorem~\ref{thm:changeprecision}. The result above leaves gaps such as $\frac12\log\log n+O(1)$ unresolved. The lower bound on common linear readouts does not close that interval.

\section{A separating query in logarithmic space}\label{sec:logspace}

A sum of local functions can take the same value at every assignment even though no single local function is constant. Such a sum can be computed in two ways. An algorithm with access to an order on its input simply picks one assignment and adds up. A logic without an order on the variables or their domains cannot pick an assignment, but it can solve a linear system with compatible local weights. We use this to give a separating query of very low complexity.

The charged grids fit this pattern. On the marked sheet, each vertex contributes a local function of the states around it, and the sum over all vertices is the total charge on that sheet, whichever states are plugged in. The total is $0$ in $B^+$ and $\rho$ in $B^-$. Section~\ref{sec:addtables} adds these local functions to the inputs as explicit tables, so that the query only has to add them up.

\begin{theorem}[\hyperlink{thmB}{Theorem~B}]\label{thm:logspace}
There is a query in a fixed vocabulary of arity at most two that is decidable in deterministic logarithmic space and by uniform $\TCz$ circuits, that is definable in $\FPord$, and that separates the expansions of $B^+$ and $B^-$ by local tables. It has no definition in $\logic$.
\end{theorem}

\subsection{The query on arbitrary inputs}\label{sec:logspacequery}

A query must be defined on all structures of its vocabulary, not only on those we build. This subsection describes the format of a valid input, the first-order checks that reject everything else, and the answer on valid inputs.

The data consist of a finite set $D$ of variables, a nonempty domain $X_d$ for each $d\in D$, a set $J$ of factors, and a linearly ordered set of $M\ge2$ labels. The labels are read as $\Z/M\Z$ in order, starting at zero, and come with an addition table. A factor $j$ has an ordered list of distinct variables with underlying set $S_j$, and a full table of a function
\[
P_j:\prod_{d\in S_j}X_d\longrightarrow\Z/M\Z.
\]
We require $|S_j|\le54$ and at most four occurrences of any variable across the factors. The domains themselves may grow with the input.

The vocabulary has unary predicates for variable, factor, label and row identifiers, and binary relations for domain membership, the label order, and the positions of the variables in each scope. Each row is linked to its factor, to its argument entries by position, and to its output label. Each addition fact uses a tuple identifier with three binary projections. All position predicates come from fixed lists. We require each table to have exactly one row for every admissible argument tuple and no other rows. These conditions, including typing and functionality of the links and the use of an initial segment of the positions, are first-order checks. To check the addition table, require a total function, require that adding the least label on the right is the identity, and require that a successor step in the right argument advances the result by one, with wraparound. Induction along the label order shows that this gives exactly cyclic addition. Atoms and predicates outside these data are immaterial.

Write $x_S$ for the restriction of an assignment $x$ to $S$. We impose a further test for every variable $d\in D$: for each assignment to $\bigcup_{j:d\in S_j}S_j$, changing $x_d$ to any other member of $X_d$ must leave the sum
\[
\sum_{j:d\in S_j}P_j(x_{S_j})
\]
unchanged. This is also first order, since the union has at most $216$ variables and the sum has at most four terms. One can enumerate the incident factors by a bounded tuple, require the tuple to exhaust them, and quantify over their rows with agreement on common variables. The query rejects if any test fails. Otherwise the sum
\[
C=\sum_{j\in J}P_j(x_{S_j})
\]
does not depend on $x$, because any two assignments are connected by changes of single variables. The query accepts exactly when $C=0$.

\phead{Logarithmic space and constant depth.} Use the order of the presentation to take the least member of each domain; this choice does not affect the answer. A logarithmic-space machine can rescan the input for each factor and maintain the sum modulo $M$. For a constant-depth implementation, form the predicate on pairs $(j,r)$ saying that $j$ is a factor and $r$ is a label strictly preceding its selected output. Its cardinality is the ordinary integer sum of the selected values. This sum is zero modulo $M$ exactly if the cardinality equals that of $I\times\Z/M\Z$ for some initial segment $I$ of the presentation order on the whole universe, allowing the empty segment and the full one; indeed, the quotient, when integral, is at most $|J|$. Take the disjunction over these segments. Two sets of pairs have the same size if each has size at least that of the other, and each such inequality uses one majority gate on the indicators of the first set and the complemented indicators of the second, padded for the tie convention. All remaining tests are fixed first-order formulas on the ordered presentation. The usual tuple-indexed circuit construction gives uniform $\TCz$, with no division gates.

\subsection{An order-free linear test}\label{sec:orderfree}

A logic cannot pick an assignment, but it can ask for a weighted combination of rows at every factor that is consistent on overlapping variables. The weights $\lambda_{j,u}$ below form a formal local distribution on the rows $u$ of each factor $j$, and the middle equations ask that two factors induce the same marginal on their common variables. A global assignment gives such weights, namely point masses on the rows it selects. Lemma~\ref{lem:orderfree} shows that every family of consistent weights, even with signed weights in a cyclic ring, computes the correct sum $C$.

Introduce a variable $\lambda_{j,u}$ over $\Z/M\Z$ for every row $u$ of every factor $j$, identifying the row with its argument tuple. Require
\[
\begin{aligned}
&\sum_u\lambda_{j,u}=1&&(j\in J),\\
&\sum_{u:\,u_T=z}\lambda_{j,u}=\sum_{u':\,u'_T=z}\lambda_{k,u'}&&\Bigl(T=S_j\cap S_k,\ z\in\prod_{d\in T}X_d\Bigr),\\
&\sum_{j,u}P_j(u)\,\lambda_{j,u}=0.
\end{aligned}
\]
The middle equations are imposed for all pairs of distinct factors. A global assignment gives weights supported on its selected rows, so $C=0$ implies that the system is solvable. The converse is the following lemma.

\begin{lemma}\label{lem:orderfree}
On inputs passing the tests, every family of weights satisfying the first two lines gives $\sum_{j,u}P_j(u)\lambda_{j,u}=C$.
\end{lemma}

\idea Expand each local function by inclusion and exclusion into pieces $P_{j,T}$ that depend on subsets $T$ of its scope. Because the global sum is constant, the pieces for any nonempty $T$ cancel when summed over the factors that contain $T$. Consistent weights give the same marginal on $T$ to all these factors, so the weighted pieces cancel as well, and only the constant pieces, whose sum is $C$, remain.

\begin{proof}
For the proof only, fix a reference assignment $b$. Expand each local function into functions of subsets $T\subseteq S_j$ by putting
\[
P_{j,T}(z)=\sum_{U\subseteq T}(-1)^{|T|-|U|}P_j\bigl(z_U,b_{S_j\setminus U}\bigr).
\]
Then $P_j(u)=\sum_{T\subseteq S_j}P_{j,T}(u_T)$ by inclusion and exclusion. For every nonempty $T$, the sum of $P_{j,T}$ over the factors $j$ with $S_j\supseteq T$ vanishes. Indeed, apply the same alternating difference to the global sum at $b$, which is constant; the factors omitting a coordinate of $T$ cancel in pairs. For $T=\varnothing$ the sum is $C$.

For each $T$ occurring in a scope, the marginal $\sum_{u:\,u_T=z}\lambda_{j,u}$ is the same for all $j$ whose scopes contain $T$; this follows by summing the intersection equations over the remaining coordinates. Grouping the weighted expansion by $T$ and $z$, the common marginal therefore multiplies zero for every nonempty $T$. The empty marginal is one by normalization. This proves the claim over every cyclic ring, without division.
\end{proof}

\phead{Two group orders suffice.} Write the system as $A\lambda=b'$ with row set $W$. The coefficients and the right side are first-order definable. An intersection assignment can be indexed, for example, by a row of the first factor that restricts to it, and repeated equations are harmless. The different kinds of equations can be tagged and padded to a common tuple length using the first two labels. For each column $c$ form the permutation
\[
(w,r)\longmapsto(w,\,r+A_{w,c})\qquad(w\in W,\ r\in\Z/M\Z),
\]
extended by the identity off this definable domain of tuples. The group these permutations generate consists of the translations by the additive span of the columns, which equals their span over $\Z/M\Z$, and translation is faithful. Compare its order with the order of the group obtained by adjoining the translation by $b'$. The orders are equal exactly when the system is solvable. These are two applications of the group order operator of~\cite[Definition~II.4 and Lemma~III.3]{Dahan25}. Invalid parameter tuples may index the identity, and equality is tested bit by bit on a common numerical domain. This proves definability in $\FPord$ without choosing any assignment inside the logic.

\subsection{Adding the tables to the charged grids}\label{sec:addtables}

It remains to put the charged grids into this format, so that the local functions add up to the charge on the marked sheet, and to check that the comparison of Section~\ref{sec:transfer} survives the added tables.

Take $M=2^{8a}$ and the marked sheet $t=0$ at the index $p$. Make a variable for each edge $e$, with domain all states $y_e$ of $e$ on that sheet. For each face $f$ make four more variables, with domains the corresponding blocks of $(0,u_f)$, $v_f$, $w_f$ and $\ell_f$. Put a factor at each vertex $v$, whose scope contains the incident edges and the four variables of each face through $v$. There are at most six edges and twelve faces, and each variable occurs at two or four vertices, as required.

For an assignment to this scope, take a configuration at $v$ whose face coordinates agree with the assigned face variables, and write $y'_{v,e}$ for its selected edge states. Such configurations exist, because one scalar can always be solved for, with coefficient $1$ or $-1$. Store the value
\[
P_v=\sum_{e\ni v}\partial_{ve}\,\Delta\bigl(y_e,y'_{v,e}\bigr).
\]
The configuration itself is not stored in the row. By~\eqref{eq:Delta}, the only unspecified terms are the selected scalars $z'_{v,e}$, and their signed sum is the prescribed charge, so the table is well defined. At the two ends of an edge the reference state $y_e$ is the same and all selected face coordinates agree. Hence all terms except the selected scalars cancel when summed over the vertices, and every assignment gives
\[
C=\sum_vb_{p,v}(0)=2^{4a}\delta_p
\]
on the charged inputs. The single-variable tests therefore hold, and the answer is true on $B^+$ and false on $B^-$.

\phead{Compatibility with the comparison.} Give the label, addition, variable and factor identifiers singleton preorder classes. Give all rows of a factor one class together, irrespective of their values. Use consistent positions and class orders on all three inputs. Each new nonsingleton class has polynomial size, since the arity is fixed and each old domain has polynomial size. The number of rows per factor is the same on the three inputs, because only the charges differ.

The full marked automorphism groups extend uniquely. They preserve the domains and $\Delta$, carry legal configurations to legal configurations, and therefore preserve every table entry under the induced permutation of its arguments. Conversely, the original sorts and predicates are still present, and each row is determined by its factor and its arguments. For local transport, give each singleton identifier the empty support and every row at $v$ the full star of $v$ in grid $p$; thus the union of the supports of an entire new class has size at most six. Transport the arguments by their old maps and take the unique target row. On this star the shift takes a legal configuration to a legal configuration and adds the same scalar to both states in each $\Delta$ term, so it preserves the value of the row. The inverse local map has the same property. All new relations are preserved and reflected on common supports, and the transport identities with the acting groups follow on the arguments and hence on the rows. The argument of Section~\ref{sec:transfer} therefore applies to the expanded inputs, which proves Theorem~\ref{thm:logspace}.

\section{Witnesses on the whole input versus witnesses on reducts}\label{sec:reducts}

Our witness checks always refer to the whole input. A natural alternative lets each choice call check automorphisms only of the reduct to the relation symbols occurring in that call. We show that this alternative is strictly stronger. Write $\Lfull$ for bounded $\CPT$ with full-input witnessed choice, and $\Lred$ for the variant in which each call checks automorphisms of the reduct to the symbols it mentions. Both conventions require the witnesses to fix every parameter and every preceding state. The difference matters because a reduct can have many more automorphisms than the whole input. A call that ignores some relations may therefore find witnesses for choices that the whole input does not allow.

\begin{theorem}[\hyperlink{thmE}{Theorem~E}]\label{thm:reduct}
There are a finite signature $\sigma$ of arity at most two, a fresh unary predicate $P$, and a total $\Lfull[\sigma]$-sentence $\psi$ with a single witnessed fixed point, such that the query
\[
\mathfrak D\longmapsto\psi(\mathfrak D\restriction\sigma)\qquad(\mathfrak D\text{ a }\sigma\cup\{P\}\text{-structure})
\]
has no $\Lfull[\sigma\cup\{P\}]$-definition, even with uniform field rank and the stronger tests of Section~\ref{sec:logic}, within the bounds of Proposition~\ref{prop:basis}. Consequently $\Lfull$ is strictly weaker than $\Lred$ over finite vocabularies. Moreover, $\Lfull$ is not closed under inverse images of one-dimensional quantifier-free interpretations.
\end{theorem}

Here a witnessed fixed point is a single choice call in the sense of Section~\ref{sec:logic}, an iteration whose steps make witnessed choices. A one-dimensional quantifier-free interpretation builds a new structure whose universe is a definable subset of the old one, with each new relation defined by a quantifier-free formula over the old relations; deleting a relation symbol is the simplest example. The query of the theorem is the inverse image of the query defined by $\psi$ under such a deletion. Closure under such interpretations is a basic robustness property of a logic, and the full-input convention, which our lower bound relies on, loses it.

The idea is simple. We use the marked grid $p$ of the two charged structures, on whose marked sheet $t=0$ the total charge is $0$ in $B^+$ and $2^{4a}\neq0$ in $B^-$. We attach a copy of that sheet, tied to the original by the predicate $P$. While $P$ is present, the copy has no symmetries beyond those of the original, and the lower bound applies. Once $P$ is forgotten, the copy acquires enough automorphisms for witnessed choice to pick coordinates one by one, after which the total charge can be read off. In the reduct the copy is a single sheet, detached from the forms and from the other grids. Its face coordinates can then be translated freely, with the scalar corrections that $\Delta$ requires, and these translations are the witnesses that the choices need.

\phead{A copy of one sheet.} Keep the entire original input. In separate ordered blocks, take copies of the four coordinate sets of each face, of the states of each edge, and of the configurations of each vertex, all from the marked sheet of grid $p$. For the coordinate $u$, copy the fibre over the mark in the $(t,u)$ block; for $v$, $w$ and $\ell$, copy the corresponding output blocks. In the copy, retain the projections of states to face coordinates and the incidence of configurations with their selected states. Also retain the cyclic successor on each coordinate set, the test $\Delta(y,y')=0$ inside an edge block, and the scalar successor $z\mapsto z+1$ inside each fixed projection fibre. Use the ordered block identifiers to specify the incidences and orientations of the grid, including $c_f(e)\in\{0,1,-1\}$, by fixed binary relations; equivalently these identifiers can be singleton blocks. The copy contains no constraints relating different sheets or computing linear forms.

For each copied block and its source, create one block of atoms for all pairs of a source element and a copied element, with two position projections. The new predicate $P$ marks the pairs in which the second entry is the copy of the first. These blocks grow only polynomially. With $P$ present, every automorphism of the original input extends uniquely: the marked sheet is preserved, the four coordinate actions are translations there, the scalar change on any fixed projection fibre is constant, and the original actions preserve $\Delta$. Conversely, the projections and $P$ force the extension.

This modification preserves the lower-bound comparison. Use the same expansion on the marked uncharged structure. Give each copied atom the support and the local shift of its source, and give a pair atom the union of the supports and the componentwise shift; identifiers have empty support. These maps preserve the copy relation in both directions, since they are bijections on the respective blocks for a common shift. The extra relations inside an edge block are preserved, because the scalar shift is constant on that edge and sheet. The extended actions commute with the local comparisons whenever the original ones do. Thus the groups, the projected subgroup estimates and the transport of witnesses apply unchanged, and the expanded charged inputs still cannot be distinguished by a full-input sentence.

\phead{Choosing face coordinates after deleting $P$.} The rest of the section describes the sentence $\psi$, which works on the reduct. It makes two rounds of witnessed choices. It first fixes a tuple of coordinates at every face of the copy, and then fixes one state on every edge outside a spanning tree. After these choices the copy is rigid enough that the solvability of its system can be tested directly.

In the reduct, a permutation of the copy that preserves its internal relations extends by the identity on the original input and by the induced action on pair atoms. Write $Q=|R|$. A cyclic successor on $Q$ elements gives all differences in $\Z/Q\Z$ by counting successor steps; $\CPT$ can do this by bounded iteration and perform arithmetic on the ordered ordinals below $Q$. No origin in a coordinate set is needed.

At each face $f$, in block order, choose a tuple $(u_0,v_0,w_0,\ell_0)$ from the product of its four coordinate sets. For an ordered pair of candidate tuples, write the first as above and write $(\alpha,\beta,\gamma,\eta)$ for the coordinate differences from the first to the second. Translate the four coordinate sets of $f$ by these amounts and leave the others fixed. For each edge $e$ of $f$, send a state $y$ with face coordinates $(u,v,w,\ell)$ at $f$ to the state $y'$ over the translated projections, with all other face projections unchanged, satisfying
\[
\Delta(y,y')=c_f(e)\bigl[\alpha(v-v_0)+\gamma(\ell-\ell_0)-(u-u_0)\beta-(w-w_0)\eta\bigr].
\]
The right side uses coordinate differences only. To find $y'$, take the unique state over the new projections with relative value zero from $y$ and advance its scalar by the right side, using the successor. Fix all states on the other edges. In external coordinates the scalar change is
\[
z'-z=c_f(e)\bigl[\alpha(v-v_0)+\gamma(\ell-\ell_0)+u_0\beta+w_0\eta\bigr].
\]
Thus the difference of the corrections on any two states of the edge is exactly the change in the bilinear term subtracted in $\Delta$, so the map is bijective and preserves both $\Delta$ and the scalar successor. At a vertex, the bracket takes the same value on both edges of $f$, because the face coordinates agree, and the signed sum of the corrections vanishes since $\partial c_f=0$. Hence the map extends to configurations through their selected states. It witnesses the prescribed move and fixes all earlier face choices pointwise.

\phead{Choosing edge states and reading the answer.} Retain only the states whose projections agree with the selected tuples. Compute a spanning tree on the ordered grid identifiers, for example by taking edges in order whenever they join distinct components. For every edge $e$ outside the tree, in order, choose one of its $Q$ retained states. To move between two candidates, measure their scalar difference $d$ by successor steps, take the fundamental cycle $C_e$ with coefficient $+1$ at $e$, and on each edge $j$ advance the scalar in every projection fibre by $d\,C_e(j)$. Extend to configurations by incidence. Since $\partial C_e=0$, this is an automorphism. It fixes all coordinate atoms and all states on every other edge outside the tree, so it preserves the whole prefix of choices.

A single witnessed fixed point stores the sequence of chosen face tuples, followed by the chosen states outside the tree. Its witness term enumerates the maps just described for all ordered pairs of current candidates. At exhaustion, a singleton dummy leaves the state unchanged, with the identity as witness. The output asks whether the chosen states extend to compatible configurations on the copy. To test this, root the tree at the least vertex and compute, from the leaves up, the possible states of each parent edge: scan the configurations with retained projections, checking the choices outside the tree and the allowed states of the children. At the root, test existence without a parent edge. Accept exactly when this test fails.

On the constructed inputs, the remaining equations are exactly the signed vertex sums of the scalars. Given all the scalars outside the tree, each equation at a vertex other than the root determines its last edge uniquely, in leaf order, because its coefficient is $1$ or $-1$. The equation at the root holds exactly when the total charge vanishes. Thus every path accepts on the reduct of the expanded $B^-$ and rejects on the reduct of the expanded $B^+$.

\phead{Totality on all inputs.} A sentence must behave well on every structure, so $\psi$ first checks that its input has the expected shape. Before making any choice, check the sorts, the block orders, the coordinate and projection incidences, a connected incidence graph on the vertex identifiers with distinct endpoints on each edge, and the cyclic successors. Require at most four faces per edge and functional projections on the specified domains. For every edge and every tuple of incident coordinate values, require exactly $Q$ states over that tuple, forming one scalar successor cycle. Require a common positive $Q$ for the coordinate sets and at least one face. Check that configurations specify one state on each incident edge and are determined, within each vertex block, by their selected states.

For every face and every pair of candidate tuples, construct the proposed map on the whole reduct and check that it is a well-defined permutation preserving all relations, that it sends the first tuple to the second, and that it fixes all earlier coordinate sets pointwise. For every edge outside the tree and every $d$, check the proposed permutation in the same way, requiring that it fix the coordinate atoms and the state blocks of the other edges outside the tree pointwise, and advance every fibre on its own edge by $d$. Reject undefined or ambiguous images. These checks do not enumerate global selections: the products have bounded arity, and all maps and tests range over polynomially many atoms, tuples and ordered numbers. Connectedness, the spanning tree and its cycles are computable by ordinary bounded iteration. Thus all checks, the witnessed run and the output test use polynomial time and polynomial hereditary size. If a check fails, use only the dummy choice with the identity and return false. Otherwise all witness obligations follow from the checks, on every possible path.

\begin{proof}[Proof of Theorem~\ref{thm:reduct}]
The lower bound for the expanded pair proves the nondefinability assertion. Reduct semantics computes the displayed query by omitting $P$ and mentioning all symbols of $\sigma$. Conversely, full-input semantics is simulated in $\Lred$ by adding tautological occurrences of every input relation to each witnessed call. Deleting $P$ is itself a quantifier-free interpretation on the unchanged universe.
\end{proof}

\section{Isomorphism of cubic graphs}\label{sec:cubic}

We now show that the same comparison defeats $\logic$ on graph isomorphism itself, for connected bridgeless bipartite cubic graphs. Isomorphism of graphs of bounded degree is decidable in polynomial time~\cite{Luks82}, so this is a natural polynomial-time problem outside the logic. We do not use an ordinary polynomial-time reduction: such a reduction would leave open the possibility that the new structures have extra automorphisms, and hence extra witnesses. Instead we lift the atom comparison to the graphs themselves.

The input to isomorphism is an ordered pair of graphs. We represent it by their disjoint union, with unary predicates for the two components; each graph itself is simple and uncolored. The component predicates matter, because witnesses are automorphisms of the entire input. Section~\ref{sec:nocomponents} removes them.

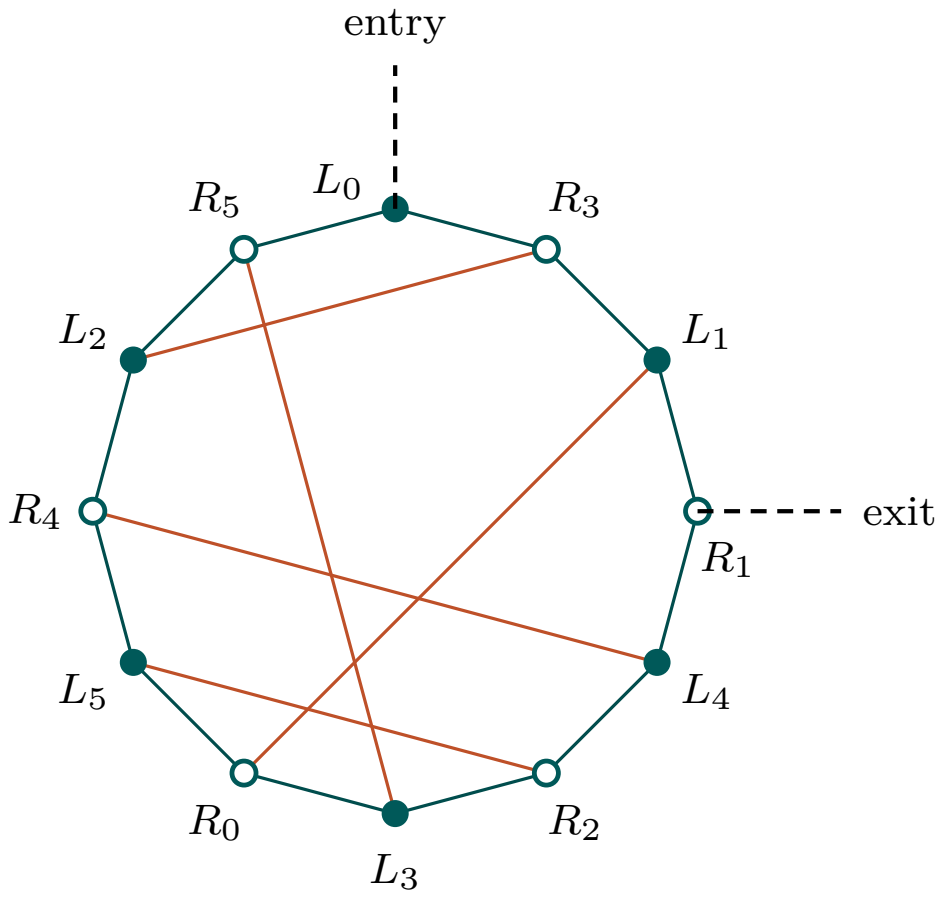
\begin{figure}[t]
\centering
\begin{tikzpicture}[scale=1.0,
  lv/.style={circle, fill=teal!70!black, inner sep=1.8pt},
  rv/.style={circle, draw=teal!70!black, fill=white, line width=0.9pt, inner sep=1.6pt},
  lab/.style={font=\scriptsize}]
\def\rad{2.0}
\foreach \name/\k in {L0/0,R3/1,L1/2,R1/3,L4/4,R2/5,L3/6,R0/7,L5/8,R4/9,L2/10,R5/11} {
  \coordinate (\name) at ({90-30*\k}:\rad);
}
\draw[teal!60!black, semithick] (L0) -- (R3) -- (L1) -- (R1) -- (L4) -- (R2) -- (L3) -- (R0) -- (L5) -- (R4) -- (L2) -- (R5) -- (L0);
\draw[warm, semithick] (L1) -- (R0);
\draw[warm, semithick] (L2) -- (R3);
\draw[warm, semithick] (L3) -- (R5);
\draw[warm, semithick] (L4) -- (R4);
\draw[warm, semithick] (L5) -- (R2);
\foreach \name in {L0,L1,L2,L3,L4,L5} \node[lv] at (\name) {};
\foreach \name in {R0,R1,R2,R3,R4,R5} \node[rv] at (\name) {};
\foreach \name/\k/\sub in {R3/1/{R_3},L1/2/{L_1},L4/4/{L_4},R2/5/{R_2},L3/6/{L_3},R0/7/{R_0},L5/8/{L_5},R4/9/{R_4},L2/10/{L_2},R5/11/{R_5}} {
  \node[lab] at ({90-30*\k}:{\rad+0.38}) {$\sub$};
}
\node[lab] at ($(L0)+(-0.38,0.18)$) {$L_0$};
\node[lab] at ($(R1)+(0.2,-0.32)$) {$R_1$};
\draw[densely dashed, thick] (L0) -- ++(0,0.95) node[above, font=\scriptsize] {entry};
\draw[densely dashed, thick] (R1) -- ++(0.95,0) node[right, font=\scriptsize] {exit};
\end{tikzpicture}
\caption{The rigid gadget $D$. Filled vertices are $L_0,\dots,L_5$ and open vertices are $R_0,\dots,R_5$. The outer cycle is the Hamiltonian cycle $L_0R_3L_1R_1L_4R_2L_3R_0L_5R_4L_2R_5L_0$, and the five chords complete the neighbourhoods listed in the text. Only the entry $L_0$ and the exit $R_1$ have degree two. Color refinement separates all twelve vertices, so $D$ has no nontrivial automorphism, and a chain of copies of $D$ therefore records a direction.}
\label{fig:gadget}
\end{figure}

The encoding turns a structure $X$ into a graph $G(X)$ in four steps, each of which keeps the automorphism group and the local comparisons intact. Firstly, every atom receives a binary key, chosen so that group actions and local shifts respect common prefixes of keys. Secondly, the structure becomes a colored graph of degrees two and three, with a cycle of ports for each atom and a binary prefix tree for each list of related atoms. Thirdly, every vertex is replaced by a small gadget, which produces a cubic bipartite graph whose edges still carry labels and directions. Finally, labels and directions are replaced by chains of copies of a rigid gadget $D$ (Figure~\ref{fig:gadget}), which leaves an uncolored cubic graph.

\begin{theorem}\label{thm:cubic}
On ordered pairs of connected bridgeless bipartite cubic graphs, the comparison of Section~\ref{sec:transfer} produces yes and no instances of isomorphism that no sentence of $\logic$ distinguishes. In each pair, both graphs have isomorphic automorphism groups, which are finite $2$-groups. The same holds for nonisomorphism.
\end{theorem}

\phead{The three inputs.} Use the binary presentation of Section~\ref{sec:inputs} over $R=\Z/2^{8a}\Z$, with a mark on the element $t=0$ of $T_p$. In $B^+$ and $B^-$ the charge at $o$ is $2^{4a}(t+\delta_i)$ and all other charges are zero, where all $\delta_i$ vanish except $\delta_p=1$ in $B^-$. The two inputs are not isomorphic. Indeed, the local constraints force any isomorphism to have the same coordinate form as an automorphism, with the vertex equation now comparing source and target charges. Summing that equation over grid $p$ for an isomorphism from $B^+$ to $B^-$ forces $2^{4a}(\tau_p+1)=0$ in $R$, contrary to $\tau_p=0$, which the mark enforces. For an automorphism of either input the same argument gives $2^{4a}\tau_i=0$ for all $i$. Thus both inputs have the group $N=H_0\cap\pi^{-1}(2^{4a}U)$, where $H_0$ is the marked uncharged group. The translation coordinates, face offsets and cycle coordinates each have power-of-two parameter counts, so $|N|$ is a power of two.

\phead{Coordinate keys.} Give each atom in each preorder block a distinct binary key, of a positive length fixed for that block. Write each ring coordinate in $8a$ bits, least significant bit first. Order the coordinates of an edge state by sheet, face coordinates and, finally, scalar. For a configuration, use the sheet, the shared face coordinates in a fixed order, and the vector of incident scalars in a fixed order, keeping all scalar coordinates, including the one determined by the vertex equation. Use the ring keys on the smaller blocks, $(t,u)$ in that order on a pair block, and concatenation on blocks of relation tuples. A singleton block may use a single fixed bit. The bits are external coordinates used only to build a graph.

Each relevant group action preserves the length of the common prefix of any two keys in a block, and so does each local shift on a whole block whenever it is defined there. Indeed, each ring coordinate is translated by a quantity depending only on the previous coordinates and the fixed parameters of the map, and for fixed previous coordinates, agreement of the next $j$ bits is congruence modulo $2^j$, which translation preserves and reflects. This applies to the affine shift $d^0+td^1$, and also on the subset of keys satisfying a vertex equation. A shift defined on the union of the atom supports of a block is a bijection onto its counterpart, with the reverse shift as inverse. Each such union has bounded size, although the block itself can grow with $L$; for instance every configuration in a vertex block uses the same vertex star, and a tuple block uses the fixed union for its argument blocks.

Coordinates are written least significant bit first for this reason. Translating a number modulo $2^{8a}$ changes its low bits in a way that depends only on the low bits, so two keys that agree in their first $j$ bits still agree after translation. The binary prefix trees below therefore move as wholes under every symmetry we use.

\phead{A colored graph of degrees two and three.} For each original atom $x$, make a cycle with one vertex, called a port, for each triple $(S,\text{direction},J)$, where $S$ is a binary relation, the direction is outgoing or incoming, and $J$ is a target preorder block. Take both directions even for symmetric relations. Use a common cyclic order of these triples and orient the cycle accordingly. Color a port by its triple and the block of $x$. There are at least three ports for the instances in use. Include the preorder, and represent unary relations by diagonal pairs.

At an outgoing port, take the keys of all $y\in J$ with $S(x,y)$; at an incoming port, use $S(y,x)$. For a nonempty list, attach the root of its binary prefix tree to the port by one edge. The tree has one vertex for each occurring prefix, including the empty prefix. Keep unary branches, leave the two children unordered, and direct tree edges away from the port. Use separate colors for internal tree vertices and for leaves, distinct from the port colors. For each pair with $S(x,y)$, join its outgoing leaf at $x$ to its incoming leaf at $y$ by a directed edge, in that order. Call the resulting graph $\mathcal{C}$.

This is a simple graph, even for a diagonal pair, because the two leaves belong to distinct ports. The preorder makes it connected. Its vertex degrees in the underlying graph are two and three. At every vertex of degree three, distinguish one incident edge: the edge to the tree root at a port, and the parent edge at a branching tree vertex. These designations are invariant. The action on keys lifts uniquely: map each prefix to the prefix of the same length of any image leaf below it. Conversely, the port cycles recover the atoms and the leaf joins recover all relations. A map on atoms fixes the images of the leaves, since a relation, a direction, an owner and an opposite owner specify a unique leaf when it exists, and each internal vertex is then determined in its tree by its depth and its descendant leaves. Hence the construction preserves the full automorphism group and reflects isomorphism.

\phead{A directed edge-labelled cubic graph.} Replace each vertex $v$ of $\mathcal{C}$ by two vertices $V_v^+,V_v^-$ joined by a directed edge $V_v^+\to V_v^-$ labelled by the color of $v$. If $v$ has degree three, add two more vertices $W_v^+,W_v^-$ and the two directed edges $V_v^\pm\to W_v^\pm$ of a fresh type. Give the vertices the bipartition
\[
\{V_v^+,W_v^-:v\in\mathcal{C}\}\qquad\text{and}\qquad\{V_v^-,W_v^+:v\in\mathcal{C}\},
\]
omitting absent vertices. An incident edge of $\mathcal{C}$ uses the $V$ pair at a vertex of degree two, and also at a vertex of degree three where it is the distinguished edge; in all other cases it uses the $W$ pair. Replace each directed edge of $\mathcal{C}$ by two directed links of a third type between the designated pairs, crossing the bipartition and keeping the direction of the old edge.

The underlying graph is simple, connected, bipartite and cubic. The two links of an old edge, together with the paths between their endpoints inside the two vertex gadgets, form a cycle, and every internal edge lies on at least one such cycle; hence there are no bridges. The labelled edges recover the owners and signs, and the edges of the second type recover the $W$ vertices with their signs. The links then recover $\mathcal{C}$. Conversely, the lifted maps preserve all designated incidences, so they extend uniquely to this graph.

\phead{Removing labels and orientations.} Use the bipartite graph $D$ with parts $L_0,\dots,L_5$ and $R_0,\dots,R_5$ given by the following neighbourhoods:
\begin{center}
\small
\begin{tabular}{@{}c|cccccc@{}}
$i$ & $0$ & $1$ & $2$ & $3$ & $4$ & $5$\\
\hline
neighbours of $L_i$ & $R_3,R_5$ & $R_0,R_1,R_3$ & $R_3,R_4,R_5$ & $R_0,R_2,R_5$ & $R_1,R_2,R_4$ & $R_0,R_2,R_4$
\end{tabular}
\end{center}
Only the entry $L_0$ and the exit $R_1$ have degree two. The cycle
\[
L_0R_3L_1R_1L_4R_2L_3R_0L_5R_4L_2R_5L_0
\]
shows that $D$ is connected and bridgeless. For a short rigidity check, start with all vertices of one color and repeatedly replace each color by the pair consisting of the old color and the multiset of neighbouring colors. The successive numbers of classes are $2,3,6,11,12$. After three rounds the nonsingleton classes are
\[
\{L_0,R_1\},\qquad\{L_1,R_3\},\qquad\{L_3,R_0,R_2,R_4\},\qquad\{L_4,R_5\}.
\]
Only $\{L_0,R_1\}$ survives round four, and its two neighbourhoods separate in round five. Thus $D$ has no nonidentity automorphism, even when its parts and ports are unmarked.

Assign distinct consecutive integers $k\ge12$ to the edge labels. Replace a directed edge from $a$ to $b$ with label $k$ by $k$ disjoint copies of $D$ in series: join $a$ to the first entry, each exit to the next entry, and the last exit to $b$, all by undirected edges. The terminals of each copy lie in opposite parts, so the old bipartition extends. Each joining edge lies on a cycle obtained from an old cycle, and the edges inside the copies already lie on cycles. The result is therefore cubic, simple, connected and bridgeless.

Exactly the new vertices lie on cycles of length at most $12$. A simple cycle through an old vertex must traverse an entire chain, and hence at least $k+1$ joining edges. The subgraph induced by the new vertices has the chains as its connected components, and their internal bridges separate the individual copies of $D$. Rigidity recovers the entry and the exit, so the direction and the label are recovered uniquely. This proves both that the final graph $G(X)$ recovers the input $X$ up to isomorphism, and that the automorphisms of $X$ extend uniquely to $G(X)$ and exhaust its automorphisms. The sizes are polynomial: for $n$ original atoms there are $O(n^2)$ ports, at most $O(n^2)$ keys across all the attached lists, and $O(n^2)$ possible labels. Since the keys have length $O(1+a)$, the final size is $O(n^4(1+a))$, and its logarithm is still $O(a)$.

\phead{Local comparison on the new vertices.} The local shifts of Section~\ref{sec:shifts} must now act on graph vertices. Each new vertex is assigned the support of the few original blocks from which it was built, and a shift on those blocks moves it as a whole.

For a port, or any vertex in its tree, use as support the union of the supports of the entire owner block and the entire target block. This includes the information that determines the degree and the distinguished incidence. For the $V$ and $W$ vertices, use the support of their old vertex, and for each vertex of a chain, use the union of the supports of the two old endpoints. Thus at most four original blocks are involved. These supports have bounded size, are constant under $N$, and support the vertices under $K$.

A common shift on the indicated blocks maps the port data and all occurring prefixes, since it bijects the blocks and preserves and reflects the relations there. It respects the cyclic order, the joins, the degrees and the designated edges, and it carries signs and chain positions literally. The resulting map depends only on the stated support and preserves and reflects equality and adjacency whenever both vertices are covered; the reverse shift gives its inverse on the corresponding data. The equivariance and translation identities of the original atom comparison follow on prefixes from the corresponding identities on leaves, and then on all other vertices by construction. For the equality of sizes, partition the vertices of the graph by their construction roles and the ordered list of original blocks used above; each part is bijected with its counterpart by any shift on those blocks. No single shift needs to cover the entire graph.

\begin{proof}[Proof of Theorem~\ref{thm:cubic}]
Write $G^+=G(B^+)$ and $G^-=G(B^-)$, and compare the ordered pairs $(G^+,G^+)$ and $(G^+,G^-)$. By recovery, the first is a yes instance and the second a no instance. Use two copies of the marked uncharged structure for the auxiliary action. The component predicates exclude exchanges, so the groups are exactly $H_0^2$ on the auxiliary input and $N^2$ on either actual input. All shifts and supports are taken componentwise. In particular one may use independently chosen shifts on the first component, even though that component is $G^+$ in both instances.

The projected estimate still holds for an arbitrary subgroup $J\le H_0^2$. Put $P=(\pi\times\pi)J$. If $\log_2[U^2:P+2^{4a}U^2]=O(a)$, then $\log_2[U^2:P]=O(a)$, by the same cyclic decomposition as before; the initial projected cost of the two marks is $8a$. Let $P_1=\{u:(u,0)\in P\}$, and define $P_2$ symmetrically. Each has binary log index $O(a)$ in $U$, via the inclusion into $U^2/P$. To apply the commutator argument to the first copy, take a homomorphism on $K^2$ that vanishes on $J\cap K^2$, and restrict it to the first factor $K$. Lift vectors of $P_1$ to elements of $J$ whose second projection is exactly zero. Their second components lie in $\ker\pi$, which is abelian: with zero sheet translation all form values vanish, and the face and scalar offsets compose additively. Hence every first and iterated commutator used in the argument has trivial second component, and the estimates of Lemma~\ref{lem:commutator} apply to this restriction of the homomorphism and, by symmetry, to its restriction to the second factor. No commutativity assumption on $N$ is used. The argument of Proposition~\ref{prop:support} now gives the required bounded supports for $\Kbig^2$, with no independence assumption on $J$. Thus the marked comparison, including the witness and history arguments, applies to the two pairs of graphs in both directions.

By the bounded-valence isomorphism algorithm~\cite{Luks82}, the query and its complement are decidable in polynomial time. All restrictions on the graphs used above can also be checked in polynomial time, so either query can be made total by rejecting malformed inputs.
\end{proof}

\subsection{Removing the component predicates}\label{sec:nocomponents}

We now drop the component predicates and work with explicit permutation graphs as certificates. Removing the predicates introduces genuine new automorphisms on the yes instance, namely those that interchange the two components. We first bound their possible effect on a computation, and then show that they never occur in a successful witness set.

Two things could go wrong. The new automorphisms enlarge the actual group by a factor of two on the yes instance, so a choice set may now be an orbit of the larger group without being an orbit of $M=N^2$, and fixing a choice could cost a bit of projected index. The estimate~$(*)$ below shows that the total loss along a run is at most one bit. A witness could also be an automorphism that exchanges the components. The second part of the proof shows that no witness in a successful run does this, because witnesses are fixed by local shifts that act on one component only.

\begin{theorem}\label{thm:uncolored}
On uncolored simple graphs with exactly two connected components, both bridgeless, bipartite and cubic, the query the two components are isomorphic is not definable in bounded full-input $\CPT$ with explicit witnessed symmetric choice and uniform field rank, even with failure tests and with the matrix operations of Proposition~\ref{prop:basis} within its precision bound. Here the logic has no semantic orbit test. The same holds for the complement on this class. Equivalently, even on this class one cannot test whether some automorphism interchanges the components.
\end{theorem}

\begin{proof}
Use the graphs of Theorem~\ref{thm:cubic} and put
\[
Y_==G^+\sqcup G^+,\qquad Y_{\neq}=G^+\sqcup G^-.
\]
Use $H_0^2$ for the auxiliary action, ignoring any exchanges on the auxiliary input. Write $M=N^2$, and let $\theta:H_0^2\to(U/2^{4a}U)^2$ be the projection modulo $2^{4a}$ in both copies. Thus $\ker\theta=M$. On each actual input $Y$, the subgroup preserving both components is $M$, normal of index at most two, and the index is two exactly on $Y_=$. The atom and set comparisons with the auxiliary objects still apply to $M$, since deleting relations preserves all their local identities, and the estimate for arbitrary subgroups of $H_0^2$ is unchanged.

\textbf{A bounded loss along a whole run.} Use a successful call on either actual input $Y$ as the source of the comparison, and follow the matched runs as in the proof of Proposition~\ref{prop:transfer}. Let $J_i\le H_0^2$ fix the auxiliary parameters and states through stage $i$, and let $A_i\le\mathrm{Aut}(Y)$ fix the corresponding actual parameters and states. Put
\[
M_i=A_i\cap M=J_i\cap M,\qquad e_i=[A_i:M_i].
\]
The middle equality follows from the preservation of $M$-stabilizers, for each parameter and state separately. The $e_i$ are the orders of the images in the group permuting the two components, so $e_i\in\{1,2\}$ and $e_{i+1}\le e_i$. We claim
\begin{equation}\label{eq:star}
[\theta J_i:\theta J_{i+1}]\le e_i/e_{i+1}.\tag{$*$}
\end{equation}
Let $D$ and $\widetilde D$ be the matched choice sets at stage $i$. For a fixed dummy choice the projection does not shrink. Otherwise $A_i$ is transitive on $\widetilde D$, by successful witnessing, so $\widetilde D$ has at most $e_i$ orbits under $M_i$. The same bound holds on $D$: representatives of $e_i+1$ distinct orbits could be matched simultaneously over the current data, and any $M_i$-identification of their images would pull back; here at most three representatives are needed. For any $c\in D$, the $M_i$-orbits on $J_ic$ correspond to the cosets of $M_i(J_i)_c$ in $J_i$, where $(J_i)_c$ is the stabilizer of $c$ in $J_i$. Hence
\[
[\theta J_i:\theta(J_i)_c]=[J_i:M_i(J_i)_c]\le e_i.
\]
This justifies applying the induction for the step to any choice, at the price of at most one extra bit of projected cost. Every actual choice at the reached prefix extends to a successful path by the path property, so all step values used in this argument exist. Write $F(c)$ for the auxiliary successor and $\widetilde F$ for the actual step. Equivariance gives $(J_i)_c\le J_{i+1}$ for the chosen $c$, which proves~\eqref{eq:star} when $e_i=2$ and $e_{i+1}=1$.

When $e_i=e_{i+1}$, the actual successors form a single $M_i$-orbit. Indeed, they form the $A_i$-orbit of the reached successor, by equivariance and transitivity; its stabilizer in $A_i$ is $A_{i+1}$; and $A_i=M_iA_{i+1}$. Fix $g\in J_i$. Keep the chosen $c$ and $F(c)$ matched, and extend the match to $gc$ and $F(gc)$. The assertion for the step, on every extension, gives two actual successors, so some $\nu\in M_i$ maps the first to the second. Pulling back under the common match gives
\[
\nu F(c)=F(gc)=gF(c).
\]
Thus $\nu^{-1}g\in J_{i+1}$ has projection $\theta g$. This proves~\eqref{eq:star} also when the step forgets the choice. Multiplying~\eqref{eq:star} along the run bounds the total projected loss by one bit. Each nested call can start this argument afresh, so the fixed syntax depth and the uniform support bounds allow the same induction and the same common support of every prefix as before.

\textbf{Why a witness cannot exchange the components.} Use the final common support to match the terminal state with each earlier stage, as in the explicit witness argument. The witness term has matched arguments of bounded projected cost by~\eqref{eq:star}, and the induction for this proper subterm makes every member of its actual value an image of a supported auxiliary object. In particular, if such a member is a permutation graph, it is fixed under the shifts in $(2^{4a}K)^2$ that vanish on some bounded edge set $T$: these shifts form a subgroup of $M$, they fix the auxiliary object by support, and the set comparison respects their action. Choose a square face in the first copy whose edges miss $T$. Shifting the constant scalar coordinate by $2^{4a}$ times its oriented boundary is nontrivial on that component and trivial on the second. Such a shift cannot commute with a permutation that interchanges the components, since conjugation would move its nonempty support to the other component, and the action on permutation graphs is conjugation. This contradiction shows that every actual witness in the successful run belongs to $M$.

Consequently every graph in a witness set transfers by the ordinary argument for a common group, and so do its fixation of the required prefix and its action on the choice set. For the converse, start with a successful auxiliary call. Its witnesses already lie in $M$, and the original proof, with no projection loss, constructs a successful actual path; the larger actual group cannot invalidate a valid list of explicit certificates. This proves both directions, by induction. The ordinary and matrix cases and the exact bound tests are unchanged. The argument did not assume that the terminal witnesses preserve the components when bounding the preceding run. Thus the two graphs give identical three-valued answers.
\end{proof}

In particular this covers the disjoint-union convention for isomorphism in~\cite[Definition~10]{LS23}, by taking both tuple parameters empty. On the single connected graphs $G^+$ and $G^-$, the comparison already rules out a complete invariant taking values in pure hereditarily finite sets, since matched pure values are identical. In particular it rules out a definable ordered canonization encoded by such values.

\section{Partial numberings on subcubic graphs}\label{sec:numberings}

A canonization algorithm can try to build an order one element at a time. It may even retain several choices when it cannot tell them apart. We ask how many distinct possibilities this can force it to retain. The product comparison in Section~\ref{sec:quant} lets us put many copies of the cubic graphs into a single connected graph.

A prefix is a list of distinct vertices specified by a unary domain and a binary order on that domain. Its type is the isomorphism type of this expansion. On a fixed graph, prefixes have the same type exactly when a graph automorphism takes one list to the other coordinatewise. A color is an invariant string, or more generally a pure hereditarily finite output. We count failure as a separate color. A canonization procedure that keeps candidates needs colors that separate prefixes of different types, at least up to a polynomial number of ties.

\subsection{Many ties in one graph}\label{sec:ties}

\begin{figure}[t]
\centering
\begin{tikzpicture}[
  sv/.style={circle, fill=teal!70!black, inner sep=1.5pt},
  av/.style={circle, fill=warm, inner sep=1.5pt},
  blk/.style={draw=teal!60!black, rounded corners=2pt, fill=soft, minimum width=0.95cm, minimum height=0.55cm, font=\scriptsize},
  br/.style={line width=1.4pt, warm},
  tr/.style={semithick, teal!60!black},
  x=1cm, y=1cm]
\node[sv] (t2) at (0,1.5) {}; \node[sv] (t1) at (0,0.75) {};
\node[sv, label={[font=\scriptsize]right:root}] (r) at (0,0) {};
\draw[tr] (t2) -- (t1) -- (r);
\node[font=\scriptsize, right] at (0.1,1.5) {free end of the tail};
\node[av] (sa) at (-1.6,-0.8) {}; \node[sv] (a) at (-3.2,-1.6) {};
\node[av] (sb) at (1.6,-0.8) {}; \node[sv] (b) at (3.2,-1.6) {};
\draw[tr] (r) -- (sa) -- (a); \draw[tr] (r) -- (sb) -- (b);
\node[blk] (Ba) at (-3.2,-0.35) {$G^+$}; \draw[br] (sa) -- (Ba);
\node[blk] (Bb) at (3.2,-0.35) {$G^-$}; \draw[br] (sb) -- (Bb);
\node[av] (a1) at (-4.2,-3.0) {}; \node[av] (a2) at (-2.2,-3.0) {};
\node[av] (b1) at (2.2,-3.0) {}; \node[av] (b2) at (4.2,-3.0) {};
\draw[tr] (a) -- (a1); \draw[tr] (a) -- (a2); \draw[tr] (b) -- (b1); \draw[tr] (b) -- (b2);
\node[blk] (Ba1) at (-4.2,-4.1) {$G^+$}; \draw[br] (a1) -- (Ba1);
\node[blk] (Ba2) at (-2.2,-4.1) {$G^-$}; \draw[br] (a2) -- (Ba2);
\node[blk] (Bb1) at (2.2,-4.1) {$G^+$}; \draw[br] (b1) -- (Bb1);
\node[blk] (Bb2) at (4.2,-4.1) {$G^-$}; \draw[br] (b2) -- (Bb2);
\draw[densely dashed, gray!70!black, {Stealth[length=2mm]}-{Stealth[length=2mm]}] (-4.2,-4.5) to[bend right=30] node[below, font=\scriptsize, text=gray!70!black] {swap the two subtrees of this node} (-2.2,-4.5);
\end{tikzpicture}
\caption{The scaffold of Theorem~\ref{thm:numberings} for $M=4$ leaves. Every nonroot tree vertex carries a block, a copy of $G^+$ or $G^-$ attached by a bridge, at the subdivision vertex of its incoming edge if it is internal and at the leaf itself otherwise. Siblings carry opposite signs. In the actual graph the signs distinguish the two children of every node, so every scaffold vertex is fixed. A program cannot tell $G^+$ from $G^-$, so it sees the symmetries of the bare tree, such as the swap shown, and these permute the leaves.}
\label{fig:scaffold}
\end{figure}
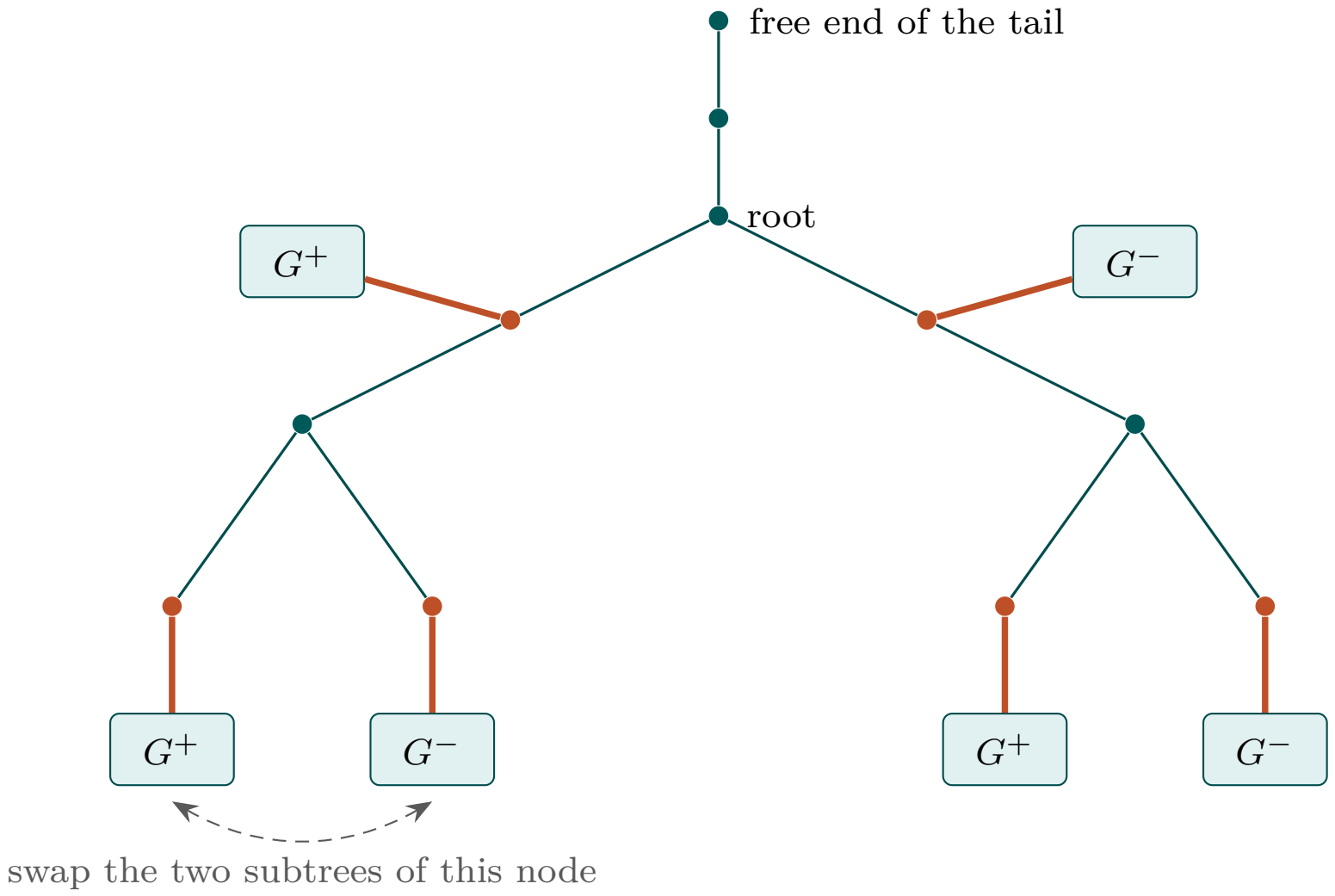

The graph behind the next theorem is a binary tree, the scaffold, in which the two children of every node are told apart only by small graphs hung on them. One child carries a copy of $G^+$ and the other a copy of $G^-$, the two graphs of Section~\ref{sec:cubic} that our logic cannot distinguish (Figure~\ref{fig:scaffold}). The actual graph is therefore rigid on the scaffold. To the logic, however, the scaffold looks like a bare binary tree, and the tree's symmetries, which exchange the children of any node, give many prefixes of leaves that the logic cannot separate.

\begin{theorem}[\hyperlink{thmI}{Theorem~I}, ambiguity on a single graph]\label{thm:numberings}
There is an absolute $C$ such that, for every sufficiently large $n$, a connected simple bipartite graph of maximum degree three on $n$ vertices has at least
\[
2^{n/(\log n)^C}
\]
inequivalent ordered prefixes of a common length, all of whose entries are individually fixed by every graph automorphism. Every fixed polynomially bounded program in $\logic$ gives the same pure color, including possible failure, on all these prefixes once $n$ is large enough for that program. For each fixed length $j\ge1$ the same graphs yield $n^{j-o(1)}$ tied prefixes of length $j$.
\end{theorem}

\begin{proof}[Proof of Theorem~\ref{thm:numberings}]
Use the original setting and the graph conversion of Section~\ref{sec:cubic}. It supplies two nonisomorphic, equal-size, connected bridgeless bipartite cubic graphs $G^+,G^-$, an auxiliary graph, and lifts of the groups and local maps. Each graph vertex uses at most four original blocks and hence has bounded indicated support. Choose the same fixed edge in all three graphs. For example, use the link from the positive vertex of a port to the first entry of its color chain, for the port of the first singleton ring label targeting its own block in the preorder relation. The owner, the port data and both link ends are fixed by the groups and carried literally by every local shift. Replace this edge by a path of length three, distinguishing its first new vertex as an attachment point. This preserves bipartiteness and absence of bridges. The group lifts fix both new vertices, and suppressing the two degree-two vertices recovers the original block. Write $g=|G^+|+2=L^{O(1)}$.

\textbf{The graph.} Start with a full rooted binary tree of height $p$ and $M=2^p$ leaves. Subdivide once every edge whose child is internal. For each original nonroot tree vertex put an attachment at the new subdivision vertex on its incoming edge if it is internal, or at the leaf itself otherwise. Connect the attachment by a bridge to one block. At each sibling pair give the two incoming branches opposite signs, one $+$ and one $-$. Finally add a pendant path of positive length at the root. Call the vertices outside all blocks the scaffold.

The graph is simple, connected, subcubic and bipartite. Its only degree-one vertex is the free end of the pendant path. The first degree-three vertex from that end is the root. Deleting bridges identifies exactly the nontrivial blocks and thus the scaffold and all attachments. The signs are intrinsic, by suppression and nonisomorphism of the original graphs. Starting at the root, the signs distinguish the children at every step. Hence every scaffold vertex is fixed pointwise. The full automorphism group is the product of the block groups. The same holds with any prefix of distinct scaffold vertices marked and ordered.

\textbf{The comparison.} As a bare rooted tree with the indicated subdivision pattern and tail, the scaffold admits arbitrary exchanges of the two children at each branch point. Let $\Gamma$ denote this tree group. Transport any prefix along such an exchange and relabel the graph back so the prefix is in its original place. This permutes which signs sit at the attachment sites. Both sign assignments still have opposite signs at each branch. They compare to the very same auxiliary graph with the same prefix, using the product of marked reference groups acting inside the blocks. Extra symmetries of the auxiliary graph are immaterial. The comparison requires only this subgroup normalizing the witness group.

For each sufficiently large target size $n$, take $a=3\lceil\log\lceil\log n\rceil\rceil$ and $L=2^a$. Choose the largest power of two $M\le n/(2g+4)$. The tree with its subdivisions has $3M-3$ vertices, and there are $2M-2$ attached blocks. Use the remaining vertices for the tail. Thus $M\ge n/(\log n)^{C_0}$ for an absolute constant $C_0$ and all sufficiently large $n$. For fixed polynomial resources, $h_*=O_E(\log n)=o(\sqrt L)$, so Proposition~\ref{prop:criterion} applies as in Corollary~\ref{cor:memory}. All prefixes in any one $\Gamma$-orbit have equal pure outputs. The thresholds may depend on the program, while the graphs and prefix orbits do not.

\textbf{Counting the tied prefixes.} List leaves by binary addresses in bit-reversal order, meaning the low bit of the list index selects the first branch. For the first $j\le M$ leaves the number of their occupied ancestors at depth $i<p$ is $\min(2^i,j)$. A tree automorphism fixing this ordered prefix must keep the two children in place at each occupied ancestor. It has all choices at the other nodes. Orbit--stabilizer gives exactly
\[
2^{\sum_{i=0}^{p-1}\min(2^i,j)}
\]
members of this prefix orbit. They are pairwise inequivalent on the actual graph. For $j=M/2$ this is $2^{M-1}$. For each fixed $j$ it is at least $(M/(2j))^j=n^{j-o(1)}$. Increasing the absolute constant in the theorem absorbs rounding.
\end{proof}

The choice of parameters keeps the blocks small. With $a$ of order $\log\log n$, each copy of $G^\pm$ has only polylogarithmic size, so the tree can have $M=n/\mathrm{polylog}(n)$ leaves. Proposition~\ref{prop:criterion} still applies, because a program with polynomial resources has supports of width $O(\log n)$, which is small compared with $\sqrt L$.

\begin{corollary}[Order lists]\label{cor:orderlists}
On the same unpointed graphs any nonempty explicit family of total orders of the scaffold returned by a fixed program under these bounds must contain at least $2^{M-1}$ distinct orders. In particular, no such program can always return a nonempty polynomial-size list.
\end{corollary}

\begin{proof}
The transport is the identity on every hereditarily finite object built solely from scaffold vertices. The comparison with a relabeled sign assignment therefore forces the returned family to be invariant under $\Gamma$. The action on total orders is free, since a finite linear order has trivial automorphism group. The group has order $2^{M-1}$.
\end{proof}

\phead{Input versus output.} The corollary concerns explicit order lists computed on the unpointed input. If a full order is supplied as an input relation, the program can read the ordered adjacency matrix. The prefix bound makes no assertion of ties at full length.

\phead{How an ordinary polynomial-time algorithm distinguishes the leaves.} Recover the rooted scaffold by the bridge test. Construct the two reference blocks for $L$ computed from $n$, and compare each attached block with them by bounded-degree isomorphism~\cite{Luks82}, after suppressing the two subdivision vertices. Label a leaf by the sequence of signs on its path from the root. This is its full binary address. For a prefix of leaves output the corresponding list of addresses. The construction is polynomial since $L$ is polylogarithmic in $n$, and extends to a total invariant by returning a default if the structural checks or the sign tests fail. Thus the same examples admit an explicit polynomial-time color separating every leaf prefix in the displayed orbits.

\subsection{What a successful color would imply}\label{sec:successfulcolor}

The previous subsection shows that colors defined in our logic can have enormous ambiguity. This subsection asks what small ambiguity would buy for colors computed in polynomial time by any means. Bounded ambiguity at one fixed length already gives an isomorphism test (Proposition~\ref{prop:fixedlength}), and polynomial ambiguity at all lengths is equivalent to canonization (Proposition~\ref{prop:alllengths}).

For comparison, the following simple amplification works for unrestricted polynomial-time colors. A tuple type means an orbit under automorphisms of the underlying unpointed structure. A color has ambiguity $K(N)$ on a specified class of tuples if at most $K(N)$ types on one $N$-element input can have the same color.

\begin{proposition}[A fixed-length test]\label{prop:fixedlength}
Suppose isomorphism-invariant polynomial-time colors have ambiguity at most $N^c$ on length-$j$ tuples of distinct, individually fixed elements, with $j>c$ constant. It suffices to assume this on the tagged structures described below. Then graph isomorphism is decidable in polynomial time. For $j\le c$ even the constant color meets that ambiguity bound.
\end{proposition}

\begin{proof}
For graphs $X,Y$ on $n$ vertices choose an integer $u$ with $u(j-c)>c$, and take $M=n^u$. Build $j$ distinguished parts. In each put $M$ markers without individual labels. Give each marker an ordered list of $\lceil\log M\rceil$ slots containing disjoint copies of $X$ or $Y$ according to its own distinct binary word. The vocabulary records the parts, ownership, slot order and graph edges. No predicate names a bit value. The size is $N=O(jMn\log M)$.

If $X\cong Y$, all tuples selecting one marker from each part in order are isomorphic. Their colors agree by invariance, which is required also on tuples outside the ambiguity promise. If $X\not\cong Y$, the slots distinguish the markers individually. All $M^j$ tuples give distinct types, and $M^j>N^c$ for large $n$. Their colors cannot all agree. Enumerating them is polynomial, and small inputs can be handled directly. For $j\le c$ the total number of tuples is already at most $N^c$.
\end{proof}

\phead{Implication for the search for a logic.} Theorem~\ref{thm:numberings} excludes every fixed color in the full-input model at this threshold, even on the graph family above. The positive proposition uses general tagged structures and yields an isomorphism test. It does not supply a canonization algorithm from fixed-length colors alone.

\begin{proposition}[Colors for all lengths]\label{prop:alllengths}
Polynomial-time canonization on finite relational structures is equivalent to the existence, for every fixed vocabulary, of a polynomial-time invariant string color for prefixes of every length with polynomial ambiguity on each underlying structure.
\end{proposition}

\begin{proof}
A canonizer for the expanded structure gives ambiguity one. Conversely, first compare two prefixes $u,v$ of the same length on the same structure $X$. Take $r$ disjoint copies of $X$ with tags fixed in a linear order and each element linked to its tag. This uses a fixed expanded vocabulary. Concatenate a choice of $u$ or $v$ in each copy, in tag order. If the types agree, all $2^r$ masks give one type. Otherwise all have distinct types, since the copies can move only internally. Choose $r=O(\log(|X|+2))$ large enough that $2^r$ exceeds the polynomial ambiguity bound on the $r(|X|+1)$-element expansion. Constancy of the colors over all masks then decides equality of types in polynomial time.

Starting with the empty prefix, extend every surviving prefix by every unused element. Keep the children of globally least color, retaining one representative of each type by the comparison just proved. At every step there are only polynomially many surviving types. The set of these types is invariant under presentation, because two representatives of the same type have the same extension types. At full length output the least ordered encoding among the survivors. The result belongs to the input isomorphism class and is canonical.
\end{proof}

This distinguishes a sufficient all-length condition from the fixed-length isomorphism test of Proposition~\ref{prop:fixedlength}. The obstruction in Theorem~\ref{thm:numberings} applies to colors defined by the logic. The polynomial-time algorithm for leaf addresses shows why the same example cannot exclude unrestricted polynomial-time colors.

There is also a concrete reason to examine changes of the structure on which a witness is checked. The full input fixes every scaffold vertex. On the interpreted rooted scaffold the entire group $\Gamma$ acts. The transfer proof used the equality of the actual group with the product inside the attached blocks. Allowing a witness to ignore the attachment information removes exactly that premise. Whether a uniform, sound use of such changes can capture all of P remains open.

\section{Rank and witnessed choice are incomparable}\label{sec:incomparable}

The constructions above also separate the two operators from each other. All containments in this section concern Boolean queries on finite relational structures, with the bounded full-input semantics and the uniform field rank of Section~\ref{sec:logic}. Each direction uses one of the earlier constructions. Witnessed choice defeats rank on the reduct query of Section~\ref{sec:reducts}, where a single call reads off a charge that no choiceless program sees. Rank defeats witnessed choice on the binary construction of Appendix~\ref{app:A}, where the separating query is solvability of a linear system over $\F_2$, which rank decides directly.

\begin{theorem}[\hyperlink{thmD}{Theorem~D}]\label{thm:incomparable}
Neither $\CPT{+}\Rank$ nor $\CPT{+}\WSC$ contains the other. Each strictly extends $\CPT$, and each is strictly contained in $\logic$. The logic $\logic$ is strictly weaker than polynomial time.
\end{theorem}

\begin{proof}
\textbf{Witnessed choice is not contained in rank.} On the vocabulary without $P$ in Theorem~\ref{thm:reduct}, consider the single-call sentence $\psi$. If a choice-free rank expression defined the same query, then exactly that expression would define its pullback along the deletion of $P$: an induction on expressions shows that a relation the expression does not mention changes no argument, domain, entry or numerical bound of a choice-free evaluation. This contradicts Theorem~\ref{thm:reduct}. The same reasoning excludes the stronger choice-free matrix tests within the precision bound.

\textbf{Rank is not contained in witnessed choice.} Use Appendix~\ref{app:A} with $d=3$. The test there is solvability of a linear system over $\F_2$ in a fixed vocabulary. Its rows and columns are obtained by comprehension on the marked classes and their incident states; a class is the set of all atoms tied with a given atom under the preorder, so it can serve directly as a hereditarily finite index. Consistency is tested by comparing the ranks of the coefficient matrix and the augmented matrix, so $\CPT{+}\Rank$ defines the query. Theorem~\ref{thm:appA} excludes every polynomially bounded full-input witnessed-choice sentence without rank.

\textbf{The remaining claims.} The inclusions follow from the syntax. For polynomial-time evaluation with both operators, represent each finite set by its membership graph, use the bounded single-path evaluator of~\cite{LS23} at a choice call, and compute the polynomially many entries and the rank by ordinary field elimination at a rank call. The fixed syntax depth preserves a polynomial time bound. Theorem~\ref{thm:main} gives the last strict inequality.
\end{proof}

The witnessed choice convention matters for the next statement too. An orbit test asks directly whether some automorphism maps one atom to another. Our lower bound tolerates this test on the structures of Theorem~A, but on graphs whose two components may be exchanged it decides isomorphism of the components at once.

\begin{corollary}\label{cor:orbit}
Adding an exact test for whether two atoms lie in the same orbit strictly increases the power of $\logic$, even when the test is available only on graphs of maximum degree three. The resulting logic still misses a polynomial-time query.
\end{corollary}

\begin{proof}
On the uncolored graphs of Theorem~\ref{thm:uncolored}, test whether some two vertices in different connected components lie in the same orbit. An isomorphism between the components extends to an automorphism swapping them, using its inverse on the other component; conversely, such a pair of vertices certifies an isomorphism. The conditions on the graphs and their components can be checked in ordinary $\CPT$, using reachability, bipartiteness by the parity of walks, and connectivity after each edge deletion. On graphs of bounded degree the orbit test runs in polynomial time, by individualizing one vertex in each of two copies and testing isomorphism of colored graphs of bounded degree~\cite{Luks82}. The lower bound for the combined logic with the semantic orbit predicate on the original structures follows from Proposition~\ref{prop:transfer}.
\end{proof}

Checking witnesses on the reduct to the symbols of each call also gives a strict extension, even if both languages include uniform rank; this follows directly from Theorem~\ref{thm:reduct}. We do not claim a separation of that reduct language from polynomial time.

\appendix
\sloppy
\section{A size bound for witnessed choice without rank}\label{app:A}

This appendix changes the construction and the resource bound. It uses binary scalars, bounded preorder classes and no matrix operators, and its conclusion does not depend on the precision hierarchy of Section~\ref{sec:precision}. Instead of cyclic rings of growing exponent, it uses a nilpotent group whose iterated commutators reach the scalar coordinate.

The overall plan is the same as for Theorem~A, but the trade-off is different. In the ring construction, every face at which an annihilating homomorphism is $2$-adically large costs about $a/2$ bits of projected index, so an object of cost $O(a)$ has only $O(1)$ such faces. With binary coordinates such a face costs a single bit, so an object of cost $h$ can have about $h$ exceptional faces per grid, and its support has about $Lh$ edges per grid. The comparison survives as long as this is a small fraction of the $L^{d-1}$ edges that a grid in dimension $d$ can lose while keeping a large component. With $n=\Theta_d(L^{2d})$ atoms, a cost of $h\approx\log B$ is therefore affordable up to $\log B\approx L^{d-2}=n^{1/2-1/d}$, which is the exponent in Theorem~G.

\begin{theorem}[\hyperlink{thmG}{Theorem~G}]\label{thm:appA}
For each fixed $d\ge3$ there are deterministic, polynomial-time constructible pairs of structures of size $n$, with bounded preorder classes and elementary abelian automorphism groups, that give opposite answers to a binary linear consistency test, with the following property. Fix the syntax of a full-input witnessed-choice sentence without matrix operators, and allow arbitrary finite iteration clocks common to inputs of equal size. For some $c>0$, the two evaluations agree on all sufficiently large pairs whenever every iteration state, including every witnessed-choice state, has hereditary size at most $2^{cn^{1/2-1/d}}$. The same bound holds for isomorphism of ordered pairs of connected bridgeless bipartite cubic graphs.
\end{theorem}

\phead{Construction.} Use the marked inputs $B^+,B^-$ and the auxiliary $A$ of the cubic comparison, but replace the box by $[L]^d$, with $F=\binom d2(L-1)^2L^{d-2}$ square faces, and change the slot groups as follows. All sheet and scalar values in this appendix are binary, and the reference charges vanish. On $B^+$ take the charge $t\,\one_o$ in every grid, and on $B^-$ change it to $(t+1)\one_o$ in grid $p$ only. Keep the mark at $T_p(0)$. Both scales of cycle shifts are now the whole binary cycle group. Put $m=8F$. On each side use $8m$ grids indexed by $i=(b,\alpha)$ with $0\le b<8$ and $\alpha\in\Z/m\Z$, and write $U_1,\dots,U_8$ for the eight blocks of opposite-side sheet translations. Number the faces by $0\le f<F$. The slots $s=(i,f)$ on each side correspond bijectively to pairs
\[
x=bF+f,\qquad y=\alpha+x\pmod m,
\]
and within each grid these pairs form a matching.

Section~\ref{sec:inputs} coupled the grids through products of two face coordinates, so that a single commutator reached the scalar. Here the coupling goes through the group $G$ below, in which a fourfold commutator is needed to reach the scalar coordinate. Put $S=\F_2[X,Y,Z]/(X^2,Y^2,Z^2)$ and $\omega=XYZ$. Use the group $G=S^+\rtimes\F_2^3$ with multiplication
\[
(r,b)(r',b')=(r+A_br',\,b+b'),\qquad A_b=(1+b_1X)(1+b_2Y)(1+b_3Z).
\]
Indeed $A_bA_{b'}=A_{b+b'}$. Put $C=\langle(\omega,0)\rangle$ and $\bar G=G/C$. The constant coefficient of $r$ and the entries of $b$ are additive bits on both groups. Commuting a row $r$ with an element $(r',b)$ multiplies $r$ by $A_b-1$, so three successive commutators with elements whose $b$ parts are the three unit vectors carry the constant coefficient of a row to its coefficient at $\omega=XYZ$. This is how a fourfold commutator reaches the scalar.

A slot block consists of triples $(t,P,Q)$ with $P,Q\in\bar G$, projecting to the sheet block $T_i$. It includes one directed relation for each right multiplication in $\bar G^2$ within a sheet, reused across blocks. Commuting with all these maps forces a left translation on each sheet. Its additive bits are prescribed by the table
\begin{center}
\small
\begin{tabular}{@{}c|cccc@{}}
 & $r_\varnothing$ & $b_1$ & $b_2$ & $b_3$\\
\hline
$P$ & $a_s+t\,U_1[x]$ & $U_2[x]$ & $U_3[y]$ & $U_4[y]$\\
$Q$ & $U_5[x]$ & $U_6[x]$ & $U_7[y]$ & $U_8[y]$
\end{tabular}
\end{center}
Seven of these entries are enforced by projecting the corresponding bits to the opposite bit blocks. For the first entry, relate elements on different sheets to the opposite bit given by the sum of those entries. This forces exactly the indicated difference and leaves $a_s$ free. Ternary relations are encoded by tuple blocks.

For an edge with $k$ incident faces, use states $(t,w)$, where $w$ lies in $G^{2k}$ modulo the subgroup of $C^{2k}$ whose bits sum to zero. The coordinates of a state are its incident slot projections and a scalar $z(w)$, the sum of the top coefficients. Put $Z_1(w,w')=z(w^{-1}w')$ on a common sheet in the same block. Every action on an edge is left multiplication by a lift of the projected translations: after choosing a lift, the remaining change is a central bit per state, which the relative test forces to be constant. Keep the usual vertex configurations, agreeing on slot projections at the two edges of each face, together with their parity condition. In the vertex sum the cross terms coming from $(A_b-1)r'$ cancel in pairs. Hence the lifted scalars satisfy exactly the original divergence equation. All projections and incidences are included. There are $\Theta_d(F^2)$ atoms, in ordered blocks of bounded size.

As before, each actual automorphism group is $N=\ker\pi$ under the common coordinate description. All its actions are pure row translations, so it is elementary abelian. In the auxiliary group the mark costs one dimension of projection, and since $N=\ker\pi$ we use $\pi$ itself in place of $\bar\pi$ in the history argument. Use the binary linear test~\eqref{eq:query}, restricted to states and configurations projecting to the marked bit, and read the bit $Z_1$ directly in place of the ordered ring label $\Delta$. The two answers differ: for $B^+$ take identity configurations and $\mu_w=z(w^{-1})$, while for $B^-$ testing at identity edge states contradicts the odd charge. On arbitrary inputs require a unique mark and use the same checks on incidence and the preorder as in Section~\ref{sec:inputs}. Here the role predicate $Z_1$ itself defines a total bit on all pairs of states, with zero for absence.

\phead{Cycles of individual faces.} We now show that a subgroup $J$ of small projected codimension contains the cycle of almost every individual face, in the role that Lemma~\ref{lem:commutator} played before. Let $J$ be a subgroup of the auxiliary group, and let $h=\operatorname{codim}\pi J$ in the full translation space. In any single opposite block, the vectors of $\pi J$ supported there form a subspace of codimension at most $h$. For subspaces $V,W\le\F_2^m$ of codimensions $e$ and $f$, the span of the pointwise products $v\cdot w$ contains all unit vectors except at most $2(e+f)$ of them. Indeed, any vector orthogonal to this span defines a diagonal matrix vanishing on $V\times W$, which therefore has weight at most $e+f$, and a uniform vector of the orthogonal space is nonzero with probability $1/2$ at each used position.

Take lifts in $J$ from blocks $5,6,7,8$, in this order, and form the iterated commutator $[[[g_5,g_6],g_7],g_8]$. On the side of the lifts all horizontal $b$ coordinates vanish, so on each edge or slot the group there consists of additive translations on two sheets extended by their swap, which has class at most two since the swap minus the identity has square zero. On the target side the sheets are fixed, and the first lift is a pure row translation. Commuting a row $r$ with $(r',b)$ gives $(A_b-1)r$. Thus on $Q$ the next three commutators multiply successively by $v[x]X$, $w[y]Y$ and $z[y]Z$, and only the constant coefficient $u[x]$ survives; on $P$ there is no contribution. The result is a pure constant cycle shift with face coefficients $u[x]v[x]w[y]z[y]$, where the four vectors vary independently. By the product observation, summing commutators isolates each pair outside $4h$ exceptional $x$ positions and $4h$ exceptional $y$ positions.

Repeat with blocks $1,2,3,4$. The face coefficients are now $(a_s+t\,u[x])v[x]w[y]z[y]$. Force $v$ and $w$ to vanish at the respective exceptional positions found above, so that the entire constant contribution can be removed using cycles already isolated; this costs codimension at most $5h$ for each. The product observation now isolates every linear face cycle except at most $12h$ positions in each coordinate. By the matching property, at most $32h$ faces per grid can be missing either cycle.

\phead{Size accounting.} Every functional on the pure cycle group $K$ that vanishes on $J\cap K$ has face values supported on the same exceptional faces. Represent such a functional in a single cycle coordinate by the dot product with an edge vector, after first extending it to the entire edge space; its values on face boundaries are the curls of that vector. For $D$ allowed faces, a common edge support of size $LD$ suffices in each grid. Kill the first edge direction by a gradient. If $D_0$ of the allowed faces are parallel to the transverse slices, pick a slice with at most $D_0/L$ such faces, recurse there, and extend the gradients independently of the first coordinate. By induction, starting at zero in dimension one, copying the resulting slice costs at most $LD_0$. Departures from this copy are prefix sums of the other curls and cost at most $L(D-D_0)$ more. Annihilator duality thus gives supports of size at most $32Lh$ per grid.

The cosets of local shifts are products across grids, so supports can be budgeted per grid. In Section~\ref{sec:shifts} use a bound on the maximum number of edges per grid, minimizing this maximum with a fixed external tie break, and choose the allowed maximum to be a sufficiently small fixed fraction of $L^{d-1}$, to accommodate all simultaneous unions in the fixed syntax and in the set comparison. By the coordinate-path argument, fewer than $L^{d-1}/2$ deleted edges per grid leave a component with more than half the vertices, since each edge is used with probability at most $L^{1-d}$. Central shifts preserve the new relative tests and commute with $N$. With state bound $B$, all candidate states, ranges and witnesses have hereditary size $(n+B+2)^{O(1)}$, by induction on the fixed syntax. Each descendant or range member costs $O(\log(n+B+2))$ in projected codimension, and only the fixed syntax depth adds these costs, by preservation of projections and common history supports in the two-way comparison. Each match therefore costs $O(L\log(n+B+2))$ edges per grid, which is within the budget for sufficiently small $c$, since $n=\Theta_d(L^{2d})$.

\phead{Cubic graphs.} For the cubic encoding, replace the preorder by same-block pairs and directed block-successor pairs, so that there are only linearly many true pairs. Keep only the port triples that occur at some owner in the block, using the same list for every owner, with three distinctly colored dummy ports anchoring the order. Real port colors record only the relation and the direction. The leaf joins recover the relations and hence the ordered blocks, and the anchors determine all ports. The number of ports is linear, by the bounded block size, and there are constantly many colors. For binary keys, use the sheet first, then the horizontal bits, then the row bits in increasing monomial degree, and finally the scalars. Every change of a bit depends only on earlier input bits and on the map. Thus the prefix-tree and component arguments apply with linear growth in size. For a subgroup on two components, lift pure projected vectors exactly as in Section~\ref{sec:cubic}. The other component then acts by commuting row translations, so it contributes nothing to each fourfold commutator, and the same per-grid support estimates hold on both components. This proves Theorem~\ref{thm:appA}.

\section{Lean verification and finite checks}\label{app:B}

This appendix says exactly what the Lean development proves and what is proved only in the text. It also lists the finite computer checks that were run on small instances of the local constructions.

\phead{The main separation.} In the \texttt{full} project, the entry point is \texttt{ChoiceRank.Dense.main} in \texttt{DenseMain.lean}. We omit the namespace \texttt{ChoiceRank} below. The theorem proves that \texttt{Dense.query} is invariant under isomorphism and that no \texttt{Criterion.Program} computes it. It also proves that \texttt{Dense.algorithm} decides the query on every numbering of every $n$-element input in at most $8(n+1)^9$ table operations, including the scans of the input relations and modular elimination.

The formal construction represents all triples by tuple atoms and records the marked slice explicitly. On the charged inputs the query tests the consistency of the equations in~\eqref{eq:query}. To define a total query, the formalization builds the coefficient matrix directly from the binary relations, allowing repeated rows. Its answers on malformed inputs can therefore differ from the rejection convention in Section~\ref{sec:query}. The existential separation in Theorem~A requires only one total query. The declarations \texttt{Dense.marked} and \texttt{Concrete.uniform\_pair} prove, respectively, opposite answers and equal program outcomes on the same pairs.

\phead{Scope of the comparison.} The evaluator allows counting, nested witnessed choice, field rank on hereditarily finite index sets and recovery from failure. It checks explicit permutation graphs against the full input and requires fixation of the parameters and state history through the stationary step. An empty choice set gives failure. The expression tree is fixed, but the numerical annotations and interpretations of field codes may depend on input size. The proof allows arbitrary finite iteration clocks common to inputs of equal size and polynomial bounds on literals and hereditary state sizes. The comparison holds for all legal choice strategies, chosen independently on the two inputs.

The formal separation concerns this evaluator. The two semantic operations of Section~\ref{sec:logic} and the general syntax for diagrams of matrices with polynomial-size pure outputs are outside the claim of Lean verification. The proof of Theorem~\ref{thm:main} in the text treats these extensions.

\phead{Further results.} For Theorem~C, \texttt{Twin.lower} proves the isomorphism lower bound on ordered pairs, even with arbitrary decoding of failure. After the component predicates are removed, \texttt{Twin.plain\_lower} requires successful Boolean answers and allows fallback only when the expression whose failure is tested contains no witnessed choice. For the cyclic solvability hierarchy, \texttt{Precision.sharp} proves strict inclusion in the formal model for successive budgets $c_j=1/(1250\cdot13^j)$, improving the factor $32$ in the elementary hierarchy of Theorem~\ref{thm:geometric} to $13$. The sharper budget comparisons in Corollary~\ref{cor:boundedgap} and Theorem~\ref{thm:growinggap} are proved in the text.

For Theorem~B, \texttt{Factor.separation\_with\_bounds} gives an explicit machine with logarithmic state length, constant-depth majority formulas, a uniform formula schema and a comparison of two group orders. The verification uses the models defined in the Lean sources. It does not include a Turing machine simulation, a DLOGTIME uniformity proof or a derivation in the syntax of $\FPord$.

The separate \texttt{unit} project proves the direction $\CPT{+}\Rank\not\subseteq\CPT{+}\WSC$ of Theorem~D in the formal model (\texttt{UnitCase.main}). The converse, the total one-call construction of Theorem~E and the quantitative bound of Theorem~G are outside the verification claim.

\phead{Verification of modular routing.} The proof of Theorem~A in the \texttt{full} project uses ternary splitting. The second construction in Section~\ref{sec:routing} has its own development in the \texttt{routing} project. Its theorem \texttt{Mixer.cancellation} supplies the permutation weights and proves Theorem~\ref{thm:joint} for arbitrary tests. The proof has no assumption that a suitable average exists.

Starting with source files and the same pinned dependencies, the build replays each new module against its imports in a fresh environment. The audit rejects new axioms and checks the transitive axiom dependencies. The run replayed 108 declarations across ten modules, including 87 theorem constants. The only axioms found were \texttt{propext}, \texttt{Classical.choice} and \texttt{Quot.sound}.

\begin{center}
\small
\begin{tabular}{@{}p{6.0cm} p{8.6cm}@{}}
\toprule
Formal statement & Coverage\\
\midrule
\texttt{OddSlice.slice\_moment} and \texttt{OddSlice.some\_moment\_ne\_zero} & Uniform moment cancellation and the endpoint obstruction on sets of fixed size.\\
\texttt{Mixer.sat} and \texttt{Mixer.integral} & Integral divisibility after lexicographic elimination and removal of the even part of the permutation sum.\\
\texttt{Mixer.exists\_mixer} & Existence of a common modular kernel on the occupied slice.\\
\texttt{Mixer.cancellation} & The joint observation theorem, including products, wire tracking, mass one and cancellation for every test.\\
\bottomrule
\end{tabular}
\end{center}

The grid embedding and its converse, the enlarged supports and transfer bounds, the cyclic precision compiler and the partial-numbering results are mathematical proofs. In particular, verification of the cancellation step alone does not verify Theorems~H and~I.

\phead{Reproducing the proofs.} The proof files pin Lean~4.19.0 and Mathlib. In the directory \texttt{choice-rank-lean-v4}, run \texttt{bash verify-all.sh} to build both projects, display the selected theorem statements and replay the proof declarations in Lean's kernel. In \texttt{routing/lean}, run \texttt{lake exe cache get} followed by \texttt{lake env bash check.sh}. The dependency audits found only \texttt{propext}, \texttt{Classical.choice} and \texttt{Quot.sound}. No proof uses \texttt{sorry}. The finite computations below are separate from the Lean proofs.

\phead{Three places where the group matters.} For readers checking the argument, there are three points at which replacing one group by another would change the conclusion. Firstly, in Lemma~\ref{lem:commutator} the projected index controls all lifts, including lifts with arbitrary face offsets. Secondly, Lemma~\ref{lem:localweights} uses the larger group $\Kbig$ only for matrices. A shift at that scale need not commute with a witness, and the factorization before Proposition~\ref{prop:basis} uses equivariance of the entire matrix to avoid such a requirement. Thirdly, the auxiliary evaluator restricts the allowed group at every depth. Conjugation preserves this restriction, and this is what permits a common support for the whole history of states. For uncolored graph isomorphism there is one extra step, the index-two argument in Theorem~\ref{thm:uncolored}.

\phead{Finite checks.} Small instances of the local constructions were checked by computer, using Python~3.10 with assertions enabled and the standard library only.
\begin{itemize}
\item The ternary splitting weights of Lemma~\ref{lem:ternary} were checked on 314{,}418 sets of observed vertices modulo $2$, $4$ and $8$, with restriction checks and a failure one level below the stated precision. On a $13$-vertex network, $27$ routings and $84$ incidence and transpose blocks were tested at two precisions on spaces of total dimension 2{,}344. A wrong deterministic map and an excessive precision served as negative controls.
\item For the permutation construction, two independent methods were checked for three and seven positions, along with all 5{,}040 seven-wire routes and two-layer cancellations modulo two. The cyclic reduction of Theorem~\ref{thm:changeprecision} and a table-based implementation agreed with direct enumeration on 71{,}160 systems, including every two-row system with two or three variables modulo four reduced to modulo two. The larger moduli use seeded samples.
\item The transport of weighted matrices was checked by enumerating the images of 4{,}368 small weighted matrices, together with the odd-characteristic construction over $\Z[1/2]$ on four stars, with $36$ cyclic-quotient kernels and $112$ orbital matrices.
\item The local ring actions and commutators, the dependence of commutation on the scale of shifts, the face moves used after forgetting a predicate, the cubic graph gadget, and the binary group of Appendix~\ref{app:A} were checked on 12{,}000 seeded ring samples, including all 2{,}048 settings of the initial row and three multiplying bits for the binary commutator.
\end{itemize}
These computations test the local constructions on small cases. The text proves the asymptotic statements and the induction on syntax.

\section*{Use of AI tools}
\addcontentsline{toc}{section}{Use of AI tools}
\markright{Use of AI tools}

The mathematics was developed in discussion with ChatGPT Astra and refined in conversation with Claude Opus 5.5, which also helped rewrite the exposition of this version. ChatGPT also assisted with modular routing, the quantitative extensions and the Lean formalizations described in Appendix~\ref{app:B}.

\markright{References}

\end{document}